\documentclass[]{interact}

\usepackage{epstopdf}
\usepackage[caption=false]{subfig}

\usepackage[numbers,sort&compress,merge]{natbib}
\bibpunct[, ]{[}{]}{,}{n}{,}{,}

\theoremstyle{plain}

\theoremstyle{definition}

\theoremstyle{remark}

\usepackage{chemformula}
\usepackage[version=4]{mhchem}

\usepackage{hyperref,siunitx}
\let\svqty\qty
\usepackage{braket,physics} 
\let\qty\svqty

\usepackage[capitalize, nameinlink]{cleveref}
\crefdefaultlabelformat{#2\textbf{#1}#3} 
\crefname{section}{\textbf{Section}}{\textbf{Sections}}
\Crefname{section}{\textbf{Section}}{\textbf{Sections}}

\hypersetup{
    colorlinks=true,
    linkcolor=blue,
    filecolor=magenta,
    urlcolor=cyan,
    pdftitle={pimc},
    citecolor=red,
}

\newcommand{\comment}[1]{}

\DeclareSIUnit{\calorie}{cal}
\DeclareSIUnit{\kcal}{\kilo\calorie}
\DeclareSIUnit{\atm}{atm}
\DeclareSIUnit\angstrom{\text{\AA}}

\usepackage{enumitem}
\newlist{todolist}{itemize}{2}
\setlist[todolist]{label=$\square$}
\usepackage{pifont}
\newcommand{\cmark}{\ding{51}}%
\newcommand{\xmark}{\ding{55}}%
\newcommand{\done}{\rlap{$\square$}{\raisebox{2pt}{\large\hspace{1pt}\cmark}}%
\hspace{-2.5pt}}
\newcommand{\wontfix}{\rlap{$\square$}{\large\hspace{1pt}\xmark}}
\comment{
\RequirePackage{tikz,pgf}
\RequirePackage{pgfplots}
\usepgfplotslibrary{groupplots}
\usepgfplotslibrary{colorbrewer}
\pgfplotsset{compat=newest,compat/show suggested version=false}
\pgfplotsset{plot coordinates/math parser=false}
\usepgfplotslibrary{fillbetween}
\usetikzlibrary{shapes.geometric} 
\usetikzlibrary{decorations.pathmorphing}
\usetikzlibrary{shapes.arrows}
\pgfplotsset{every axis/.append style={
    line width=0.6pt,
    tick style={line width=0.4pt}}}
\tikzset{every mark/.append style={scale=0.75}}
\pgfplotsset{
    plottype0/.style={
    height = 0.4\textwidth,
    width = 0.6\textwidth,
    scaled ticks=false,
    every axis plot/.append style={semithick},
    legend cell align={left},
    legend style={/tikz/every odd column/.append style={column sep=1pt}, draw, font=\small },
    },
}

\usetikzlibrary{positioning, arrows}
\pgfplotsset{
  /pgfplots/error bar legend/.style={
    legend image code/.code={
        \draw[sharp plot,mark=-,mark repeat=2,mark phase=1,##1]
        plot coordinates { (0.3cm, -0.15cm) (0.3cm,0cm) (0.3cm, 0.15cm) };%
        \draw[mark repeat=2,mark phase=2,##1]
        plot coordinates {(0cm,0cm) (0.3cm,0cm) (0.6cm,0cm)};%
}}}

\comment{
\usepgfplotslibrary{external}
\tikzexternalize

}

\usepackage{pgfplotstable}
\definecolor{color1}{RGB}{0, 0, 0}
\definecolor{color2}{RGB}{230, 159, 0}
\definecolor{color3}{RGB}{86, 180, 233}
\definecolor{color4}{RGB}{0, 158, 115}
\definecolor{color5}{RGB}{240, 228, 66}
\definecolor{color6}{RGB}{0, 114, 178}
\definecolor{color7}{RGB}{213, 94, 0}	
\definecolor{color8}{RGB}{204, 121, 167}

\pgfplotscreateplotcyclelist{color list}{%
    color1,color2,color3,color4,color5,color6,color7,color8,}

\pgfplotscreateplotcyclelist{mycolor0}{%
mark=*,thin, mark options={solid,fill=color1}\\
mark=*,thin, mark options={solid,fill=color2}\\
mark=*,thin, mark options={solid,fill=color3}\\
mark=*,thin, mark options={solid,fill=color4}\\
mark=*,thin, mark options={solid,fill=color5}\\
mark=*,thin, mark options={solid,fill=color6}\\
mark=*,thin, mark options={solid,fill=color7}\\
mark=*,thin, mark options={solid,fill=color8}\\
}

\pgfplotscreateplotcyclelist{mycolor1}{%
mark=*,thin, mark options={solid,fill=color3}\\
mark=*,thin, mark options={solid,fill=color4}\\
mark=*,thin, mark options={solid,fill=color5}\\
mark=*,thin, mark options={solid,fill=color6}\\
mark=*,thin, mark options={solid,fill=color7}\\
mark=*,thin, mark options={solid,fill=color8}\\
}
}

\usepackage{amsmath, amssymb}
\usepackage{physics}
\usepackage{bm}

\usepackage{xcolor}

\begin{document}


\title{Thermodynamic and Orientational Properties of Field-Dressed Polar Linear Rigid Rotors}

\author{
\name{Tapas Sahoo\thanks{Corresponding author: Tapas Sahoo. Email: tapas.sahoo@hithaldia.ac.in}}
\affil{Department of Applied Science \& Humanities, Haldia Institute of Technology, Knowledge City, ICARE Complex, Haldia, Purba Medinipur, West Bengal, India, PIN - 721657}
}

\maketitle

\begin{abstract}
An exact quantum-statistical investigation is presented of polar linear rigid rotors subjected to a static electric field. The field-dressed rotational Hamiltonian is numerically diagonalized in a spherical-harmonic basis, and the resulting eigenvalues and eigenfunctions are employed to evaluate the rotational heat capacity, thermal dipole orientation, and angular probability density. The rotational heat capacity exhibits a characteristic non-monotonic temperature dependence, featuring a Schottky-type maximum that shifts systematically toward lower temperatures along the molecular series from \ce{HF} to \ce{HI}. The thermal dipole orientation increases with electric-field strength and decreases with temperature. Below approximately $\SI{12}{\kelvin}$, the molecular ordering follows $\mathrm{HCl > HBr > HF > HI}$, whereas above this temperature, the ordering changes to $\mathrm{HF > HCl > HBr > HI}$. Furthermore, the ground-state dipole orientation is derived using second-order perturbation theory, with the expectation value evaluated using the normalized ground-state wavefunction expanded to second order in the electric-field interaction. The perturbative results show good agreement with the exact-diagonalization results over the investigated range of electric-field strengths. The angular probability densities, evaluated at $\SI{1}{\kelvin}$, $\SI{50}{\kelvin}$, and $\SI{100}{\kelvin}$, provide additional insight into the orientational behaviour of these systems, revealing enhanced alignment with increasing electric-field strength and decreasing temperature. Overall, the results elucidate the interplay between field-induced alignment and thermal rotational excitation, highlighting the roles of molecular dipole moments and rotational constants in determining the thermodynamic and orientational properties of field-dressed polar linear rotors.
\end{abstract}


\comment{
\section{TODO List}
\begin{todolist}
{\color{red}{\item[\wontfix] Include appropriate citations in appropriate places.}}
{\item[\done] The content of Subsections~\ref{subsec:hamiltonian-operator}, \ref{subsec:matrix-representation}, and \ref{subsec:numerical-diagonalization} has been reviewed and verified to be consistent with the corresponding code implementation}
{\item[\done] The content of sections~\ref{sec:thermodynamic-properties}, \ref{subsec:estimation-heat-capacity}, \ref{subsec:thermal-exp-cos-theta}, and \ref{subsec:angular-distribution} has been reviewed and verified to be consistent with the corresponding code implementation}
{\item[\done] Review Appendices~\ref{sec:derivation-dipole-field-interaction-term} and~\ref{sec:energy-shifting-in-canonical-calculations} in the subsequent verification phase.}
{\item[\wontfix] {\color{red}Results and discussion section~\ref{sec:results} in the subsequent verification phase.}}
{\item[\done] Citations for the rotational B constatnts and dipole moments or \ce{HF}, \ce{HCl}, \ce{HBr}, \ce{HI} have been included.}
{\item[\done] The heat-capacity results have been presented and discussed in Section~\ref{subsec:heat-capacity}.}
\end{todolist}
}

\section{Introduction}
\label{sec:introduction}

The interaction of molecular rotation with an external electric field is a fundamental problem in molecular quantum mechanics, with applications in molecular spectroscopy, cold-molecule physics, and the control of molecular motion~\cite{Bishop1990,Krems2005,FriedrichHerschbach1991,Lemeshko2013,Koch2019Rotation}. In polar molecules, the interaction between the permanent dipole moment and a static electric field produces the Stark effect, modifying the rotational energy levels and eigenstates~\cite{stark1913,townes_schawlow}. For a linear rigid rotor, this interaction is proportional to $\cos\theta$, where $\theta$ denotes the angle between the molecular axis and the field direction. In the field-free $\ket{J,M}$ basis, the dipole--field interaction couples rotational states with $\Delta J=\pm1$, while preserving the projection quantum number $M$. As the field strength increases, the rotational states become increasingly mixed and evolve into pendular states, characterized by localization of the molecular axis along the field direction~\cite{friedrich1991,rost1992,friedrich1995,friedrich1999}.

\medskip

\noindent
The field-dressed rotational spectrum also governs the equilibrium thermodynamic and orientational properties of the molecule. In particular, the rotational heat capacity reflects the thermal population of the field-dependent energy levels, whereas the thermal dipole orientation, $\langle\cos\theta\rangle_T$, quantifies the ensemble-averaged molecular alignment. The angular probability density provides further insight into the orientational distribution of the molecule. Studying these observables as functions of temperature and electric-field strength therefore establishes a direct connection between the field-dressed rotational spectrum and the equilibrium response of polar molecules~\cite{friedrich1993}.

\medskip

\noindent
In this work, we present an exact quantum-statistical investigation of polar linear rigid rotors subjected to a static electric field, considering the hydrogen halides \ce{HF}, \ce{HCl}, \ce{HBr}, and \ce{HI}. These molecules provide a useful comparative series because of their different rotational constants and permanent dipole moments. For each molecule and field strength, we construct the rotational Hamiltonian in the $\ket{J,M}$ basis using analytically derived matrix elements of the dipole--field interaction and obtain the field-dressed eigenvalues and eigenfunctions through numerical diagonalization. The resulting eigenstates and eigenvalues are then employed to calculate the rotational partition function and the corresponding thermodynamic and orientational observables.

\medskip

\noindent
Particular attention is given to the temperature- and field-dependent behaviour of the rotational heat capacity, thermal dipole orientation, and angular probability density. The heat capacity is examined over a broad temperature range to characterize its non-monotonic behaviour and the evolution of its characteristic maximum with molecular properties and field strength. The thermal dipole orientation is analyzed to elucidate the competition between field-induced alignment and thermal rotational excitation, while the angular probability density provides a direct picture of the field-induced orientational localization. Comparisons among the four hydrogen halides further reveal the influence of their rotational constants and permanent dipole moments on these properties.

\medskip

\noindent
To complement the exact numerical calculations, we also develop a perturbative treatment of the ground-state dipole orientation in the weak-field regime. The resulting analytical expression is compared with the exact numerical results to assess the validity of the perturbative approximation. This comparison provides an independent benchmark for the numerical treatment and clarifies the limitations of the weak-field description.

\medskip

\noindent
The remainder of this article is organized as follows. Section~\ref{sec:theory} presents the theoretical formulation of the field-dressed rotational Hamiltonian and the analytical expressions for its matrix elements. Section~\ref{sec:thermodynamic-properties} describes the calculation of the rotational heat capacity, thermal dipole orientation, and angular probability density. Section~\ref{sec:results} presents and discusses the numerical results for the four hydrogen halides, emphasizing their temperature- and field-dependent behaviour. Finally, Section~\ref{sec:conclusion} summarizes the principal findings and outlines possible directions for future research.

\section{Theoretical Background}
\label{sec:theory}

\subsection{Hamiltonian of a Polar Linear Rigid Rotor in a Static Electric Field}
\label{subsec:hamiltonian-operator}

Consider a polar linear rigid rotor possessing a permanent electric dipole moment $\mu$ and subjected to a uniform static electric field $\mathbf{E}$ directed along the laboratory-fixed $z$-axis. The rotational dynamics of the system are governed by the Hamiltonian

\begin{equation}
\hat{H} = \frac{B}{\hbar^{2}}\hat{J}^{2}
- \frac{\mu E}{hc}\cos\theta,
\label{eq:hamiltonian}
\end{equation}
where all energy quantities are expressed in spectroscopic units (cm$^{-1}$). Here, $B$ denotes the rotational constant (cm$^{-1}$), and $\hat{J}^{2}$ is the squared total angular momentum operator, whose eigenvalues are $J(J+1)\hbar^{2}$. The quantities $h$ and $c$ represent Planck's constant and the speed of light in vacuum, respectively, while $\hbar=h/(2\pi)$ is the reduced Planck constant. Furthermore, $E=|\mathbf{E}|$ denotes the magnitude of the applied electric field, and $\theta$ is the angle between the molecular axis and the field direction. The second term in the Hamiltonian represents the dipole--field interaction, with $\cos\theta$ describing the projection of the molecular dipole moment along the field direction.

\medskip

\noindent
The Hamiltonian in Equation~\eqref{eq:hamiltonian} consists of two physically distinct contributions. The first term,
\begin{equation}
\hat{H}_{\mathrm{rot}} = \frac{B}{\hbar^{2}}\hat{J}^{2},
\end{equation}
represents the field-free rotational Hamiltonian (rotational kinetic energy), while the second term,
\begin{equation}
\hat{H}_{\mathrm{Stark}} = -\frac{\mu E}{hc}\cos\theta,
\label{eq:stark-interaction-term}
\end{equation}
describes the interaction of the permanent molecular dipole with the external electric field (Stark interaction). The negative sign indicates that the interaction energy is minimized when the dipole is aligned parallel to the applied field ($\theta=0$) and maximized when it is oriented antiparallel to the field ($\theta=\pi$).

\medskip

\noindent
In the absence of an external electric field ($E=0$), the interaction Hamiltonian vanishes, and the system reduces to the field-free rigid rotor described by
\begin{equation}
\hat{H}_{\mathrm{rot}} = \frac{B}{\hbar^2}\hat{J}^2.
\end{equation}
The eigenfunctions of $\hat{H}_{\mathrm{rot}}$ are the spherical harmonics $Y_{J,M}(\theta,\phi)$, or equivalently the angular momentum eigenstates
$\ket{J,M}$, satisfying
\begin{align}
\hat{J}^2\ket{J,M} &= \hbar^2J(J+1)\ket{J,M},
\label{eq:J2_eigen}
\\
\hat{J}_z\ket{J,M} &= \hbar M\ket{J,M},
\label{eq:Jz_eigen}
\end{align}
with corresponding rotational energies
\begin{equation}
E_J = BJ(J+1), \qquad J=0,1,2,\ldots,
\end{equation}
where $J$ and $M$ denote the rotational and magnetic quantum numbers, respectively. The quantum numbers satisfy
\begin{equation}
J=0,1,2,\ldots,
\qquad
M=-J,-J+1,\ldots,J.
\end{equation}

\subsection{Matrix Representation in the Spherical Harmonics Basis}
\label{subsec:matrix-representation}

Since the field-free eigenstates $\{\ket{J,M}\}$ constitute a complete orthonormal basis of the rotational Hilbert space, the field-dressed eigenstates are conveniently expanded in this basis. 

\medskip

\noindent
Acting on the basis states, the field-free rotational Hamiltonian becomes
\begin{align}
\hat{H}_{\mathrm{rot}}\ket{J,M} &= \frac{B}{\hbar^2}\hat{J}^2\ket{J,M} \nonumber\\
&= BJ(J+1)\ket{J,M},
\end{align}
which immediately gives the diagonal matrix elements
\begin{equation}
\mel{J,M}{\hat{H}_{\mathrm{rot}}}{J',M'} = BJ(J+1) \delta_{J,J'} \delta_{M,M'}.
\label{eq:rotational-term}
\end{equation}
The matrix elements of the dipole--field interaction operator,
\(
\hat{H}_{\mathrm{Stark}}=-\frac{\mu E}{hc}\cos\theta,
\)
in the spherical harmonic basis are given by
\begin{align}
\mel{J,M}{\hat{H}_{\mathrm{Stark}}}{J',M'}
&=
-(-1)^{-M}\frac{\mu E}{hc}
\sqrt{(2J+1)(2J'+1)}
\nonumber\\
&\quad\times
\begin{pmatrix}
J & 1 & J'\\
0 & 0 & 0
\end{pmatrix}
\begin{pmatrix}
J & 1 & J'\\
-M & 0 & M'
\end{pmatrix}
\nonumber\\
&\quad\times
\delta_{J,J'\pm1}\,
\delta_{M,M'},
\label{eq:interaction-term}
\end{align}
where the quantities enclosed in parentheses are Wigner $3j$ symbols. These angular momentum coupling coefficients impose the selection rules
\[
\Delta J=\pm1,
\qquad
\Delta M=0,
\]
indicating that the electric field couples only adjacent rotational levels while conserving the magnetic quantum number. A detailed derivation of Equation~\eqref{eq:interaction-term} is presented in Appendix~\ref{sec:derivation-dipole-field-interaction-term}.

\medskip

\noindent
Substituting the explicit expressions for the Wigner $3j$ symbols (see Appendix~\ref{sec:evaluation-of-wigner-3j-symbols}) into Equation~\eqref{eq:interaction-term} yields the familiar matrix elements of the orientation operator,
\begin{align}
\mel{J,M}{\cos\theta}{J',M'} = \delta_{M,M'}
\Biggl[
&
\sqrt{
\frac{(J+1)^2-M^2}
{(2J+1)(2J+3)}
}
\,\delta_{J',J+1}
\nonumber\\
&
+
\sqrt{
\frac{J^2-M^2}
{(2J-1)(2J+1)}
}
\,\delta_{J',J-1}
\Biggr].
\label{eq:cos-matrix-element}
\end{align}

\medskip

\noindent
The matrix elements of the complete field-dressed Hamiltonian are therefore
\begin{align}
H_{JM,J^{\prime}M^{\prime}} &= \mel{J,M}{\hat H}{J^{\prime},M^{\prime}} \nonumber\\
&= BJ(J+1)\, \delta_{JJ^{\prime}} \delta_{MM^{\prime}} - \frac{\mu E}{hc} \mel{J,M}{\cos\theta}{J^{\prime},M^{\prime}}.
\label{eq:HStark}
\end{align}
Equation~\eqref{eq:HStark} shows that the rotational Hamiltonian is diagonal in the $\ket{J,M}$ basis, whereas the dipole--field interaction introduces off-diagonal couplings between states with $J'=J\pm1$ while preserving $M$. 

\medskip

\noindent
Because the rotational quantum number $J$ is, in principle, unbounded, the Hilbert space must be truncated at a finite cutoff $J_{\max}$, which determines both the numerical accuracy and the computational cost of the calculations. The truncated working basis is therefore defined as
\begin{equation}
\mathcal{B}
=
\left\{
\ket{J,M}
\,\middle|\,
0 \le J \le J_{\max},
\;
-J \le M \le J
\right\}.
\end{equation}
The dimension of the resulting Hilbert space is
\begin{equation}
N_{\mathrm{basis}} = \sum_{J=0}^{J_{\max}}(2J+1) = (J_{\max}+1)^2.
\label{eq:Nbasis_calculation}
\end{equation}

\medskip

\noindent
Using the matrix elements defined in Equation~\eqref{eq:HStark}, the Hamiltonian matrix
\[
\mathbf{H}
\in
\mathbb{R}^{N_{\mathrm{basis}}\times N_{\mathrm{basis}}}
\]
is constructed in the $\ket{J,M}$ basis. Since the dipole--field interaction conserves the magnetic quantum number $M$ ($\Delta M=0$), basis states with different values of $M$ remain uncoupled. Consequently, the Hamiltonian decomposes into independent subspaces, each characterized by a fixed value of $M$. Within a given $M$ subspace, the selection rule $\Delta J=\pm1$ implies that each rotational state $\ket{J,M}$ is coupled only to its nearest neighbors, $\ket{J-1,M}$ and $\ket{J+1,M}$. As a result, the Hamiltonian matrix assumes a tridiagonal form.

\medskip

\noindent
For a fixed value of the magnetic quantum number $M$, the rotational quantum number must satisfy the condition $J\ge |M|$. Consequently, the Hamiltonian block is constructed in the ordered basis
\[
\{|M|,M\rangle,\;|M|+1,M\rangle,\;\ldots,\;|J_{\max},M\rangle\},
\]
and therefore has dimension
\begin{equation}
N_M=J_{\max}-|M|+1.
\end{equation}
An illustrative example of the block construction for a truncated basis is provided in Appendix~\ref{app:block-structure}.

\medskip

\noindent
In this ordered basis, the Hamiltonian block is
\begin{equation}
\mathbf{H}^{(M)}
=
\begin{pmatrix}
E_{|M|} & V_{|M|,|M|+1} & 0 & \cdots & 0 \\
V_{|M|+1,|M|} & E_{|M|+1} & V_{|M|+1,|M|+2} & \cdots & 0 \\
0 & V_{|M|+2,|M|+1} & E_{|M|+2} & \cdots & 0 \\
\vdots & \vdots & \vdots & \ddots & V_{J_{\max}-1,J_{\max}} \\
0 & 0 & 0 & V_{J_{\max},J_{\max}-1} & E_{J_{\max}}
\end{pmatrix},
\end{equation}
where the diagonal elements
\begin{equation}
E_J = BJ(J+1)
\end{equation}
represent the field-free rotational energies, while the off-diagonal elements
\begin{align}
V_{J,J+1}
&=
-\frac{\mu E}{hc}
\sqrt{
\frac{(J+1)^2-M^2}
{(2J+1)(2J+3)}
},
\\
V_{J,J-1}
&=
-\frac{\mu E}{hc}
\sqrt{
\frac{J^2-M^2}
{(2J-1)(2J+1)}
}
\end{align}
arise from the dipole--field interaction. These matrix elements are symmetric,
\[
V_{J,J+1}=V_{J+1,J},
\]
reflecting the Hermitian nature of the Hamiltonian. Since no direct coupling exists between states with $|J-J'|>1$, all remaining matrix elements vanish identically, giving rise to the sparse tridiagonal structure.

\medskip

\noindent
The diagonal elements of the Hamiltonian matrix represent the field-free rotational energies, whereas the off-diagonal elements arise from the dipole--field interaction and couple only adjacent rotational levels satisfying the selection rule $\Delta J=\pm1$. Consequently, each Hamiltonian block possesses a sparse tridiagonal structure, with nonzero matrix elements confined to the main diagonal and the first off-diagonal bands. As the electric-field strength increases, the off-diagonal couplings become stronger, leading to enhanced mixing of the field-free rotational states and the formation of field-dressed (pendular) eigenstates.

\medskip

\begin{figure}[htbp]
    \centering
    \includegraphics[width=\textwidth]{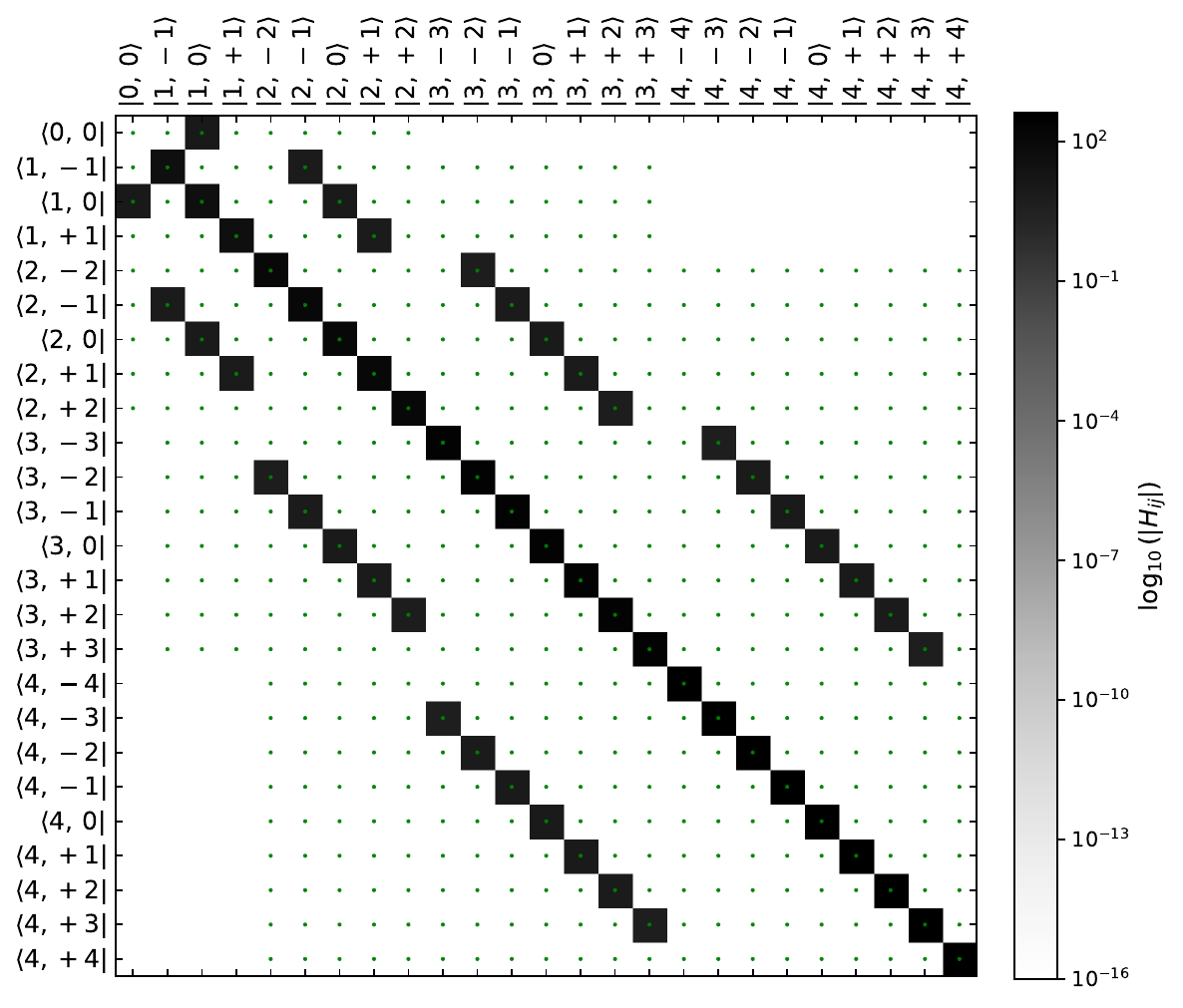}
	\caption{Logarithmic grayscale map of the absolute values of the Hamiltonian matrix elements, $|H_{ij}|$, in the $\ket{J,M}$ basis for an HF rigid rotor in a static electric field. The matrix elements are defined as $H_{JM,J^{\prime}M^{\prime}}=\mel{J,M}{\hat H}{J^{\prime},M^{\prime}}$, as given in Equation~\eqref{eq:HStark}. The grayscale intensity encodes the magnitude of each matrix element on a logarithmic scale. The dominant diagonal elements represent the field-free rotational energies, while the first off-diagonal bands arise from the Stark interaction, which couples rotational states satisfying the selection rules $\Delta J=\pm1$ and $\Delta M=0$. The matrix is shown for a representative basis truncation with $J_{\max}=4$.}
    \label{fig:visualization-of-hamiltonian-matrix}
\end{figure}

\noindent
The sparse structure of the Hamiltonian is illustrated in Figure~\ref{fig:visualization-of-hamiltonian-matrix} for a representative truncation with $J_{\max}=4$. Although only a small basis is shown for clarity, the same banded structure persists for larger basis sizes. Exploiting both the block-diagonal structure arising from the conservation of $M$ and the tridiagonal structure within each block substantially reduces the memory requirements and computational cost of the numerical diagonalization. For each conserved value of $M$, the corresponding Hamiltonian block is diagonalized independently to obtain the field-dressed eigenvalues and eigenvectors. 

\subsection{Numerical Diagonalization of the Rotor Hamiltonian}
\label{subsec:numerical-diagonalization}

Since the magnetic quantum number $M$ is conserved by the dipole--field interaction, the Hamiltonian decomposes into independent blocks labeled by $M$. Consequently, the Schrödinger equation may be solved separately within each $M$ subspace,
\begin{equation}
\hat H^{(M)}
\ket{\psi_{n,M}^{\mathrm{field}}}
=
E_n^{(M)}
\ket{\psi_{n,M}^{\mathrm{field}}},
\label{eq:TISE-M}
\end{equation}
where
\(
\hat H^{(M)}
\)
denotes the Hamiltonian block corresponding to a fixed value of $M$.

\medskip

\noindent
Within this subspace, the field-dressed eigenstate is expanded as
\begin{equation}
\ket{\psi_{n,M}^{\mathrm{field}}}
=
\sum_{J=|M|}^{J_{\max}}
c_J^{(n,M)}
\ket{J,M},
\label{eq:block-expansion}
\end{equation}
where
\[
c_J^{(n,M)}
=
\braket{J,M}{\psi_{n,M}^{\mathrm{field}}}
\]
is the expansion coefficient of the field-free rotational state $\ket{J,M}$.

\medskip

\noindent
Substituting Equation~\eqref{eq:block-expansion} into Equation~\eqref{eq:TISE-M} and projecting onto
$\bra{J',M}$
gives
\begin{equation}
\sum_{J=|M|}^{J_{\max}}
H_{J'J}^{(M)}
c_J^{(n,M)}
=
E_n^{(M)}
c_{J'}^{(n,M)},
\end{equation}
where
\[
H_{J'J}^{(M)}
=
\mel{J',M}{\hat H}{J,M}.
\]

\medskip

\noindent
The resulting matrix eigenvalue problem is
\begin{equation}
\mathbf H^{(M)}
\mathbf c^{(n,M)}
=
E_n^{(M)}
\mathbf c^{(n,M)},
\label{eq:block-eigenproblem}
\end{equation}
where
\(
\mathbf H^{(M)}
\)
is a real symmetric matrix of dimension
\[
N_M
=
J_{\max}-|M|+1.
\]

\medskip

\noindent
Collecting all eigenvectors of the $M$th block into the matrix
\[
\mathbf C^{(M)}
=
\left(
\mathbf c^{(1,M)},
\mathbf c^{(2,M)},
\ldots,
\mathbf c^{(N_M,M)}
\right),
\]
the complete eigensystem for the block can be written as
\begin{equation}
\mathbf H^{(M)}
\mathbf C^{(M)}
=
\mathbf C^{(M)}
\mathbf E^{(M)},
\end{equation}
where
\[
\mathbf E^{(M)}
=
\mathrm{diag}
\left(
E_1^{(M)},
E_2^{(M)},
\ldots,
E_{N_M}^{(M)}
\right).
\]

\medskip

\noindent
Since each Hamiltonian block is real and symmetric,
\begin{equation}
\left(\mathbf C^{(M)}\right)^T
\mathbf C^{(M)}
=
\mathbf I.
\end{equation}
The Hamiltonian is diagonalized independently within each conserved \(M\)-subspace, yielding the corresponding eigenvalues and eigenvectors for each block. The complete eigenspectrum is then constructed by combining the eigensolutions from all \(M\)-subspaces and ordering the resulting eigenvalues in ascending order. Since the statistical-mechanical treatment developed in the following sections depends only on the complete set of field-dressed eigenstates, the explicit block label \(M\) is suppressed hereafter. Accordingly, the eigenspectrum is represented as
\[
\left\{E_n,\ket{\psi_n^{\mathrm{field}}}\right\},
\qquad
n=0,1,\ldots,N_{\mathrm{basis}}-1.
\]
Each field-dressed eigenstate is expressed in the complete field-free rotational basis as
\begin{equation}
\ket{\psi_n^{\mathrm{field}}}
=
\sum_{J=0}^{J_{\max}}
\sum_{M=-J}^{J}
c_{J,M}^{(n)}
\ket{J,M},
\label{eq:state-expansion-global}
\end{equation}
where
\[
c_{J,M}^{(n)}
=
\braket{J,M}{\psi_n^{\mathrm{field}}}
\]
is the projection of the \(n\)th field-dressed eigenstate onto the field-free basis state \(\ket{J,M}\). The coefficients satisfy the normalization condition
\[
\sum_{J=0}^{J_{\max}}
\sum_{M=-J}^{J}
\left|c_{J,M}^{(n)}\right|^2=1,
\]
which follows from the orthonormality of the eigenstates.


\section{Computation of thermodynamic and orientational observables}
\label{sec:thermodynamic-properties}

At thermal equilibrium, the rotor is described by the canonical ensemble. The equilibrium thermodynamic and orientational properties are determined from the canonical partition function,
\begin{equation}
Z
=
\sum_{n=0}^{N_{\mathrm{basis}}-1}
e^{-\beta E_n},
\label{eq:partition-function}
\end{equation}
where $\beta=(k_{\mathrm B}T)^{-1}$, $T$ is the absolute temperature, $E_n$ is the $n$th energy eigenvalue of the field-dependent Hamiltonian, and $N_{\mathrm{basis}}$ (Equation~\eqref{eq:Nbasis_calculation}) is the dimension of the truncated Hilbert space.

\medskip

\noindent
The canonical density operator is
\begin{equation}
\hat{\rho}
=
\frac{e^{-\beta\hat{H}}}{Z}
=
\sum_{n=0}^{N_{\mathrm{basis}}-1}
p_n
\ket{\psi_n^{\mathrm{field}}}
\bra{\psi_n^{\mathrm{field}}},
\label{eq:density-operator}
\end{equation}
where
\begin{equation}
p_n
=
\frac{e^{-\beta E_n}}{Z}
\label{eq:probability}
\end{equation}
is the Boltzmann probability of occupying the field-dressed eigenstate
$\ket{\psi_n^{\mathrm{field}}}$,
with
\begin{equation}
\sum_{n=0}^{N_{\mathrm{basis}}-1}p_n=1.
\end{equation}

\medskip

\noindent
The thermal expectation value of an arbitrary observable operator $\hat O$ is obtained from the density operator as
\begin{equation}
\langle\hat O\rangle_T
=
\mathrm{Tr}
\!\left(
\hat\rho\hat O
\right),
\label{eq:trace-definition}
\end{equation}
or, equivalently, in the field-dressed eigenbasis,
\begin{equation}
\langle\hat O\rangle_T
=
\sum_{n=0}^{N_{\mathrm{basis}}-1}
p_n
\,
\mel{\psi_n^{\mathrm{field}}}{\hat O}{\psi_n^{\mathrm{field}}}.
\label{eq:expectation-value}
\end{equation}

\medskip

\noindent
For numerical stability, particularly at low temperatures where the Boltzmann factors span many orders of magnitude, the partition function and occupation probabilities are evaluated using energies shifted relative to the ground-state energy,
\begin{equation}
\Delta_n=E_n-E_0,
\label{eq:scaled_energy}
\end{equation}
where $E_0$ is the lowest eigenvalue. The partition function is therefore rewritten as
\begin{equation}
Z
=
e^{-\beta E_0}
\sum_{n=0}^{N_{\mathrm{basis}}-1}
e^{-\beta\Delta_n},
\end{equation}
while the Boltzmann probabilities become
\begin{equation}
p_n
=
\frac{e^{-\beta\Delta_n}}
{\displaystyle\sum_{m=0}^{N_{\mathrm{basis}}-1}
e^{-\beta\Delta_m}}.
\end{equation}
Since all energies are shifted by the same constant, the normalized probabilities and all thermodynamic expectation values remain unchanged. This procedure eliminates numerical underflow at low temperatures while preserving the exact statistical properties of the canonical ensemble. Further details are provided in Appendix~\ref{sec:energy-shifting-in-canonical-calculations}.

\medskip

\noindent
Unless otherwise stated, the dependence of the partition function, density operator, Boltzmann probabilities, thermodynamic observables, and angular probability density on the temperature $T$ and the external electric field strength $E$ is understood and is omitted hereafter for notational simplicity. Similarly, the dependence of the Hamiltonian, its energy eigenvalues, and the corresponding field-dressed eigenstates on the external electric field is implicit unless explicitly indicated.

\subsection{Estimation of Heat Capacity}
\label{subsec:estimation-heat-capacity}

The constant-volume heat capacity may be obtained from the fluctuation--dissipation theorem, which relates it to the variance of the system energy,
\begin{equation}
C_V(T)
=
\frac{1}{k_{\mathrm B}T^2}
\left(
\langle E^2\rangle
-
\langle E\rangle^2
\right).
\label{eq:heat-capacity}
\end{equation}
The first and second moments of the energy are given by
\begin{align}
\langle E\rangle
&=
\sum_n
p_nE_n,
\\
\langle E^2\rangle
&=
\sum_n
p_nE_n^2.
\end{align}
The fluctuation expression provides a numerically stable evaluation of the heat capacity because it avoids numerical differentiation of the internal energy with respect to temperature.

\medskip

\noindent
At sufficiently high temperatures, the rotational heat capacity of a linear rigid rotor approaches the classical equipartition limit,
\begin{equation}
C_V = k_{\mathrm B}.
\end{equation}
Accordingly, the horizontal dashed line in the heat-capacity plots represents the classical limit. The convergence of all calculated curves to this limiting value demonstrates the recovery of the classical behavior in the high-temperature regime and provides an important validation of the numerical calculations.

%

\subsection{Thermal Expectation Value of Dipole Orientation}
\label{subsec:thermal-exp-cos-theta}

The thermal dipole orientation measures the average projection of the molecular axis onto the direction of the external electric field. It is obtained by choosing the observable operator
\[
\hat{O}=\cos\theta
\]
in the general expression for the canonical expectation value given in Equation~\eqref{eq:expectation-value}, yielding
\begin{equation}
\langle\cos\theta\rangle_T
=
\sum_{n=0}^{N_{\mathrm{basis}}-1}
p_n
\,
\mel{\psi_n^{\mathrm{field}}}{\cos\theta}{\psi_n^{\mathrm{field}}},
\label{eq:boltzmann-average-of-dipole-orientation}
\end{equation}
where the Boltzmann probabilities $p_n$ are defined in Equation~\eqref{eq:probability}.

\medskip
 
\noindent
\noindent
Expressing the field-dressed eigenstates in the field-free rotational basis (Equation~\eqref{eq:state-expansion-global}), the expectation value of the orientation operator is written as
\begin{align}
\mel{\psi_n^{\mathrm{field}}}{\cos\theta}{\psi_n^{\mathrm{field}}}
=
\sum_{J,M}\sum_{J',M'}
c_{J,M}^{(n)\,*}
c_{J',M'}^{(n)}
\mel{J,M}{\cos\theta}{J',M'}.
\label{eq:cos-theta-general}
\end{align}
Employing the matrix elements of the orientation operator given in Equation~\eqref{eq:costheta-final}, this expression simplifies to
\begin{align}
\mel{\psi_n^{\mathrm{field}}}{\cos\theta}{\psi_n^{\mathrm{field}}}
&=
\sum_{J,M}
\Bigg[
c_{J,M}^{(n)\,*}
c_{J+1,M}^{(n)}
\,\mathcal{A}_{J,M}^{(+)}
+
c_{J,M}^{(n)\,*}
c_{J-1,M}^{(n)}
\,\mathcal{A}_{J,M}^{(-)}
\Bigg],
\label{eq:cos-theta-A}
\end{align}
where the coupling coefficients are defined as
\begin{align}
\mathcal{A}_{J,M}^{(+)}
&=
(-1)^M
\sqrt{(2J+1)(2J+3)}
\begin{pmatrix}
J & 1 & J+1\\
0 & 0 & 0
\end{pmatrix}
\begin{pmatrix}
J & 1 & J+1\\
-M & 0 & M
\end{pmatrix},
\\
\mathcal{A}_{J,M}^{(-)}
&=
(-1)^M
\sqrt{(2J+1)(2J-1)}
\begin{pmatrix}
J & 1 & J-1\\
0 & 0 & 0
\end{pmatrix}
\begin{pmatrix}
J & 1 & J-1\\
-M & 0 & M
\end{pmatrix}.
\label{eq:Apm}
\end{align}
Evaluating the Wigner \(3j\)-symbols (see Appendix~\ref{sec:evaluation-of-wigner-3j-symbols}) yields
\begin{align}
\mel{\psi_n^{\mathrm{field}}}{\cos\theta}{\psi_n^{\mathrm{field}}}
&=
\sum_{J,M}
\Bigg[
c_{J,M}^{(n)\,*}
c_{J+1,M}^{(n)}
\sqrt{\frac{(J+1)^2-M^2}{(2J+1)(2J+3)}}
\nonumber\\
&\qquad\qquad+
c_{J,M}^{(n)\,*}
c_{J-1,M}^{(n)}
\sqrt{\frac{J^2-M^2}{(2J-1)(2J+1)}}
\Bigg].
\label{eq:cos-theta-expanded}
\end{align}
Inserting Equation~\eqref{eq:cos-theta-expanded} into Equation~\eqref{eq:boltzmann-average-of-dipole-orientation} leads to
\begin{align}
\langle\cos\theta\rangle_T
&=
\sum_{n=0}^{N_{\mathrm{basis}}-1}
p_n
\sum_{J,M}
\Bigg[
c_{J,M}^{(n)\,*}
c_{J+1,M}^{(n)}
\sqrt{\frac{(J+1)^2-M^2}{(2J+1)(2J+3)}}
\nonumber\\
&\qquad\qquad+
c_{J,M}^{(n)\,*}
c_{J-1,M}^{(n)}
\sqrt{\frac{J^2-M^2}{(2J-1)(2J+1)}}
\Bigg].
\label{eq:thermal-cos-theta}
\end{align}
Since the contributions corresponding to the transitions $J\rightarrow J+1$ and $J\rightarrow J-1$ are complex conjugates of one another, their sum can be written as twice the real part of either contribution. Consequently, the thermal expectation value of the dipole orientation assumes the compact form
\begin{equation}
\langle\cos\theta\rangle_T
=
2 \sum_{n=0}^{N_{\mathrm{basis}}-1}
p_n
\sum_{J,M}
\operatorname{Re}
\!\left[
c_{J,M}^{(n)\,*}
c_{J+1,M}^{(n)}
\right]
\sqrt{\frac{(J+1)^2-M^2}{(2J+1)(2J+3)}}.
\label{eq:thermal-dipole-final}
\end{equation}
Equation~\eqref{eq:thermal-dipole-final} shows that the thermal dipole orientation originates from the field-induced mixing of adjacent rotational states. In the absence of an external electric field, the field-dressed eigenstates reduce to the field-free rotational states, for which the off-diagonal products \(c_{J,M}^{(n)\,*}c_{J+1,M}^{(n)}\) vanish, yielding \(\langle\cos\theta\rangle_T=0\). As the electric-field strength increases, the coupling between neighboring rotational states becomes stronger, giving rise to an increasing orientation of the molecular dipole along the field direction.

\medskip

\noindent
In the zero-temperature limit (\(T\rightarrow0\)), the Boltzmann distribution collapses onto the field-dressed ground state, yielding
\begin{equation}
\lim_{T\rightarrow0}\langle\cos\theta\rangle_T
=
\langle\psi_0^{\mathrm{field}}|\cos\theta|\psi_0^{\mathrm{field}}\rangle.
\label{eq:T0_result}
\end{equation}
The derivation of Equation~\eqref{eq:T0_result} is presented in Appendix~\ref{app:T0_limit}.

\medskip

\noindent
In the weak-field regime, \(\mu E/h c B\ll1\), Equation~\eqref{eq:T0_result} can be evaluated using Rayleigh--Schr\"{o}dinger perturbation theory. Expanding the normalized ground-state wavefunction up to second order in the perturbation, as detailed in Appendix~\ref{app:perturbation}, yields
\begin{equation}
\ev{\cos\theta}_0
=
\frac{\eta}{3}\left(1-\frac{\eta^2}{12}\right)
+\mathcal{O}(\eta^5),
\qquad
\eta=\frac{\mu E}{hcB},
\label{eq:weak_field_orientation}
\end{equation}
where the linear term represents the leading-order Stark response, while the cubic term provides the leading nonlinear correction. The detailed derivation of Equation~\eqref{eq:weak_field_orientation} is presented in Appendix~\ref{app:dipole_orientation}.

\subsection{Angular distribution of a quantum rotor in an external field}
\label{subsec:angular-distribution}

The orientational properties of the rotor are characterized by the angular probability density, which gives the probability of finding the molecular axis in the direction specified by the spherical polar angles \((\theta,\phi)\). In the canonical ensemble, the angular probability density is defined as the diagonal element of the density operator in the angular representation:
\begin{equation}
P(\theta,\phi)
=
\langle\theta,\phi|\hat{\rho}|\theta,\phi\rangle.
\label{eq:defn-angular-density}
\end{equation}
Invoking the spectral representation of the density operator (Equation~\eqref{eq:density-operator}) gives
\begin{align}
P(\theta,\phi)
&=
\sum_{n=0}^{N_{\mathrm{basis}}-1}
p_n
\,
\langle\theta,\phi|\psi_n^{\mathrm{field}}\rangle
\langle\psi_n^{\mathrm{field}}|\theta,\phi\rangle
\nonumber\\
&=
\sum_{n=0}^{N_{\mathrm{basis}}-1}
p_n
\left|
\psi_n^{\mathrm{field}}(\theta,\phi)
\right|^2,
\label{eq:angular-density-spectral}
\end{align}
where
\[
\psi_n^{\mathrm{field}}(\theta,\phi)
=
\langle\theta,\phi|\psi_n^{\mathrm{field}}\rangle
\]
is the angular wavefunction of the \(n\)th field-dressed eigenstate.

\medskip

\noindent
Expressing the field-dressed eigenstates in the field-free rotational basis (Equation~\eqref{eq:state-expansion-global}) yields
\begin{align}
\psi_n^{\mathrm{field}}(\theta,\phi)
&=
\sum_{J,M}
c_{J,M}^{(n)}
\langle\theta,\phi|J,M\rangle
\nonumber\\
&=
\sum_{J,M}
c_{J,M}^{(n)}
Y_{J,M}(\theta,\phi),
\label{eq:field-dressed-angular-wavefunction}
\end{align}
where \(Y_{J,M}(\theta,\phi)\) denotes the spherical harmonic.

\medskip

\noindent
Accordingly, the probability density associated with the \(n\)th field-dressed eigenstate is
\begin{align}
\left|
\psi_n^{\mathrm{field}}(\theta,\phi)
\right|^2
&=
\sum_{J,M}
\sum_{J',M'}
c_{J,M}^{(n)}
c_{J',M'}^{(n)\,*}
Y_{J,M}(\theta,\phi)
Y_{J',M'}^{*}(\theta,\phi).
\label{eq:eigenstate-angular-density}
\end{align}
Substituting Equation~\eqref{eq:eigenstate-angular-density} into Equation~\eqref{eq:angular-density-spectral} leads to
\begin{align}
P(\theta,\phi)
&=
\sum_{n=0}^{N_{\mathrm{basis}}-1}
p_n
\sum_{J,M}
\sum_{J',M'}
c_{J,M}^{(n)}
c_{J',M'}^{(n)\,*}
Y_{J,M}(\theta,\phi)
Y_{J',M'}^{*}(\theta,\phi).
\label{eq:angular-probability-density-general}
\end{align}
Representing the spherical harmonics as
\begin{equation}
Y_{J,M}(\theta,\phi)
=
N_J^M
P_J^M(\cos\theta)
e^{iM\phi},
\label{eq:spherical-harmonic}
\end{equation}
where \(P_J^{M}(\cos\theta)\) denotes the associated Legendre polynomial and normalization constant
\begin{equation}
N_J^M
=
\sqrt{
\frac{2J+1}{4\pi}
\frac{(J-M)!}{(J+M)!}
},
\label{eq:spherical-normalization}
\end{equation}
their product is
\begin{align}
Y_{J,M}(\theta,\phi)
Y_{J',M'}^{*}(\theta,\phi)
&=
N_J^M
N_{J'}^{M'}
P_J^M(\cos\theta)
P_{J'}^{M'}(\cos\theta)
e^{i(M-M')\phi}.
\label{eq:spherical-product}
\end{align}
Since the Hamiltonian is axially symmetric,
\[
[\hat H,\hat J_z]=0,
\]
the magnetic quantum number \(M\) is conserved. Consequently, the field-dressed eigenstates possess a definite value of \(M\), and only terms satisfying \(M=M'\) contribute to Equation~\eqref{eq:angular-probability-density-general}. The azimuthal phase factor therefore becomes
\[
e^{i(M-M')\phi}=1,
\]
implying that the angular probability density is independent of the azimuthal angle.

\medskip

\noindent
The polar-angle probability density is obtained by integrating over the azimuthal angle,
\begin{equation}
P(\theta)
=
\int_0^{2\pi}
P(\theta,\phi)\,d\phi,
\end{equation}
which gives
\begin{align}
P(\theta)
&=
2\pi
\sum_{n=0}^{N_{\mathrm{basis}}-1}
p_n
\sum_M
\sum_{J,J'}
c_{J,M}^{(n)}
c_{J',M}^{(n)\,*}
N_J^M
N_{J'}^M
P_J^M(\cos\theta)
P_{J'}^M(\cos\theta).
\label{eq:angular-distribution-theta}
\end{align}
Introducing the thermal density matrix within each conserved \(M\)-subspace,
\begin{equation}
\rho_{J,J'}^{(M)}
=
\sum_{n=0}^{N_{\mathrm{basis}}-1}
p_n\,
c_{J,M}^{(n)}
c_{J',M}^{(n)\,*},
\label{eq:rhoJJM}
\end{equation}
the angular probability distribution assumes the compact form
\begin{equation}
P(\theta)
=
2\pi
\sum_M
\sum_{J,J'}
\rho_{J,J'}^{(M)}
N_J^M
N_{J'}^M
P_J^M(\cos\theta)
P_{J'}^M(\cos\theta),
\label{eq:angular-distribution-final}
\end{equation}
which provides the thermal orientational distribution of the rotor in the presence of the external electric field.

\paragraph*{Probability Distribution in Terms of \texorpdfstring{$\cos\theta$}{cos theta}}

For an axially symmetric system, it is often convenient to express the orientational probability density in terms of the variable
\begin{equation}
u=\cos\theta,
\qquad
-1\le u\le1.
\end{equation}
Under this transformation,
\begin{equation}
du=-\sin\theta\,d\theta,
\end{equation}
so that the differential solid angle becomes
\begin{equation}
d\Omega
=
\sin\theta\,d\theta\,d\phi
=
-du\,d\phi.
\end{equation}
Reversing the integration limits removes the minus sign, and the probability of finding the molecular axis within the interval \([u,u+du]\) is
\begin{equation}
d\mathcal{P}
=
P(u)\,du,
\end{equation}
where the probability density is defined as
\begin{equation}
P(u)
\equiv
P(\theta)\big|_{u=\cos\theta}.
\label{eq:cos-theta-probability-distribution}
\end{equation}
Substituting Equation~\eqref{eq:angular-distribution-final} into the above definition yields
\begin{equation}
P(u)
=
2\pi
\sum_{M}
\sum_{J,J'}
\rho_{J,J'}^{(M)}
N_J^{M}
N_{J'}^{M}
P_J^{M}(u)
P_{J'}^{M}(u),
\qquad
-1\le u\le1,
\label{eq:cos-theta-probability-distribution-explicit}
\end{equation}
where \(\rho_{J,J'}^{(M)}\) is the thermal density matrix within the conserved \(M\)-subspace.

\medskip

\noindent
The probability density satisfies the normalization condition
\begin{equation}
\int_{-1}^{1}
P(u)\,du
=
1,
\label{eq:normalization-x}
\end{equation}
which is equivalent to
\begin{equation}
\int_{0}^{\pi}
P(\theta)\sin\theta\,d\theta
=
1.
\label{eq:normalization-theta}
\end{equation}

\section{Results and Discussion}
\label{sec:results}

The results presented in this section are obtained using an in-house Python package developed for the exact diagonalization of the Hamiltonian matrix in the \(|J,M\rangle\) basis. The rotational basis is truncated at \(J_{\text{max}}=60\). The resulting field-dressed energy eigenvalues and eigenstates are subsequently used to evaluate the thermodynamic and orientational properties of a linear rigid rotor within the canonical ensemble framework. The analysis focuses on the rotational heat capacity, thermal dipole orientation, and thermal angular distribution of the hydrogen halides \ce{HF}, \ce{HCl}, \ce{HBr}, and \ce{HI}, over a temperature range extending up to \SI{100}{\kelvin}, under static electric fields of \SIlist{100;200;300;400}{\kilo\volt\per\centi\meter}.

\medskip

\noindent
The numerical calculations employ the experimental rotational constants, \(B_0\), and permanent electric dipole moments, \(\mu_0\), corresponding to the ground vibrational state (\(v=0\)). The molecular parameters used throughout this work are summarized in Table~\ref{tab:input_parameters}.

\begin{table}[htbp]
\centering
\caption{Experimental ground-state ($v=0$) rotational constants ($B_0$) and electric dipole moments ($\mu_0$) used as input parameters for the hydrogen halide series.} 
\vspace{1em}
\label{tab:input_parameters}
\begin{tabular}{lllc}
\hline\hline
Molecule & Rotational Constant & Dipole Moment & References \\
         & $B_0$ (cm$^{-1}$)   &  $\mu_0$ (D)  &  \\
\hline
\ce{HF}  & 20.5598  & 1.8265 & \cite{Huber1979,Mason1964,DeLucia1971,muenter1972dipole} \\
\ce{HCl} & 10.44025 & 1.1085 & \cite{rank1962rotational,rank1965molecular,muenter1972dipole} \\
\ce{HBr} & 8.3511   & 0.8280 & \cite{dilonardo1991purerotation,fay1961constants,vandijk1969hyperfine} \\
\ce{HI}  & 6.426    & 0.4477 & \cite{delucia1971submillimeter,vandijk1969hyperfine} \\
\hline\hline
\end{tabular}
\end{table}

\begin{figure}[htbp]
    \centering
    \includegraphics[width=0.8\textwidth]{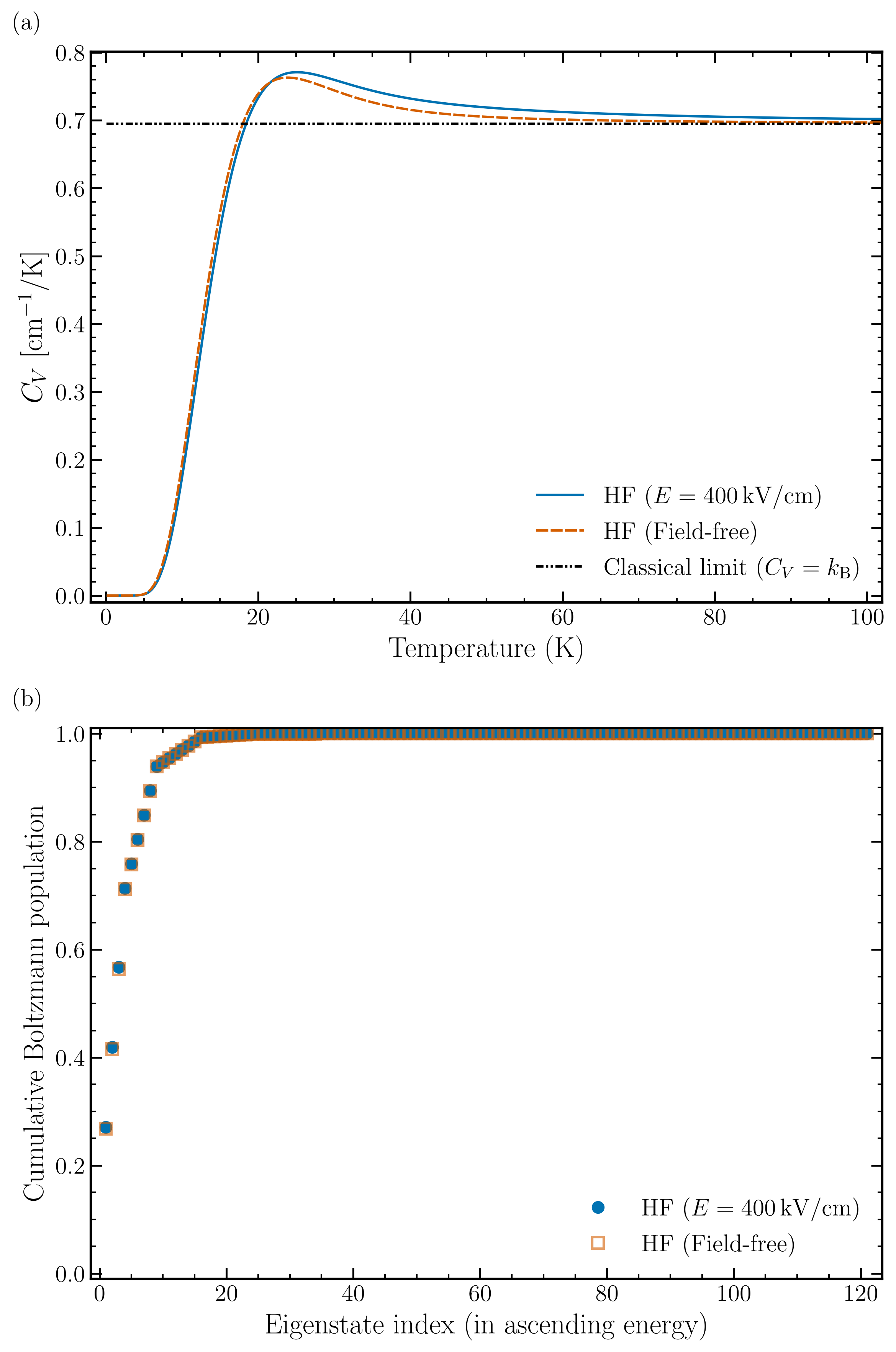}
	\caption{Rotational properties of a rigid \ce{HF} rotor in the absence and presence of a static electric field. (a) Rotational heat capacity, $C_V$, as a function of temperature for the field-free and field-dressed rotors at $E=\SI{400}{\kilo\volt\per\centi\meter}$. The field-free and field-dressed results are shown by the vermillion dashed and blue solid lines, respectively. The black dash--dot--dotted line denotes the classical high-temperature limit. (b) Cumulative Boltzmann population as a function of the eigenstate index at $T=\SI{100}{\kelvin}$. Open vermillion square and filled blue circles correspond to the field-free and field-dressed rotors, respectively.}
    \label{fig:heat-capacity-of-hf}
\end{figure}
\begin{figure}[htbp]
    \centering
    \includegraphics[width=0.8\textwidth]{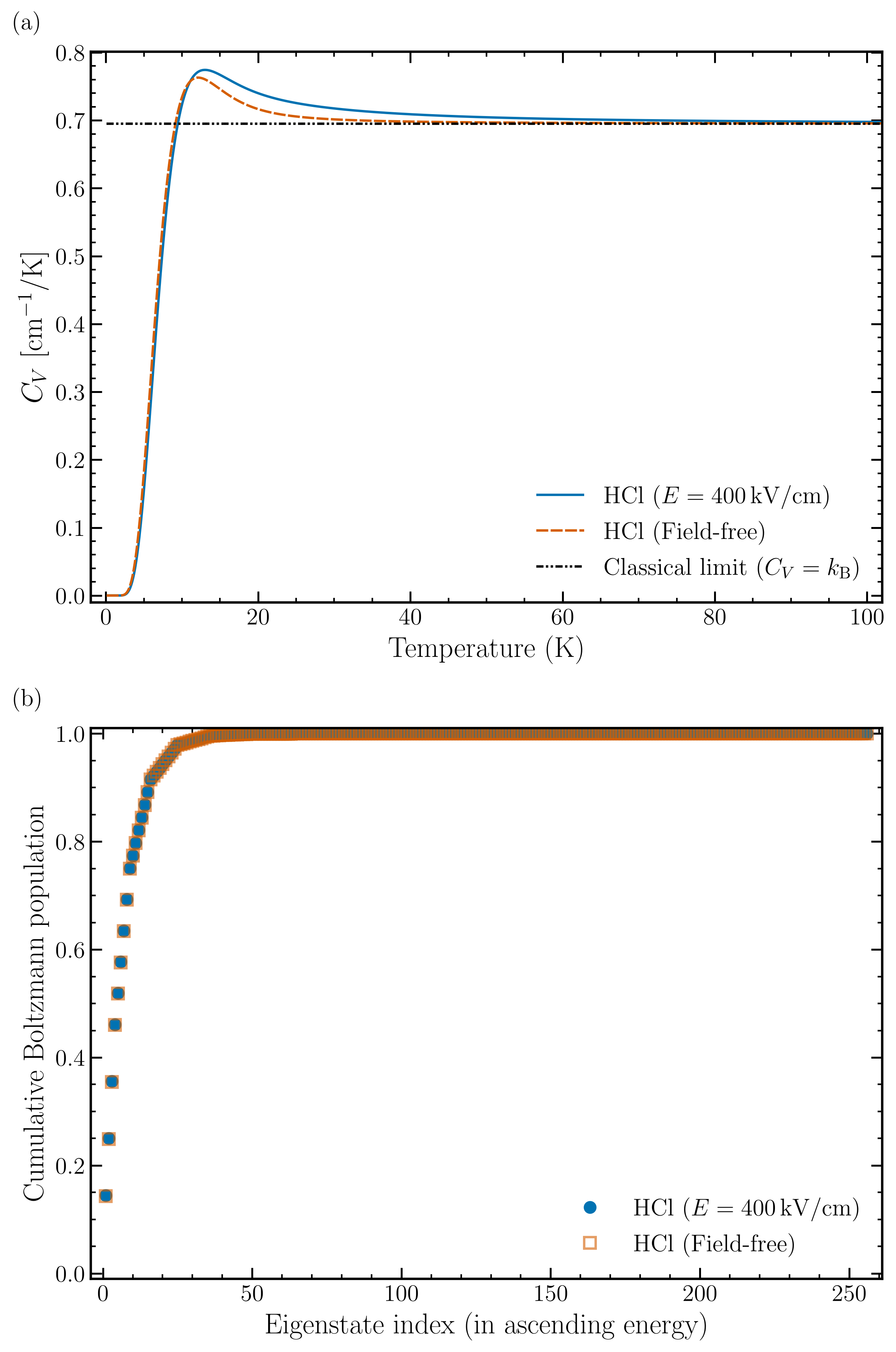}
	\caption{Same as Figure~\ref{fig:heat-capacity-of-hf}, but for the \ce{HCl} rotor, with identical plotting conventions.}
    \label{fig:heat-capacity-of-hcl}
\end{figure}
\begin{figure}[htbp]
    \centering
    \includegraphics[width=0.8\textwidth]{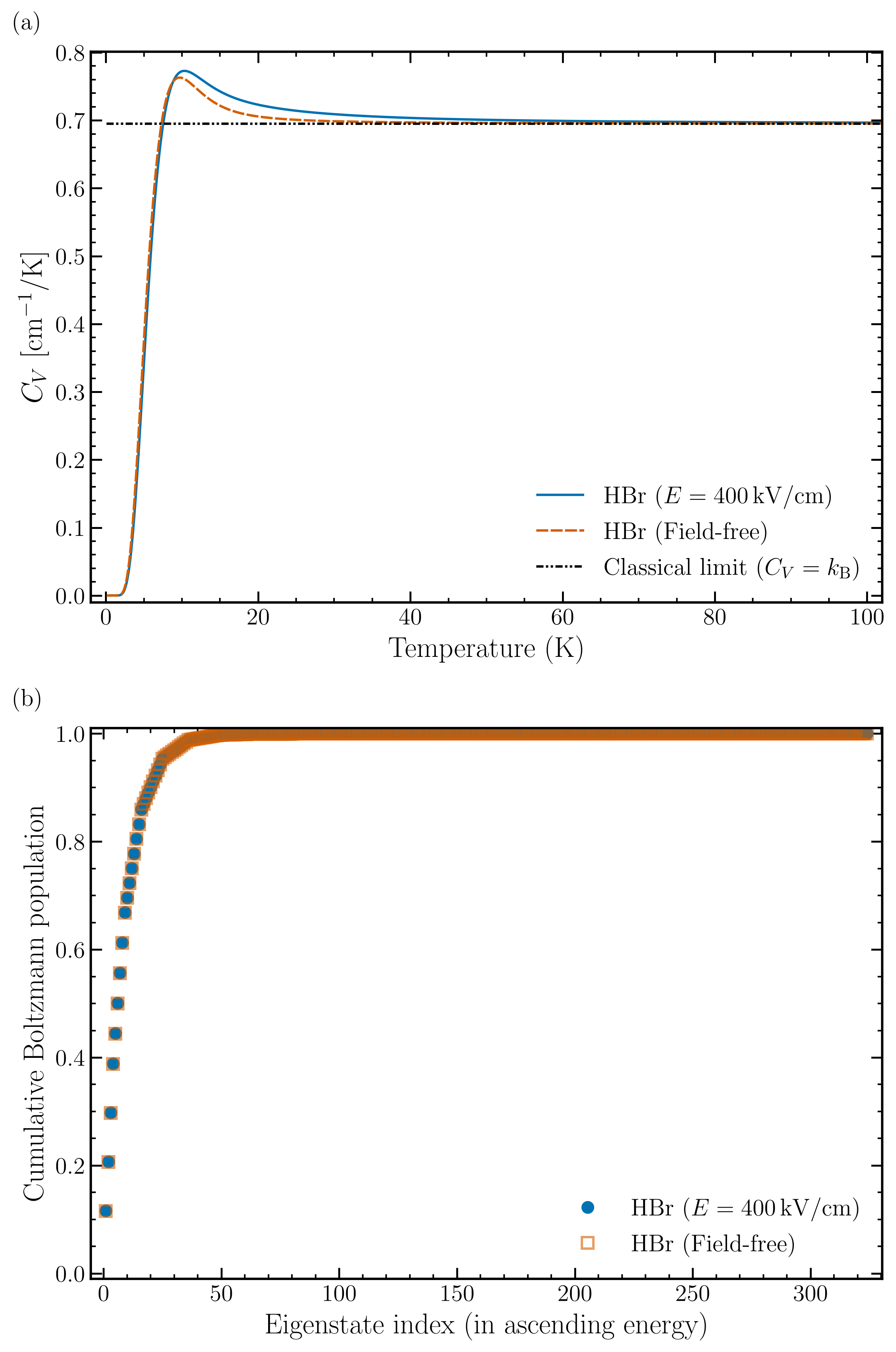}
	\caption{Same as Figure~\ref{fig:heat-capacity-of-hf}, but for the \ce{HBr} rotor, with identical plotting conventions.}
    \label{fig:heat-capacity-of-hbr}
\end{figure}
\begin{figure}[htbp]
    \centering
    \includegraphics[width=0.8\textwidth]{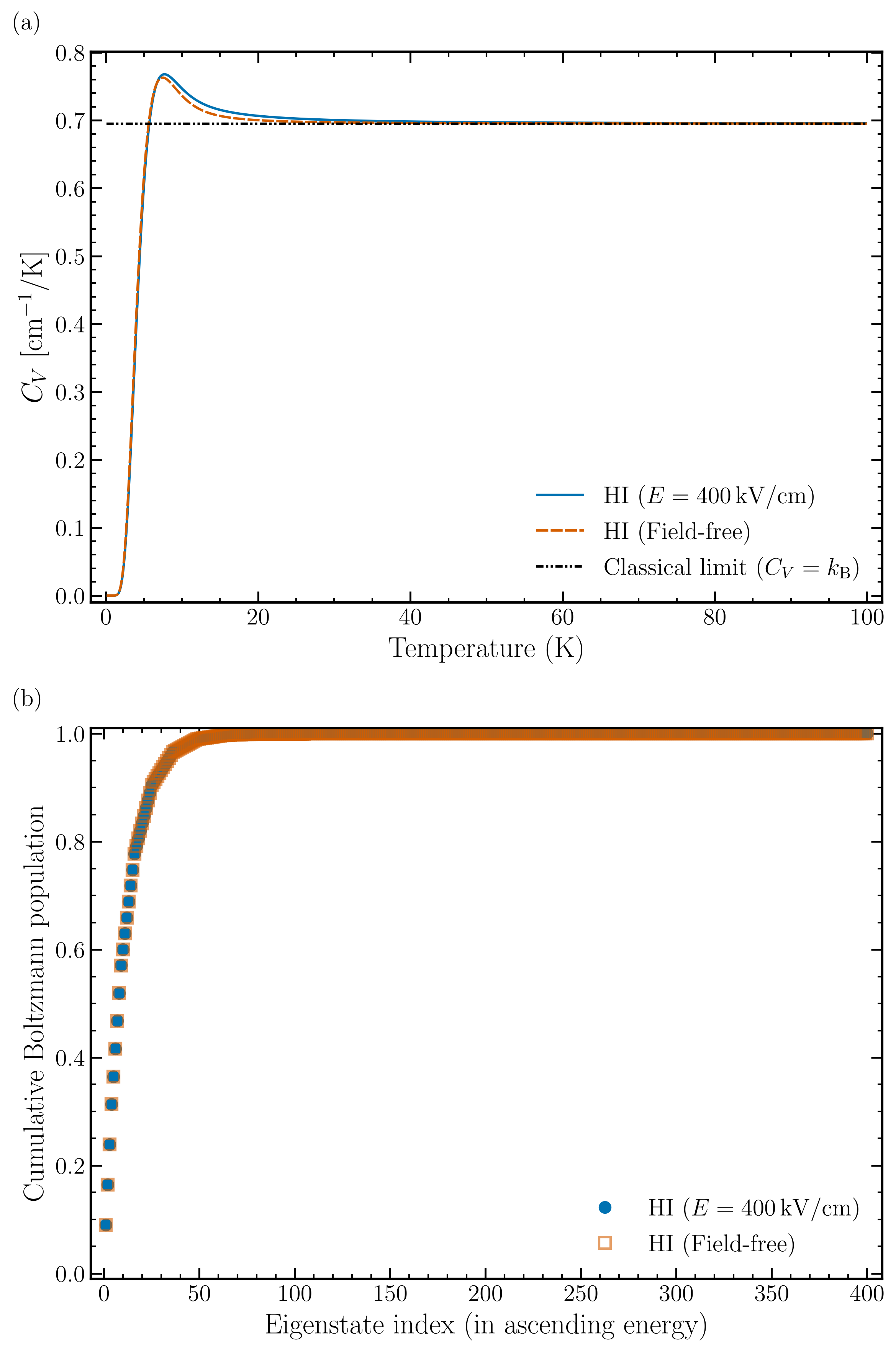}
	\caption{Same as Figure~\ref{fig:heat-capacity-of-hf}, but for the \ce{HI} rotor, with identical plotting conventions.}
    \label{fig:heat-capacity-of-hi}
\end{figure}

\subsection{Variation of heat capacity with temperature and convergence analysis via cumulative Boltzmann population}
\label{subsec:heat-capacity}

\noindent
Panels~(a) of Figures~\ref{fig:heat-capacity-of-hf}, \ref{fig:heat-capacity-of-hcl}, \ref{fig:heat-capacity-of-hbr}, and \ref{fig:heat-capacity-of-hi} compare the rotational heat capacities of the field-free and field-dressed \ce{HF}, \ce{HCl}, \ce{HBr}, and \ce{HI} rotors, respectively, under a static electric field of strength \(E=\SI{400}{\kilo\volt\per\centi\meter}\). The applied electric field lifts the degeneracy of the field-free rotational energy levels, except for the symmetry-related degeneracy between states with \(+M\) and \(-M\), and lowers the energy of the ground state. This field-induced modification of the rotational spectrum consequently alters the excitation energies and the associated thermal population distribution. At sufficiently low temperatures, the population remains predominantly confined to the lowest field-dressed state, as the available thermal energy is insufficient to appreciably populate the excited rotational states. The resulting suppression of thermal excitations leads to small energy fluctuations and, consequently, a very small rotational heat capacity. Thus, in the low-temperature regime, the heat capacity of the field-dressed rotor remains below that of its corresponding field-free counterpart.

\medskip

\noindent
As the temperature increases, thermal excitation of the low-lying Stark-shifted rotational states becomes increasingly significant. The resulting redistribution of the Boltzmann population among the accessible energy levels leads to an increase in both the mean internal energy and its fluctuations. The latter are directly related to the heat capacity through the energy-fluctuation relation given in Equation~\eqref{eq:heat-capacity}. Consequently, \(C_V\) increases rapidly and develops a Schottky-type maximum~\cite{Kittel1980,Westrum1988}. In the presence of an electric field, the additional energy scale associated with the dipole--field interaction, \(\mu E\), modifies the characteristic excitation energies and shifts the heat-capacity maximum towards higher temperatures. The field-induced restructuring of the rotational spectrum also produces a broader heat-capacity profile compared with the field-free case. Although \(C_V\) remains lower than that of the field-free rotor on the low-temperature side of the maximum, the peak height can exceed its field-free counterpart. This enhancement arises from the contributions of the Stark-shifted energy levels, which facilitate thermal population redistribution over a wider temperature interval.

\medskip

\noindent
Beyond the heat-capacity maximum, the field-dressed heat capacity remains higher than the field-free value over an intermediate temperature range. This behavior reflects the continued redistribution of the thermal population among the Stark-shifted rotational levels. At sufficiently high temperatures, when the thermal energy becomes much larger than the characteristic dipole--field interaction energy, \(k_{\mathrm B}T\gg\mu E\), the relative influence of the electric field progressively diminishes. Consequently, the difference between the field-free and field-dressed heat capacities gradually decreases. In the high-temperature limit, where thermal excitation also exceeds the characteristic rotational energy scale, both systems approach the classical equipartition limit, \(C_V\rightarrow k_{\mathrm B}\) per molecule (or \(C_V\rightarrow R\) on a molar basis).

\medskip

\noindent
While panel~(a) illustrates the physical behaviour of the rotational heat capacity, it is essential to establish the numerical convergence of the calculated thermodynamic properties across the entire temperature range and for all electric-field strengths considered. This verification is particularly important under the most demanding conditions, namely, at the highest temperature and electric-field strength, where an increasing number of rotational states become thermally accessible and an inadequate truncation of the Boltzmann summation may lead to inaccuracies in the calculated thermodynamic quantities. Panel~(b) therefore presents the cumulative Boltzmann population as a direct measure of the convergence of the partition function. All calculations in this panel are performed at \(T=\SI{100}{\kelvin}\), corresponding to the upper limit of the temperature range considered, and at \(E=\SI{400}{\kilo\volt\per\centi\meter}\), the maximum electric-field strength considered in panel~(a). Both field-free and field-dressed results are included for comparison. The cumulative population associated with the lowest \(N\) eigenstates is defined as
\begin{equation}
P_{\mathrm{cum}}(N)
=
\frac{\displaystyle\sum_{i=0}^{N} e^{-\beta \Delta_i}}
{\displaystyle\sum_{i=0}^{N_{\mathrm{basis}}} e^{-\beta \Delta_i}},
\label{eq:cum_population}
\end{equation}
where \(\Delta_i\) is defined in Equation~\eqref{eq:scaled_energy}, and \(N_{\mathrm{basis}}\) is given by Equation~\eqref{eq:Nbasis_calculation}. The Boltzmann summation is considered converged when
\begin{equation}
P_{\mathrm{cum}}(N) \geq 1-\varepsilon,
\label{eq:cum_convergence}
\end{equation}
with \(\varepsilon=10^{-16}\). Thus, the retained eigenstates account for at least \(1-10^{-16}\) of the total Boltzmann population, while states with negligibly small thermal weights do not contribute appreciably to the calculated thermodynamic properties.

\medskip

\noindent
As shown in panel~(b), the cumulative Boltzmann populations converge rapidly and exhibit nearly identical behaviour for the field-free and field-dressed systems. The number of thermally relevant eigenstates increases systematically from \ce{HF} to \ce{HI}, with approximately 120, 260, 320, and 400 eigenstates contributing significantly to the Boltzmann population for \ce{HF}, \ce{HCl}, \ce{HBr}, and \ce{HI}, respectively. This trend can be attributed to the decrease in the rotational constant and the resulting reduction in the rotational energy-level spacing for the heavier hydrogen halides, which allows a larger number of rotational states to become thermally accessible. The close agreement between the field-free and field-dressed cumulative population curves further indicates that the applied electric field does not substantially alter the number of eigenstates required to account for the thermally relevant population. Since the convergence analysis is performed under the most demanding conditions considered in this work, corresponding to the highest temperature and strongest electric field, it provides a stringent assessment of the basis truncation. 

\medskip

\noindent
It is important to note that nearly identical cumulative Boltzmann populations do not necessarily imply identical heat capacities. While the cumulative population indicates the completeness of the truncated basis, the heat capacity depends on the thermal fluctuations in the internal energy, as given by Equation~\eqref{eq:heat-capacity}. The electric field modifies the rotational energy spectrum through the Stark interaction, thereby changing the energy-level spacings and associated thermal energy fluctuations. Consequently, appreciable differences in heat capacity can arise even when the cumulative populations are nearly identical. The independent convergence checks of the thermodynamic observables confirm that these differences originate from the physical modification of the rotational spectrum rather than from basis truncation.

\begin{figure}[htbp]
    \centering
    \includegraphics[width=0.8\textwidth]{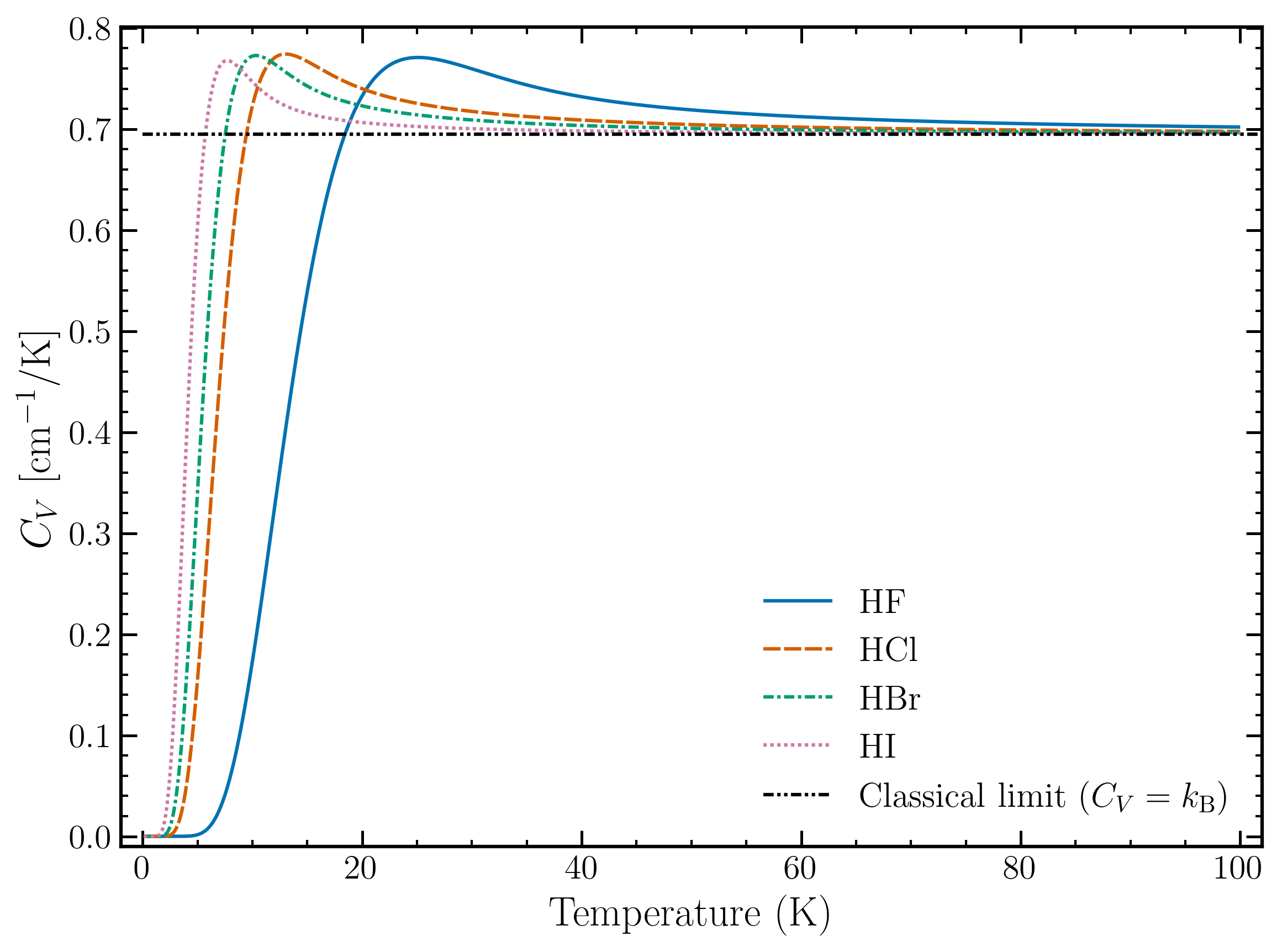}
    \caption{Temperature dependence of the rotational heat capacity, \(C_V\), of \ce{HF}, \ce{HCl}, \ce{HBr}, and \ce{HI} in a static electric field of \SI{400}{\kilo\volt\per\centi\meter}, calculated by exact diagonalization of the field-dependent rigid-rotor Hamiltonian. Different line styles distinguish the four molecular species. The black dash-dotted horizontal line denotes the classical high-temperature equipartition limit, \(C_V=k_{\mathrm B}\).}
    \label{fig:heat-capacity-of-all-molecules}
\end{figure}

\medskip

\noindent
Figure~\ref{fig:heat-capacity-of-all-molecules} compares the temperature dependence of the rotational heat capacities of the linear rotor molecules \ce{HF}, \ce{HCl}, \ce{HBr}, and \ce{HI} in a static electric field of \SI{400}{\kilo\volt\per\centi\meter}. A systematic trend is observed across this molecular series. From \ce{HF} to \ce{HI}, the rotational constant \(B\) decreases with increasing molecular moment of inertia, resulting in progressively smaller separations between successive rotational energy levels. Consequently, excited rotational states become thermally accessible at lower temperatures, leading to a systematic shift of the heat-capacity maximum towards lower temperatures along the series \ce{HF} \(\rightarrow\) \ce{HCl} \(\rightarrow\) \ce{HBr} \(\rightarrow\) \ce{HI}.

\medskip

\noindent
This systematic behaviour indicates that the characteristic temperature scale governing the rotational heat-capacity response is primarily determined by the rotational energy scale, characterized by the rotational temperature, \(\theta_{\mathrm{rot}}=hcB/k_{\mathrm B}\), where \(B\) is expressed in wavenumber units. Accordingly, molecules with smaller rotational constants exhibit appreciable thermal excitation of rotational states at lower temperatures, whereas molecules with larger rotational constants require higher temperatures to achieve comparable thermal population of excited rotational states. Nevertheless, under an applied electric field, the detailed heat-capacity profile is also influenced by the relative strength of the dipole--field interaction, characterized by the dimensionless parameter \(\eta=\mu E/(hcB)\). Thus, both the rotational energy scale and the relative field-induced perturbation contribute to the observed thermodynamic behaviour. The high-temperature behaviour and the approach towards the classical equipartition limit, \(C_V\rightarrow k_{\mathrm B}\) per molecule, are discussed separately for the individual molecular systems in Figures~\ref{fig:heat-capacity-of-hf}, \ref{fig:heat-capacity-of-hcl}, \ref{fig:heat-capacity-of-hbr}, and \ref{fig:heat-capacity-of-hi}.

\subsection{Temperature and electric-field dependence of the dipole orientation}
\label{subsec:cost}

\begin{figure}[htbp]
    \centering
    \includegraphics[width=\textwidth]{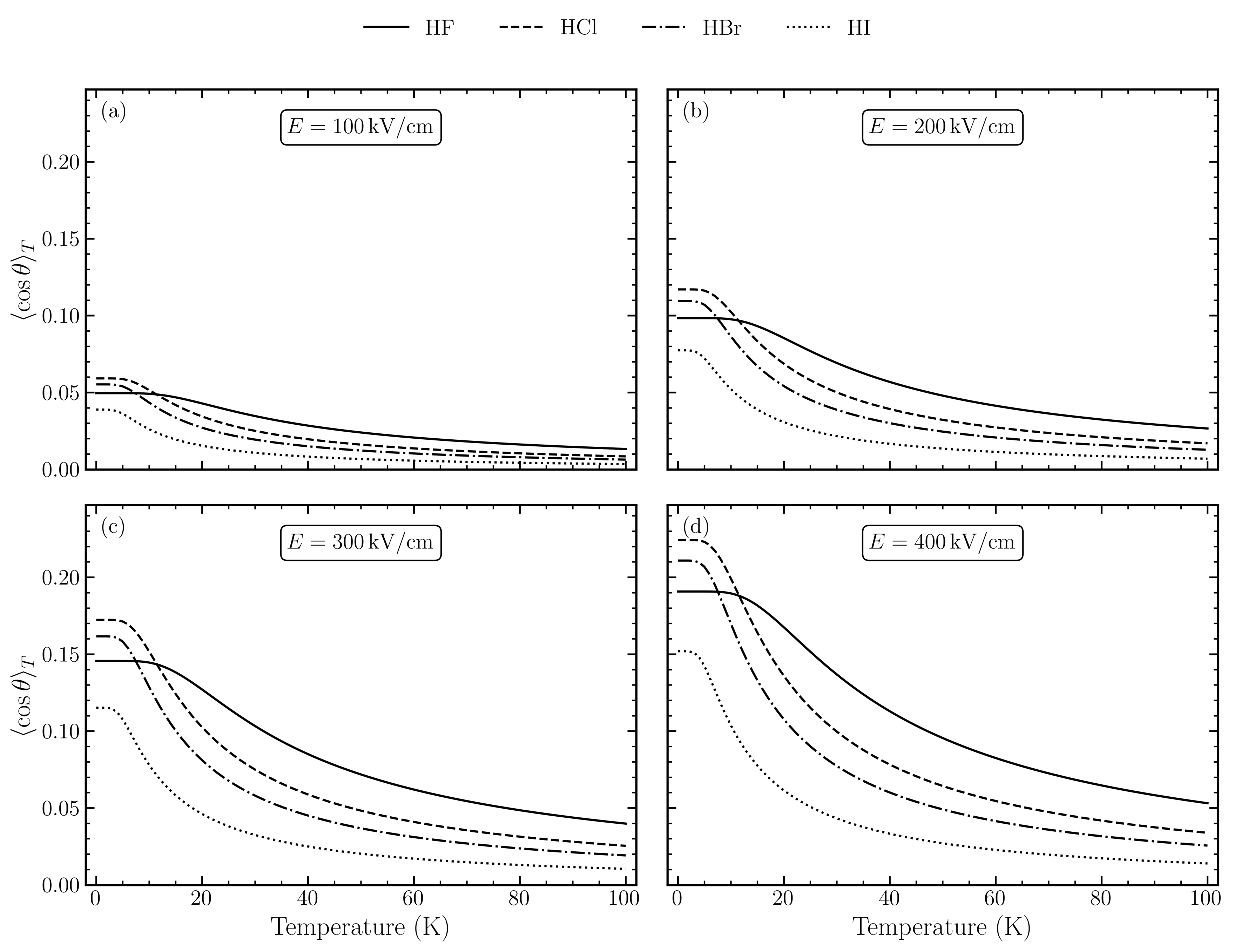}
    \caption{Temperature dependence of the thermal dipole orientation, \(\langle\cos\theta\rangle_T\), for \ce{HF}, \ce{HCl}, \ce{HBr}, and \ce{HI} at applied electric fields of (a) \(100\), (b) \(200\), (c) \(300\), and (d) \(\SI{400}{\kilo\volt\per\centi\metre}\). The results illustrate the competition between field-induced dipole orientation and thermal rotational excitation.}
    \label{fig:thermal_dipole_orientation}
\end{figure}

Figure~\ref{fig:thermal_dipole_orientation} presents the temperature dependence of the thermal dipole orientation, \(\ev{\cos\theta}_T\), for \ce{HF}, \ce{HCl}, \ce{HBr}, and \ce{HI} under external electric fields of \(100\), \(200\), \(300\), and \(\SI{400}{\kilo\volt\per\centi\metre}\), shown in panels~(a)--(d), respectively. The thermal dipole orientation is evaluated using the canonical-ensemble expression given in Equation~\eqref{eq:thermal-dipole-final} and quantifies the ensemble-averaged alignment of the molecular dipole moment with the applied electric field.

\medskip

\noindent
For all four molecules, \(\ev{\cos\theta}_T\) decreases monotonically with increasing temperature, while increasing systematically with the applied electric-field strength, as evident from panels~(a)--(d). This behavior reflects the competition between the field-induced Stark interaction and thermal excitation. As described by Equation~\eqref{eq:stark-interaction-term}, the Stark interaction energetically favors molecular orientations with positive \(\cos\theta\), thereby producing a preferential orientation of the molecular dipole along the applied electric field.

\medskip

\noindent
At low temperatures, the Boltzmann population is dominated by the lowest-energy field-dressed rotational states. These states acquire orientational character through their interaction with the external field, resulting in a finite positive value of \(\ev{\cos\theta}_T\). Increasing the field strength enhances the Stark interaction and consequently modifies both the energies and orientational properties of the field-dressed states. The increased orientational bias of the low-energy states therefore leads to a larger thermal average of \(\cos\theta\) at a given temperature.

\medskip

\noindent
As the temperature increases, higher-energy field-dressed rotational states become progressively populated. Because these states possess different orientational responses, their increasing contributions alter the Boltzmann-weighted ensemble average and reduce the net molecular orientation. This accounts for the gradual reduction in the field dependence of \(\ev{\cos\theta}_T\) at elevated temperatures.

\medskip

\noindent
In the high-temperature regime, where the thermal energy \(k_{\mathrm{B}}T\) is large compared with the characteristic Stark energy \(\mu E\), thermal excitation dominates the field-induced orientational bias. The rotational population consequently approaches an effectively isotropic distribution, and the ensemble-averaged orientation tends toward zero,
\[
\langle\cos\theta\rangle_T \rightarrow 0,
\qquad T\rightarrow\infty.
\]

\medskip

\noindent
A notable feature of Figure~\ref{fig:thermal_dipole_orientation} is the temperature-dependent ordering of the molecular orientations. At low temperatures, the orientation follows
\[
\ce{HCl} > \ce{HBr} > \ce{HF} > \ce{HI}
\]
for all the electric fields considered. This ordering is governed primarily by the relative strength of the Stark interaction compared with the rotational energy scale, which is characterized by the dimensionless parameter
$\eta=\frac{\mu E}{hcB}$.
The corresponding values of \(\eta\), together with the calculated thermal dipole orientations, are listed in Table~\ref{tab:dipole_orientation}. For example, at \(T=\SI{0.01}{\kelvin}\) and \(E=\SI{400}{\kilo\volt\per\centi\metre}\), the values of \(\eta\) for \ce{HF}, \ce{HCl}, \ce{HBr}, and \ce{HI} are \(0.5966\), \(0.7131\), \(0.6659\), and \(0.4679\), respectively. The corresponding values of \(\ev{\cos\theta}_T\), denoted by \(\langle\cos\theta\rangle_T^{\mathrm{ED}}\), are \(0.190806\), \(0.224289\), \(0.210917\), and \(0.151972\), respectively. Thus, the ordering of \(\eta\) is
\[
\eta_{\ce{HCl}}>\eta_{\ce{HBr}}>\eta_{\ce{HF}}>\eta_{\ce{HI}},
\]
which is in direct correspondence with the ordering of the calculated thermal dipole orientations.

\medskip

\noindent
Although \ce{HF} possesses the largest permanent dipole moment among the four molecules, its substantially larger rotational constant \(B\) reduces the relative strength of the Stark interaction. In contrast, \ce{HCl} combines a relatively large dipole moment with a considerably smaller rotational constant, resulting in the largest value of \(\eta\) and, consequently, the strongest low-temperature orientation. For \ce{HI}, the relatively small permanent dipole moment limits the Stark interaction, and this effect is not compensated by its small rotational constant, leading to the weakest orientation among the four molecules.

\medskip

\noindent
The molecular ordering changes with increasing temperature. The orientations of \ce{HCl} and \ce{HBr} decrease more rapidly with temperature than that of \ce{HF}, resulting in crossovers at intermediate temperatures. The larger rotational constant of \ce{HF} leads to wider spacings between its rotational energy levels, thereby suppressing the thermal population of higher-energy rotational states and allowing its orientational response to persist to higher temperatures. Consequently, the orientation of \ce{HF} exceeds that of \ce{HBr} at approximately \(\SI{7}{\kelvin}\) and that of \ce{HCl} at approximately \(\SI{12}{\kelvin}\). 

\begin{table}[h!]
\centering
\caption{Comparison of the dipole orientation obtained from exact diagonalization and perturbation theory at $T=0.01$~K. The analytical ground-state orientation, $\ev{\cos\theta}_0^{\mathrm{PT}}$, is calculated from Equation~\eqref{eq:weak_field_orientation}, whereas the numerical thermal orientation, $\ev{\cos\theta}_T^{\mathrm{ED}}$, is obtained by exact diagonalization of the field-dressed Hamiltonian in Equation~\eqref{eq:thermal-dipole-final}. The dimensionless interaction parameter is $\eta=\mu E/hcB$, and the absolute deviation between the two results is defined as $\Delta=\left|\ev{\cos\theta}_T^{\mathrm{ED}}-\ev{\cos\theta}_0^{\mathrm{PT}}\right|$.}
\begin{tabular}{cccccc}
\hline
Molecule &
$E$ (kV/cm) &
$\eta=\mu E/hcB$ &
$\ev{\cos\theta}_T^{\rm ED}$ &
$\ev{\cos\theta}_0^{\rm PT}$ &
$\Delta$ \\
\hline
HF  & 100 & 0.1492 & 0.049585 & 0.049628 & $4.24\times10^{-5}$ \\
HF  & 200 & 0.2983 & 0.098377 & 0.098702 & $3.25\times10^{-4}$ \\
HF  & 300 & 0.4475 & 0.145651 & 0.146671 & $1.02\times10^{-3}$ \\
HF  & 400 & 0.5966 & 0.190806 & 0.192980 & $2.17\times10^{-3}$ \\
\hline
HCl & 100 & 0.1783 & 0.059194 & 0.059266 & $7.20\times10^{-5}$ \\
HCl & 200 & 0.3565 & 0.117046 & 0.117587 & $5.41\times10^{-4}$ \\
HCl & 300 & 0.5348 & 0.172377 & 0.174020 & $1.64\times10^{-3}$ \\
HCl & 400 & 0.7131 & 0.224289 & 0.227620 & $3.33\times10^{-3}$ \\
\hline
HBr & 100 & 0.1665 & 0.055303 & 0.055362 & $5.87\times10^{-5}$ \\
HBr & 200 & 0.3329 & 0.109510 & 0.109955 & $4.45\times10^{-4}$ \\
HBr & 300 & 0.4994 & 0.161640 & 0.163011 & $1.37\times10^{-3}$ \\
HBr & 400 & 0.6659 & 0.210917 & 0.213759 & $2.84\times10^{-3}$ \\
\hline
HI  & 100 & 0.1170 & 0.038927 & 0.038948 & $2.06\times10^{-5}$ \\
HI  & 200 & 0.2340 & 0.077468 & 0.077628 & $1.60\times10^{-4}$ \\
HI  & 300 & 0.3509 & 0.115258 & 0.115776 & $5.17\times10^{-4}$ \\
HI  & 400 & 0.4679 & 0.151972 & 0.153123 & $1.15\times10^{-3}$ \\
\hline
\end{tabular}
\label{tab:dipole_orientation}
\end{table}

\noindent
To assess the accuracy of the calculated thermal dipole orientation and the applicability of the weak-field approximation, the results obtained from Equation~\eqref{eq:thermal-dipole-final} at \(T=\SI{0.01}{\kelvin}\) are compared with the corresponding third-order perturbative predictions from Equation~\eqref{eq:weak_field_orientation}.
As shown in Table~\ref{tab:dipole_orientation}, the exact-diagonalization and perturbative results exhibit close agreement for all four molecules. The absolute deviation is of the order of \(10^{-5}\) at \(E=\SI{100}{\kilo\volt\per\centi\metre}\) and remains below \(3.4\times10^{-3}\) at \(E=\SI{400}{\kilo\volt\per\centi\metre}\). The deviation increases systematically with the dimensionless interaction parameter \(\eta=\mu E/hcB\), indicating the growing contribution of higher-order Stark effects that are neglected in the weak-field perturbative treatment.

\subsection{Temperature and electric-field dependence of the angular probability density}
\label{subsec:angular-probability-density}

While the thermal dipole orientation, $\langle\cos\theta\rangle_T$, discussed in Section~\ref{subsec:cost} provides a quantitative measure of the average orientation of field-dressed linear rotors, it does not fully describe their orientational distributions. A more comprehensive characterization is provided by the angular probability density $P(u)$, defined in Equation~\eqref{eq:cos-theta-probability-distribution-explicit}, where $u=\cos\theta$, with $\theta$ denoting the angle between the molecular axis and the applied electric field ($-1\leq u\leq 1$). In the absence of an external electric field, the rotor exhibits an isotropic orientational distribution, corresponding to $P(u)=1/2$. Deviations from this uniform distribution reflect field-induced orientational anisotropy, with an enhancement toward $u=1$ indicating a preference for orientations parallel to the electric-field direction.

\medskip

\begin{figure}[htbp]
    \centering
    \includegraphics[width=0.65\textwidth]{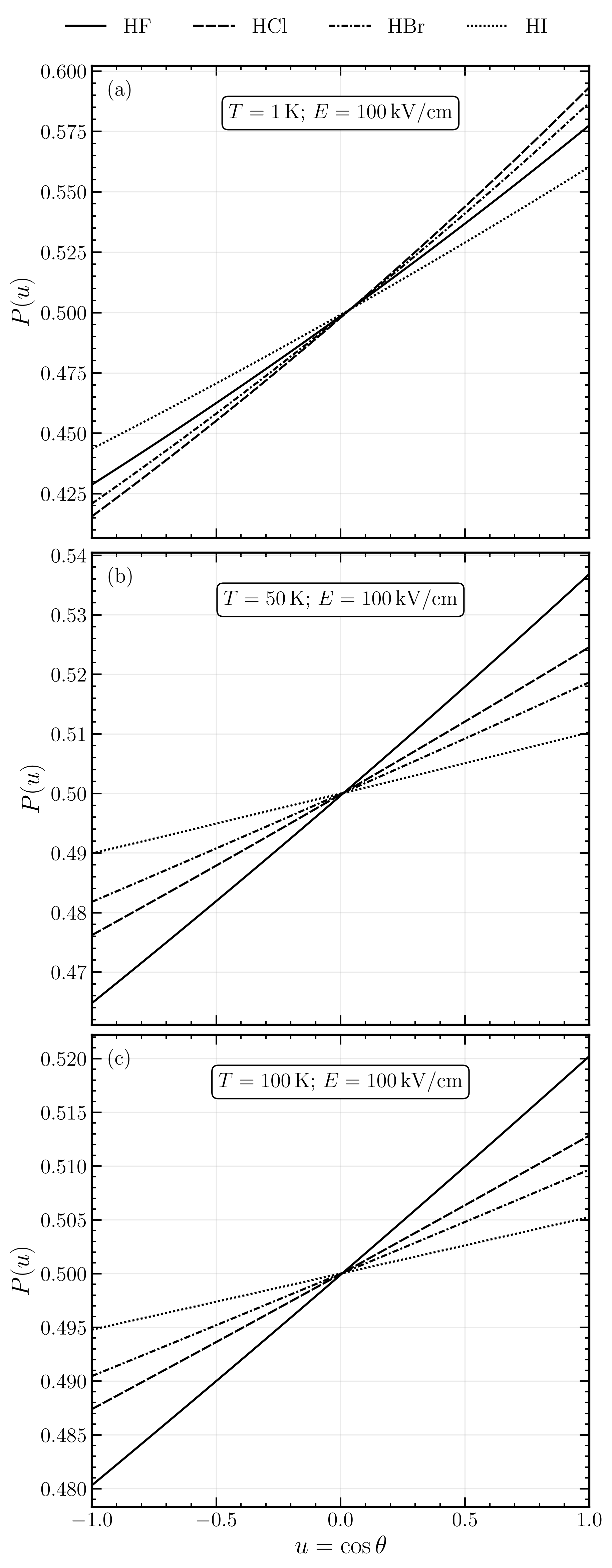}
    \caption{Angular probability density $P(u)$ as a function of $u=\cos\theta$ for the field-dressed linear rotors at $E=\SI{100}{\kilo\volt\per\centi\meter}$ and temperatures of \SI{1}{\kelvin}, \SI{50}{\kelvin}, and \SI{100}{\kelvin}, shown in panels~(a)--(c), respectively. Solid, dashed, dash-dotted, and dotted lines correspond to \ce{HF}, \ce{HCl}, \ce{HBr}, and \ce{HI}, respectively.}
    \label{fig:angular-probability-density-vs-temperature1}
\end{figure}

\begin{figure}[htbp]
    \centering
    \includegraphics[width=0.65\textwidth]{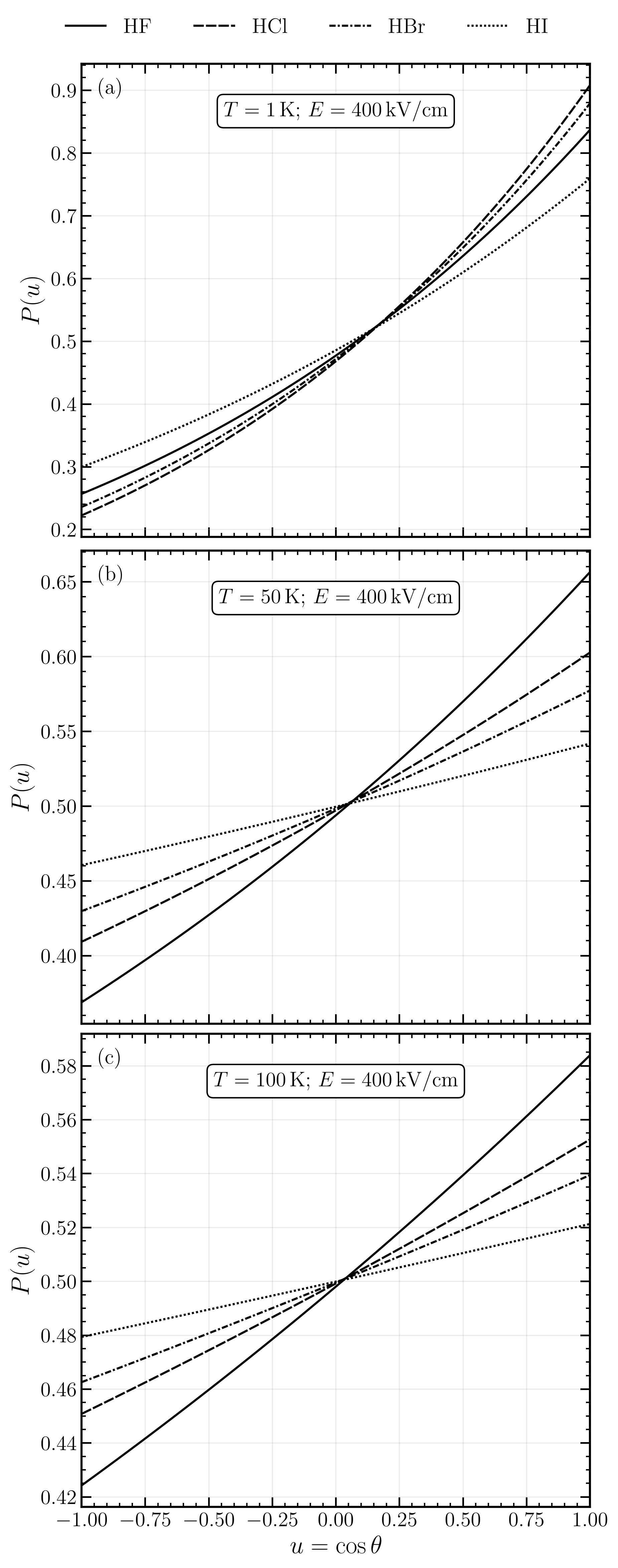}
    \caption{Same as Fig.~\ref{fig:angular-probability-density-vs-temperature1}, but for $E=\SI{400}{\kilo\volt\per\centi\meter}$.}
    \label{fig:angular-probability-density-vs-temperature2}
\end{figure}

\noindent
Figures~\ref{fig:angular-probability-density-vs-temperature1} and \ref{fig:angular-probability-density-vs-temperature2} show the angular probability densities of \ce{HF}, \ce{HCl}, \ce{HBr}, and \ce{HI} at electric-field strengths of $\SI{100}{\kilo\volt\per\centi\meter}$ and $\SI{400}{\kilo\volt\per\centi\meter}$, respectively, for temperatures of $\SI{1}{\kelvin}$, $\SI{50}{\kelvin}$, and $\SI{100}{\kelvin}$. At $E=\SI{100}{\kilo\volt\per\centi\meter}$ and $T=\SI{1}{\kelvin}$ [Figure~\ref{fig:angular-probability-density-vs-temperature1}(a)], the distributions exhibit their largest deviations from the isotropic limit, with $P(u)$ increasing toward $u=1$. The corresponding endpoint values, $P(1)$, are approximately $0.595$, $0.585$, $0.577$, and $0.560$ for \ce{HCl}, \ce{HBr}, \ce{HF}, and \ce{HI}, respectively. These values indicate the strongest probability accumulation near parallel alignment for \ce{HCl}, followed by \ce{HBr}, \ce{HF}, and \ce{HI}. Upon increasing the temperature to $\SI{50}{\kelvin}$ and $\SI{100}{\kelvin}$ [Figures~\ref{fig:angular-probability-density-vs-temperature1}(b) and (c)], the distributions progressively approach the isotropic limit, indicating a reduction in field-induced orientational anisotropy. The relative ordering also changes at these higher temperatures, with \ce{HF} exhibiting the largest endpoint probability density, followed by \ce{HCl}, \ce{HBr}, and \ce{HI}.

\medskip

\noindent
The effect of increasing the electric-field strength is evident from Figure~\ref{fig:angular-probability-density-vs-temperature2}. At $E=\SI{400}{\kilo\volt\per\centi\meter}$ and $T=\SI{1}{\kelvin}$ [Figure~\ref{fig:angular-probability-density-vs-temperature2}(a)], the distributions exhibit substantially greater anisotropy than those obtained at $\SI{100}{\kilo\volt\per\centi\meter}$, as reflected by their enhanced accumulation of probability near $u=1$. The corresponding values of $P(1)$ increase to approximately $0.90$, $0.89$, $0.82$, and $0.76$ for \ce{HBr}, \ce{HCl}, \ce{HF}, and \ce{HI}, respectively. Notably, the relative ordering of \ce{HBr} and \ce{HCl} is reversed compared with that at the lower field strength. This indicates that their relative orientational responses depend on the applied field strength. At $\SI{50}{\kelvin}$ [Figure~\ref{fig:angular-probability-density-vs-temperature2}(b)], the distributions become considerably less anisotropic owing to the increased thermal population of rotational states. This tendency is further pronounced at $\SI{100}{\kelvin}$ [Figure~\ref{fig:angular-probability-density-vs-temperature2}(c)], where the distributions approach the isotropic limit. Nevertheless, a finite degree of orientational anisotropy persists, as indicated by the endpoint values $P(1)\approx 0.585$, $0.553$, $0.539$, and $0.521$ for \ce{HF}, \ce{HCl}, \ce{HBr}, and \ce{HI}, respectively.

\medskip

\noindent
The observed behaviour reflects the competition between electric-field-induced orientational alignment and thermal rotational excitation. Increasing the electric-field strength enhances the dipole--field interaction, thereby favouring molecular orientations parallel to the field, whereas increasing temperature promotes the population of higher rotational states and progressively weakens the orientational anisotropy. The distinct responses of the four molecular species arise from the interplay between their permanent dipole moments and rotational constants. This competition can be described in terms of two dimensionless parameters,
\begin{equation}
\eta=\frac{\mu E}{hcB},
\qquad
\tau=\frac{k_{\mathrm B}T}{hcB},
\label{eq:dimensionless-field-temperature}
\end{equation}
where $B$ is the rotational constant expressed in $\mathrm{cm}^{-1}$, $\mu E$ represents the dipole--field interaction energy, and $k_{\mathrm B}T$ is the thermal energy. The parameters $\eta$ and $\tau$ characterize the relative strengths of the electric-field interaction and thermal excitation, respectively, with respect to the rotational energy scale $hcB$. Consequently, the molecular dependence of the angular probability density cannot be rationalized solely in terms of the permanent dipole moment. Instead, the observed temperature- and field-dependent orientational behaviour results from the combined influence of the dipole moment, rotational constant, electric-field strength, and temperature.

\section{Conclusion}
\label{sec:conclusion}

In this work, an exact quantum-statistical framework has been developed to investigate polar linear rigid rotors subjected to a static electric field. The matrix elements of the dipole--field interaction were analytically derived in the $\ket{J,M}$ basis using spherical harmonics and angular-momentum coupling relations, yielding an explicit representation of the field-dressed rotational Hamiltonian. Exact diagonalization of this Hamiltonian provided the field-dependent eigenvalues and eigenfunctions, which were subsequently employed to calculate the rotational heat capacity, thermal dipole orientation, and angular probability density of \ce{HF}, \ce{HCl}, \ce{HBr}, and \ce{HI}.

\medskip

\noindent
The results reveal a substantial influence of the electric field on the rotational spectrum and the associated thermodynamic and orientational properties. The rotational heat capacity exhibits a characteristic non-monotonic temperature dependence, with the Schottky-type maximum shifting systematically toward lower temperatures along the molecular series from \ce{HF} to \ce{HI}. The thermal dipole orientation increases with electric-field strength and decreases with temperature owing to the progressive thermal population of less-oriented rotational states. A temperature-dependent crossover in the molecular ordering is also observed: below approximately $\SI{12}{\kelvin}$, the orientation follows $\mathrm{HCl > HBr > HF > HI}$, whereas above this temperature, the ordering changes to $\mathrm{HF > HCl > HBr > HI}$. This crossover highlights the combined influence of molecular dipole moments and rotational constants in determining the orientational response.

\medskip

\noindent
The angular probability densities calculated at $\SI{1}{\kelvin}$, $\SI{50}{\kelvin}$, and $\SI{100}{\kelvin}$ provide further insight into the field- and temperature-dependent orientational behaviour. Increasing the electric-field strength enhances the accumulation of probability near the field direction, whereas increasing temperature progressively suppresses the orientational anisotropy, driving the distributions toward the isotropic limit, $P(u)=1/2$. Thus, the thermal dipole orientation and angular probability density offer complementary descriptions of field-induced molecular alignment.

\medskip

\noindent
Furthermore, the ground-state dipole orientation obtained from exact diagonalization was compared with the corresponding second-order perturbation-theory result. Good agreement in the weak-field regime confirms the validity of the perturbative treatment under these conditions, while increasing deviations at stronger fields reflect the growing importance of higher-order contributions to rotational-state mixing.

\medskip

\noindent
Overall, the present study establishes a consistent framework for describing the thermodynamic and orientational properties of field-dressed polar linear rotors. The analytical formulation of the interaction matrix elements, together with exact diagonalization and perturbative validation, demonstrates how the interplay among molecular dipole moments, rotational constants, electric-field strength, and temperature governs their quantum-statistical behaviour.

\medskip

\noindent
 \noindent
Future investigations may extend the present framework to nonlinear polar rotors, heterogeneous molecular mixtures, and interacting rotor assemblies, where additional rotational degrees of freedom and molecular diversity may lead to richer orientational and quantum-statistical behaviour. For larger many-body systems, path-integral approaches~\cite{Zeng2016,sahoo2021path,sahoo2020path} provide a natural framework for incorporating nuclear quantum effects, while the density-matrix renormalization group (DMRG) method offers an efficient alternative for treating strongly correlated rotor chains beyond the computational limitations of direct diagonalization. Recent applications of DMRG to interacting linear rotors, asymmetric-top molecules, and planar dipolar rotor chains demonstrate its potential for investigating ground-state properties, orientational correlations, and quantum phase transitions~\cite{Iouchtchenko2018,Serwatka2022,Serwatka2024}. Combining these complementary approaches may provide new opportunities for exploring quantum-statistical and collective orientational phenomena in complex molecular systems.

\section*{Acknowledgements}

Dr. Tapas Sahoo gratefully acknowledges Prof. Satrajit Adhikari, Indian Association for the Cultivation of Science (IACS), Kolkata, for providing access to the high-performance computing facilities used in this work.

\appendix

\section{Evaluation of \( \mel{J, M}{\cos\theta}{J^{\prime}, M^{\prime}} \)}
\label{sec:derivation-dipole-field-interaction-term}

In this section, we derive the matrix element of $\cos\theta$ in the angular momentum basis $\ket{J, M}$, expressing the result in terms of Wigner's 3$-j$ symbols.

\vspace{1em}

\noindent
We begin by inserting the resolution of identity in the angular position basis:
\begin{align}
\int_0^{2\pi} \int_0^{\pi} \ket{\theta, \phi} \bra{\theta, \phi} \, \sin\theta \, d\theta \, d\phi = \mathbb{I},
\label{eq:resolution-identity-theta-phi}
\end{align}
to the left and right of $\cos\theta$ in the matrix element \( \mel{J, M}{\cos\theta}{J^{\prime}, M^{\prime}} \):
\begin{align}
\mel{J, M}{\cos\theta}{J^{\prime}, M^{\prime}} &= \bra{J, M} \mathbb{I} \cdot \cos\theta \, \cdot \mathbb{I} \ket{J^{\prime}, M^{\prime}} \nonumber \\
&= \int_0^{\pi} \sin\theta \, d\theta \int_0^{2\pi} d\phi \int_0^{\pi} \sin\theta^{\prime} \, d\theta^{\prime} \int_0^{2\pi} d\phi^{\prime} \nonumber \\
&\quad \times \ip{J, M}{\theta, \phi} \mel{\theta, \phi}{\cos\theta}{\theta^{\prime}, \phi^{\prime}} \ip{\theta^{\prime}, \phi^{\prime}}{J^{\prime}, M^{\prime}}.
\label{eq:cos-theta-matrix-jm-basis}
\end{align}
Since $\cos\theta$ is diagonal in the coordinate representation, it acts multiplicatively on the position eigenstates. Consequently,  
\begin{align}
\mel{\theta, \phi}{\cos\theta}{\theta^{\prime}, \phi^{\prime}} &= \cos\theta^{\prime} \ip{\theta, \phi}{\theta^{\prime}, \phi^{\prime}} \nonumber \\
&= \cos\theta^{\prime} \, \delta(\theta - \theta^{\prime}) \, \delta(\phi - \phi^{\prime}).
\label{eq:cos-theta-matrix-position-basis}
\end{align}
Substituting Equation~\eqref{eq:cos-theta-matrix-position-basis} into the integral in Equation~\eqref{eq:cos-theta-matrix-jm-basis}, we obtain:
\begin{align}
\mel{J, M}{\cos\theta}{J^{\prime}, M^{\prime}} 
&= \int_0^{\pi} \sin\theta \, d\theta \int_0^{2\pi} d\phi \int_0^{\pi} \sin\theta^{\prime} \, d\theta^{\prime} \int_0^{2\pi} d\phi^{\prime} \nonumber \\
&\quad \times \ip{J, M}{\theta, \phi} \cos\theta^{\prime} \, \delta(\theta - \theta^{\prime}) \, \delta(\phi - \phi^{\prime}) \ip{\theta^{\prime}, \phi^{\prime}}{J^{\prime}, M^{\prime}}.
\label{eq:cos-theta-matrix-delta-function}
\end{align}
Employing the property of $\delta$-function in spherical polar coordinates,
\begin{align}
\int_0^{2\pi} \int_0^{\pi} f(\theta, \phi) \, \delta(\theta - \theta^{\prime}) \, \delta(\phi - \phi^{\prime}) \, \sin\theta \, d\theta \, d\phi = f(\theta^{\prime}, \phi^{\prime})
\label{eq:delta-function-property}
\end{align}
in Equation~\eqref{eq:cos-theta-matrix-delta-function} we obtain
\begin{align}
\mel{J, M}{\cos\theta}{J^{\prime}, M^{\prime}} 
&= \int_0^{\pi} \sin\theta^{\prime} \, d\theta^{\prime} \int_0^{2\pi} d\phi^{\prime} \, \ip{J, M}{\theta^{\prime}, \phi^{\prime}} \, \cos\theta^{\prime} \, \ip{\theta^{\prime}, \phi^{\prime}}{J^{\prime}, M^{\prime}}.
\label{eq:cos-theta-matrix-mixed-basis}
\end{align}
Since \( \theta \) and \( \phi \) are dummy integration variables, we may relabel \( \theta' \to \theta \) and \( \phi' \to \phi \) for notational convenience.  The matrix element then takes the form  
\begin{align}
\mel{J, M}{\cos\theta}{J^{\prime}, M^{\prime}}
&= \int_{0}^{\pi} \sin\theta \, d\theta \int_{0}^{2\pi} d\phi \;
\braket{J, M}{\theta, \phi} \, \cos\theta \, \braket{\theta, \phi}{J^{\prime}, M^{\prime}} .
\label{eq:cos-theta-matrix-mixed-basis-simplified}
\end{align}
In the coordinate (angular position) representation, the angular momentum eigenstates are expressed as spherical harmonics:  
\begin{align}
\braket{\theta, \phi}{J, M} &= Y_{J}^{M}(\theta, \phi),  
&
\braket{J, M}{\theta, \phi} &= \left[ Y_{J}^{M}(\theta, \phi) \right]^{\ast}.
\end{align}
Substituting into Equation~\eqref{eq:cos-theta-matrix-mixed-basis-simplified} yields  
\begin{align}
\mel{J, M}{\cos\theta}{J^{\prime}, M^{\prime}}
&= \int_{0}^{2\pi} d\phi \int_{0}^{\pi} \sin\theta \, d\theta \;
\left[ Y_{J}^{M}(\theta, \phi) \right]^{\ast} \, \cos\theta \, 
Y_{J^{\prime}}^{M^{\prime}}(\theta, \phi).
\label{eq:cos-theta-matrix-spherical-harmonics}
\end{align}
Using the spherical harmonic identity
\begin{align}
\cos\theta = \sqrt{\frac{4\pi}{3}} \, Y_{1}^{0}(\theta, \phi),
\label{eq:spherical-harmonics-identity}
\end{align}
the matrix element can be written as
\begin{align}
\mel{J, M}{\cos\theta}{J^{\prime}, M^{\prime}}
&= \sqrt{\frac{4\pi}{3}} 
\int_{0}^{2\pi} d\phi \int_{0}^{\pi} \sin\theta \, d\theta \;
\left[ Y_{J}^{M}(\theta, \phi) \right]^{\ast} 
\, Y_{1}^{0}(\theta, \phi) \,
Y_{J^{\prime}}^{M^{\prime}}(\theta, \phi).
\label{eq:triple-product-sph-harm}
\end{align}
Applying the conjugation property of spherical harmonics,
\begin{equation}
[Y_{J}^{M}(\theta, \phi)]^{\ast} = (-1)^{-M} \, Y_{J}^{-M}(\theta, \phi),
\label{eq:sph-harm-conjugation}
\end{equation}
Equation~\eqref{eq:triple-product-sph-harm} becomes
\begin{align}
\mel{J, M}{\cos\theta}{J^{\prime}, M^{\prime}}
&= (-1)^{-M} \sqrt{\frac{4\pi}{3}} 
\int_{0}^{2\pi} d\phi \int_{0}^{\pi} \sin\theta \, d\theta \;
Y_{J}^{-M}(\theta, \phi) \,
Y_{1}^{0}(\theta, \phi) \,
Y_{J^{\prime}}^{M^{\prime}}(\theta, \phi).
\label{eq:cos-theta-triple-sph-harm-conjugated}
\end{align}
We now apply the standard result for the Gaunt integral~\cite{Gaunt1929,Edmonds1957}, which gives the integral of the product of three spherical harmonics over the unit sphere:
\begin{align}
&\int Y_{l_1}^{m_1}(\theta, \phi) \, Y_{l_2}^{m_2}(\theta, \phi) \, Y_{l_3}^{m_3}(\theta, \phi) \, 
\sin\theta \, d\theta \, d\phi \notag \\
&\quad= \sqrt{ \frac{(2l_1+1)(2l_2+1)(2l_3+1)}{4\pi} }
\begin{pmatrix} l_1 & l_2 & l_3 \\ 0 & 0 & 0 \end{pmatrix}
\begin{pmatrix} l_1 & l_2 & l_3 \\ m_1 & m_2 & m_3 \end{pmatrix}.
\label{eq:gaunt-result}
\end{align}
Substituting
\[
l_1 = J, \quad l_2 = 1, \quad l_3 = J^{\prime}, \quad
m_1 = -M, \quad m_2 = 0, \quad m_3 = M^{\prime},
\]
into Equation~\eqref{eq:gaunt-result}, the matrix element becomes
\begin{align}
\mel{J, M}{\cos\theta}{J^{\prime}, M^{\prime}}
&= (-1)^{-M} \delta_{MM^{\prime}}\sqrt{(2J+1)(2J^{\prime}+1)}
\begin{pmatrix} J & 1 & J^{\prime} \\ 0 & 0 & 0 \end{pmatrix}
\begin{pmatrix} J & 1 & J^{\prime} \\ -M & 0 & M^{\prime} \end{pmatrix}.
\label{eq:costheta-final}
\end{align}
The quantities in large parentheses are the \textbf{Wigner's 3$-j$-symbols}~\cite{Edmonds1957,Varshalovich1988}, which encode the angular momentum coupling rules.  
From their properties, the following selection rules immediately follow:
\begin{itemize}
  \item \emph{Triangle condition:} \( |J - 1| \leq J^{\prime} \leq J + 1 \), implying \( J^{\prime} = J \pm 1 \) for non-zero matrix elements.
  \item \emph{Magnetic quantum number conservation:} \( M^{\prime} = M \), since \( m_2 = 0 \).
\end{itemize}
Hence, the operator \( \cos\theta \) is diagonal in \( M \), and couples only those rotational states whose total angular momentum quantum numbers differ by one:  
\[
J^{\prime} = J \pm 1.
\]

\section{Evaluation of the Wigner's 3-\(j\) symbols emplyoing Racah Formula}
\label{sec:evaluation-of-wigner-3j-symbols}

The Wigner \(3j\)-symbol is given by the Racah formula~\cite{Racah1942,Edmonds1957}:
\begin{align}
\begin{pmatrix}
j_1 & j_2 & j_3 \\
m_1 & m_2 & m_3
\end{pmatrix}
&=\delta(m_1+m_2+m_3,0) (-1)^{\,j_1-j_2-m_3} \nonumber \\
&\times\left[
\Delta(j_1,j_2,j_3)
\prod_{i=1}^{3} (j_i+m_i)!\,(j_i-m_i)!
\right]^{1/2}
\nonumber\\
&\times
\sum_{k=K}^N
\frac{(-1)^k}{
k!\,(A-k)!\,(B-k)!\,(C-k)!\,(D+k)!\,(E+k)!
},
\label{eq:RacahAppendix}
\end{align}
where
\begin{align}
A &= j_1 + j_2 - j_3, \nonumber\\
B &= j_1 - m_1, \nonumber\\
C &= j_2 + m_2, \nonumber\\
D &= j_3 - j_2 + m_1, \nonumber\\
E &= j_3 - j_1 - m_2. \nonumber
\end{align}
and $\delta(i,j)$ is the kronecker delta.
The triangle coefficient \(\Delta(j_1,j_2,j_3)\) is defined as
\begin{equation}
\Delta(j_1,j_2,j_3)
=
\frac{
(j_1+j_2-j_3)!\,
(j_1-j_2+j_3)!\,
(-j_1+j_2+j_3)!
}{
(j_1+j_2+j_3+1)!
}.
\label{eq:triangle-coeffiecient}
\end{equation}
The summation over \(k\) is understood to run over all integers for which all factorial arguments are non-negative. This expression is fully consistent with the standard definition of the Wigner's 3-\(j\)-symbol.

\subsection{Determination of $ \begin{pmatrix} J & 1 & J+1 \\ 0 & 0 & 0 \end{pmatrix} $}
We identify
\begin{align}
j_1 &= J, & j_2 &= 1, & j_3 &= J+1, \nonumber\\
m_1 &= 0, & m_2 &= 0, & m_3 &= 0,
\end{align}
which satisfies the condition 
\begin{align}
m_1 + m_2 + m_3 = 0 \quad \Rightarrow \quad \delta(m_1+m_2+m_3,\,0) = 1.
\end{align}
The phase factor in Equation~\eqref{eq:RacahAppendix} becomes
\begin{align}
(-1)^{\,j_1-j_2-m_3} = (-1)^{\,J-1-0} = -(-1)^J.
\end{align}
The triangle coefficient defined in Equation~\eqref{eq:triangle-coeffiecient} is evaluated by
substituting
\begin{align}
j_1 + j_2 - j_3 &= 0, \qquad
j_1 - j_2 + j_3 = 2J, \qquad
- j_1 + j_2 + j_3 = 2,
\end{align}
and
\begin{align}
j_1 + j_2 + j_3 + 1 = 2J + 3.
\end{align}
Accordingly, one obtains
\begin{align}
\Delta(J,1,J+1) &= \frac{0!\,(2J)!\,2!}{(2J+3)!}.
\end{align}
Using
\begin{align}
(2J+3)! = (2J+3)(2J+2)(2J+1)(2J)!,
\end{align}
the triangle coefficient simplifies to
\begin{align}
\Delta(J,1,J+1) &= \frac{2}{(2J+3)(2J+2)(2J+1)}
= \frac{1}{(J+1)(2J+1)(2J+3)}.
\end{align}
The factorials involving the magnetic quantum numbers appearing in the prefactor,
\begin{align}
\prod_{i=1}^{3} (j_i+m_i)!\,(j_i-m_i)!,
\end{align}
reduce to
\begin{align}
(j_1+m_1)!\,(j_1-m_1)! &= (J!)^2, \nonumber\\
(j_2+m_2)!\,(j_2-m_2)! &= (1!)^2, \nonumber\\
(j_3+m_3)!\,(j_3-m_3)! &= \bigl((J+1)!\bigr)^2.
\end{align}
Consequently,
\begin{align}
\prod_{i=1}^{3} (j_i+m_i)!\,(j_i-m_i)!=(J!)^2 (1!)^2 \bigl((J+1)!\bigr)^2.
\end{align}
The lower and upper limits of the Racah summation are obtained from
\begin{align}
K &= \max\!\left(0,\; j_2 - j_3 - m_1,\; j_1 - j_3 + m_2 \right), \\
N &= \min\!\left(j_1 + j_2 - j_3,\; j_1 - m_1,\; j_2 + m_2 \right).
\end{align}
Substituting the above values yields
\begin{align}
K &= \max\!\left(0,\; 1-(J+1),\; J-(J+1) \right)
= \max(0,-J,-1)=0, \\
N &= \min\!\left(J+1-(J+1),\; J,\; 1 \right)
= \min(0,J,1)=0.
\end{align}
Hence, the summation limits coincide,
\begin{align}
K=N=0,
\end{align}
and consequently only the single term \(k=0\) contributes to the Racah sum.
\vspace{1em}
\noindent
Using the definitions
\begin{align}
A &= j_1 + j_2 - j_3 = 0, \nonumber\\
B &= j_1 - m_1 = J, \nonumber\\
C &= j_2 + m_2 = 1, \nonumber\\
D &= j_3 - j_2 + m_1 = J, \nonumber\\
E &= j_3 - j_1 - m_2 = 1, \nonumber
\end{align}
the denominator of the Racah summand,
\begin{align}
k!\,(A-k)!\,(B-k)!\,(C-k)!\,(D+k)!\,(E+k)!,
\end{align}
evaluated at the only admissible value \(k=0\), becomes
\begin{align}
k!\,(A-k)!\,(B-k)!\,(C-k)!\,(D+k)!\,(E+k)!
&= 0!\,0!\,J!\,1!\,J!\,1! \nonumber\\
&= (J!)^2(1!)^2.
\end{align}
Hence,
\begin{align}
\begin{pmatrix}
J & 1 & J+1 \\
0 & 0 & 0
\end{pmatrix}
&=-(-1)^J 
\times\left[
\frac{1}{(J+1)(2J+1)(2J+3)}
(J!)^2 \bigl((J+1)!\bigr)^2
\right]^{1/2}\times\frac{1}{(J!)^2} \nonumber \\
&=-(-1)^J 
\times\left[
\frac{1}{(J+1)(2J+1)(2J+3)(J!)^2}
(J+1)^2(J!)^2
\right]^{1/2} \nonumber \\
&=-(-1)^J \sqrt{ \frac{J+1}{(2J+1)(2J+3)}}
\label{eq:RacahAppendix2}
\end{align}

\subsection{Evaluation of $\begin{pmatrix} J & 1 & J-1 \\ 0 & 0 & 0 \end{pmatrix}$}
We consider the Wigner's 3-$j$ symbol with quantum numbers
\begin{align}
j_1 &= J, & j_2 &= 1, & j_3 &= J-1, \nonumber\\
m_1 &= 0, & m_2 &= 0, & m_3 &= 0.
\end{align}
The magnetic quantum number selection rule is trivially satisfied,
\begin{align}
m_1 + m_2 + m_3 = 0 \quad \Rightarrow \quad \delta(m_1+m_2+m_3,\,0) = 1.
\end{align}
The Racah phase factor appearing in Equation~\eqref{eq:RacahAppendix} evaluates to
\begin{align}
(-1)^{j_1-j_2-m_3}
= (-1)^{J-1-0}=-(-1)^J.
\end{align}
The triangle coefficient defined in Equation~\eqref{eq:triangle-coeffiecient} is obtained by evaluating the factorial arguments:
\begin{align}
j_1 + j_2 - j_3 &= 2, \nonumber\\
j_1 - j_2 + j_3 &= 2J-2, \nonumber\\
- j_1 + j_2 + j_3 &= 0,
\end{align}
with
\begin{align}
j_1 + j_2 + j_3 + 1 = 2J + 1.
\end{align}
Substitution yields
\begin{align}
\Delta(J,1,J-1)
= \frac{2!\,(2J-2)!\,0!}{(2J+1)!}.
\end{align}
Using the identity
\begin{align}
(2J+1)! = (2J+1)(2J)(2J-1)(2J-2)!,
\end{align}
the triangle coefficient simplifies to
\begin{align}
\Delta(J,1,J-1)
= \frac{1}{J(2J-1)(2J+1)}.
\end{align}
The factorials involving the magnetic quantum numbers appearing in the prefactor,
\begin{align}
\prod_{i=1}^{3} (j_i+m_i)!\,(j_i-m_i)!,
\end{align}
simplify significantly for the present choice of quantum numbers. Explicitly,
\begin{align}
(j_1+m_1)!\,(j_1-m_1)! &= (J!)^2, \nonumber\\
(j_2+m_2)!\,(j_2-m_2)! &= (1!)^2, \nonumber\\
(j_3+m_3)!\,(j_3-m_3)! &= \bigl((J-1)!\bigr)^2.
\end{align}
Consequently, the product of the magnetic quantum number dependent factorials reduces to
\begin{align}
\prod_{i=1}^{3} (j_i+m_i)!\,(j_i-m_i)!
= (J!)^2 (1!)^2 \bigl((J-1)!\bigr)^2.
\end{align}
The lower and upper limits of the Racah summation are determined by
\begin{align}
K &= \max\!\left(0,\; j_2-j_3-m_1,\; j_1-j_3+m_2\right),\\
N &= \min\!\left(j_1+j_2-j_3,\; j_1-m_1,\; j_2+m_2\right).
\end{align}
Substituting
\[
j_1=J,\quad j_2=1,\quad j_3=J-1,\quad
m_1=m_2=0,
\]
we obtain
\begin{align}
K &= \max\!\left(0,\;1-(J-1),\;J-(J-1)\right)\\
  &= \max(0,\;2-J,\;1),\\
N &= \min\!\left(J+1-(J-1),\;J,\;1\right)\\
  &= \min(2,\;J,\;1).
\end{align}
To determine the admissible range of \(J\), we consider the angular momentum constraints. First, each angular momentum quantum number must be non-negative:
\begin{align}
j_i\in\left\{0,\frac{1}{2},1,\frac{3}{2},\ldots\right\}.
\end{align}
Since \(j_3=J-1\), this requires
\begin{align}
J-1\geq 0
\quad\Rightarrow\quad J\geq 1.
\end{align}
Using this condition, we have \(2-J\leq 1\) and \(J\geq 1\). Consequently, the summation limits become
\begin{align}
K &= \max(0,\;2-J,\;1)=1,\\
N &= \min(2,\;J,\;1)=1.
\end{align}
Therefore,
\begin{align}
K=N=1.
\end{align}
Hence, only the single term corresponding to \(k=1\) contributes to the Racah summation.

\noindent
Using the definitions
\begin{align}
A &= j_1 + j_2 - j_3 = 2, \nonumber\\
B &= j_1 - m_1 = J, \nonumber\\
C &= j_2 + m_2 = 1, \nonumber\\
D &= j_3 - j_2 + m_1 = J-2, \nonumber\\
E &= j_3 - j_1 - m_2 = -1, \nonumber
\end{align}
the denominator of the Racah summand,
\begin{align}
k!\,(A-k)!\,(B-k)!\,(C-k)!\,(D+k)!\,(E+k)!,
\end{align}
evaluated at the only admissible value \(k=1\), becomes
\begin{align}
k!\,(A-k)!\,(B-k)!\,(C-k)!\,(D+k)!\,(E+k)!
&= 1!\,1!\,(J-1)!\,0!\,(J-1)!\,0! \nonumber\\
&= \bigl((J-1)!\bigr)^2.
\end{align}

\noindent
Combining this result with the prefactor, triangle coefficient, and phase factor, one finally obtains
\begin{align}
\begin{pmatrix}
J & 1 & J-1 \\
0 & 0 & 0
\end{pmatrix}
&=-(-1)^J 
\times\left[ \frac{1}{J(2J-1)(2J+1)} (J!)^2 \bigl((J-1)!\bigr)^2 \right]^{1/2}
\times\frac{-1}{\bigl((J-1)!\bigr)^2} \nonumber \\
&=(-1)^J \times\left[\frac{(J!)^2}{J(2J-1)(2J+1)\bigl((J-1)!\bigr)^2}\right]^{1/2} \nonumber \\
&=(-1)^J \times\left[ \frac{J^2\bigl((J-1)!\bigr)^2}{J(2J-1)(2J+1)\bigl((J-1)!\bigr)^2}\right]^{1/2} \nonumber \\
&=(-1)^J \times\sqrt{\frac{J}{(2J-1)(2J+1)}} \nonumber \\
\label{eq:RacahAppendix1}
\end{align}

\subsection{Evaluation of $\begin{pmatrix} J & 1 & J+1 \\ -M & 0 & M \end{pmatrix}$}
We identify
\begin{align}
j_1 &= J, & j_2 &= 1, & j_3 &= J+1, \nonumber\\
m_1 &= -M, & m_2 &= 0, & m_3 &= M,
\end{align}
which satisfies the condition 
\begin{align}
m_1 + m_2 + m_3 = 0 \quad \Rightarrow \quad \delta(m_1+m_2+m_3,\,0) = 1.
\end{align}
The phase factor in Equation~\eqref{eq:RacahAppendix} becomes
\begin{align}
(-1)^{\,j_1-j_2-m_3} = (-1)^{J-1-M} = -(-1)^{J-M}.
\end{align}
The triangle coefficient defined in Equation~\eqref{eq:triangle-coeffiecient} is evaluated by
substituting
\begin{align}
j_1 + j_2 - j_3 &= 0, \qquad
j_1 - j_2 + j_3 = 2J, \qquad
- j_1 + j_2 + j_3 = 2,
\end{align}
and
\begin{align}
j_1 + j_2 + j_3 + 1 = 2J + 3.
\end{align}
Accordingly, one obtains
\begin{align}
\Delta(J,1,J+1) &= \frac{0!\,(2J)!\,2!}{(2J+3)!}.
\end{align}
Using
\begin{align}
(2J+3)! = (2J+3)(2J+2)(2J+1)(2J)!,
\end{align}
the triangle coefficient simplifies to
\begin{align}
\Delta(J,1,J+1) &= \frac{2}{(2J+3)(2J+2)(2J+1)}
= \frac{1}{(J+1)(2J+1)(2J+3)}.
\end{align}
The factorials involving the magnetic quantum numbers appearing in the prefactor,
\begin{align}
\prod_{i=1}^{3} (j_i+m_i)!\,(j_i-m_i)!,
\end{align}
reduce to
\begin{align}
(j_1+m_1)!\,(j_1-m_1)! &= (J-M)!\,(J+M)!, \nonumber\\
(j_2+m_2)!\,(j_2-m_2)! &= (1!)^2, \nonumber\\
(j_3+m_3)!\,(j_3-m_3)! &= (J+1+M)!(J+1-M)!.
\end{align}
Consequently,
\begin{align}
\prod_{i=1}^{3} (j_i+m_i)!\,(j_i-m_i)!=(J-M)!\,(J+M)!\,(J+1+M)!\,(J+1-M)!.
\end{align}
The lower and upper limits of the Racah summation are obtained from
\begin{align}
K &= \max\!\left(0,\; j_2 - j_3 - m_1,\; j_1 - j_3 + m_2 \right), \\
N &= \min\!\left(j_1 + j_2 - j_3,\; j_1 - m_1,\; j_2 + m_2 \right).
\end{align}
Substituting the above values yields
\begin{align}
K &= \max\!\left(0,\; 1-(J+1)+M),\; J-(J+1) \right)
= \max(0,M-J, -1), \\
N &= \min\!\left(J + 1 - (J+1),\; J - (-M),\; 1 + 0 \right)
  = \min\!\left(0,\; J + M,\; 1 \right). \\
\end{align}
Since \(M \leq J\), it follows that \(M - J \leq 0\), hence
\begin{align}
K = 0.
\end{align}
Since \(J + M \geq 0\), we obtain
\begin{align}
N = 0.
\end{align}
For this case, the Racah sum reduces to a single term with
\[
k = N = 0,
\]
Using the definitions
\begin{align}
A &= j_1 + j_2 - j_3 = 0, \nonumber\\
B &= j_1 - m_1 = J+M, \nonumber\\
C &= j_2 + m_2 = 1, \nonumber\\
D &= j_3 - j_2 + m_1 = J-M, \nonumber\\
E &= j_3 - j_1 - m_2 = 1, \nonumber
\end{align}
the denominator of the Racah summand,
\begin{align}
k!\,(A-k)!\,(B-k)!\,(C-k)!\,(D+k)!\,(E+k)!,
\end{align}
evaluated at the only admissible value \(k=0\), becomes
\begin{align}
k!\,(A-k)!\,(B-k)!\,(C-k)!\,(D+k)!\,(E+k)!
&= 0!\,0!\,(J+M)!\,1!\,(J-M)!\,1! \nonumber\\
&= (J+M)!\,(J-M)!.
\end{align}
Hence,
\begin{align}
\begin{pmatrix}
J & 1 & J+1 \\
-M & 0 & M
\end{pmatrix}
&=-(-1)^{J-M} \times\sqrt{\frac{1}{(J+1)(2J+1)(2J+3)}} \nonumber \\
&\times\sqrt{ (J-M)!(J+M)!  (1!)^2 (J+1+M)!(J+1-M)! } \nonumber \\
&\times \frac{1}{(J-M)!(J+M)!}.
\label{eq:RacahAppendix3}
\end{align}
The magnetic factorial ratio simplifies as
\begin{align}
\frac{ \sqrt{(J-M)!(J+M)!(J+1+M)!(J+1-M)!} }{ (J-M)!(J+M)!  }
&= \sqrt{ \frac{(J+1+M)!(J+1-M)!}{(J-M)!(J+M)!} } \nonumber \\
&= \sqrt{(J+1+M)(J+1-M)} \nonumber \\
&= \sqrt{(J+1)^2 - M^2}.
\label{eq:exp1}
\end{align}
Substituting Equation~\eqref{eq:exp1} into Equation~\eqref{eq:RacahAppendix3}, we obtain the following final expression:
\begin{align}
\begin{pmatrix}
J & 1 & J+1 \\
-M & 0 & M
\end{pmatrix}
= -(-1)^{J-M}
\sqrt{ \frac{(J+1)^2 - M^2} {(J+1)(2J+1)(2J+3)} }.
\end{align}

\subsection{Evaluation of $\begin{pmatrix} J & 1 & J-1 \\ -M & 0 & M \end{pmatrix}$}

We consider the Wigner's 3-$j$ symbol with quantum numbers
\begin{align}
j_1 &= J, & j_2 &= 1, & j_3 &= J-1, \nonumber\\
m_1 &= -M, & m_2 &= 0, & m_3 &= M.
\end{align}
The magnetic quantum number selection rule is trivially satisfied,
\begin{align}
m_1 + m_2 + m_3 = 0 \quad \Rightarrow \quad \delta(m_1+m_2+m_3,\,0) = 1.
\end{align}
The Racah phase factor appearing in Equation~\eqref{eq:RacahAppendix} evaluates to
\begin{align}
(-1)^{j_1-j_2-m_3}
= (-1)^{J-1-M}=-(-1)^{J-M}
\end{align}
The triangle coefficient defined in Equation~\eqref{eq:triangle-coeffiecient} is obtained by evaluating the factorial arguments:
\begin{align}
j_1 + j_2 - j_3 &= 2, \nonumber\\
j_1 - j_2 + j_3 &= 2J-2, \nonumber\\
- j_1 + j_2 + j_3 &= 0,
\end{align}
with
\begin{align}
j_1 + j_2 + j_3 + 1 = 2J + 1.
\end{align}
Substitution yields
\begin{align}
\Delta(J,1,J-1)
= \frac{2!\,(2J-2)!\,0!}{(2J+1)!}.
\end{align}
Using the identity
\begin{align}
(2J+1)! = (2J+1)(2J)(2J-1)(2J-2)!,
\end{align}
the triangle coefficient simplifies to
\begin{align}
\Delta(J,1,J-1)
= \frac{1}{J(2J-1)(2J+1)}.
\end{align}
The factorials involving the magnetic quantum numbers appearing in the prefactor,
\begin{align}
\prod_{i=1}^{3} (j_i+m_i)!\,(j_i-m_i)!,
\end{align}
simplify significantly for the present choice of quantum numbers. Explicitly,
\begin{align}
(j_1+m_1)!\,(j_1-m_1)! &= (J-M)!\,(J+M)!, \nonumber\\
(j_2+m_2)!\,(j_2-m_2)! &= (1!)^2, \nonumber\\
(j_3+m_3)!\,(j_3-m_3)! &= (J-1+M)!\,(J-1-M)!.
\end{align}
Consequently, the product of the magnetic quantum number dependent factorials reduces to
\begin{align}
\prod_{i=1}^{3} (j_i+m_i)!\,(j_i-m_i)!
= (J-M)!\,(J+M)!\,(J-1+M)!\,(J-1-M)!.
\end{align}
The lower and upper limits of the Racah summation are determined by
\begin{align}
K &= \max\!\left(0,\; j_2 - j_3 - m_1,\; j_1 - j_3 + m_2 \right), \\
N &= \min\!\left(j_1 + j_2 - j_3,\; j_1 - m_1,\; j_2 + m_2 \right).
\end{align}
Substituting the above values yields
\begin{align}
K &= \max\!\left(0,\; 1-(J-1)+M),\; J-(J-1) \right)
= \max(0,2+M-J, 1), \\
N &= \min\!\left(J + 1 - (J-1),\; J - (-M),\; 1 + 0 \right)
  = \min\!\left(2,\; J + M,\; 1 \right). \\
\end{align}
Now, using the allowed range of ($M$),
\begin{align}
-J \leq M \leq J,
\end{align}
we find
\[
2 - J \leq 2 + M - J \leq 2.
\]
We now consider the possible cases:
\begin{itemize}
\item If $(M = J-3)$, then $(2 + M - J = -1)$, hence
\[
K = 1.
\]
\item If $(M = J-2)$, then $(2 + M - J = 0)$, hence
\[
K = 1.
\]
\item If ($M = J-1$), then ($2 + M - J = 1$), hence
\[
K = 1.
\]
\item If ($M = J$), then ($2 + M - J = 2$), hence
\[
K = 2.
\]
\end{itemize}
Thus, the final expression for ($K$) is
\begin{align}
K =
\begin{cases}
1, & M \leq J-1, \\
2, & M = J.
\end{cases}
\end{align}
Using again the constraint ( $-J \leq M \leq J$ ), we have
\[
0 \leq J + M \leq 2J.
\]
We now analyze:
\begin{itemize}
\item If ($J + M < 1$), then
\[
N = J + M.
\]
\item If ($J + M \geq 1$), then
\[
N = 1.
\]
\end{itemize}
Thus, we obtain
\begin{equation}
N =
\begin{cases}
J + M, & M < 1 - J, \\
1, & M \geq 1 - J.
\end{cases}
\end{equation}
The Racah summation in Equation~\eqref{eq:RacahAppendix} requires ($K \leq N$). Combining the above results, one finds that for all values of ($M$) yielding nonvanishing contributions,
\begin{align}
K = N = 1.
\end{align}
In contrast, for the boundary case ($M = J$), one obtains ($K = 2$) and ($N = 1$), implying ($K > N$), and therefore the corresponding Wigner ($3j$)-symbol vanishes.

\vspace{2em}
\noindent
Using the definitions
\begin{align}
A &= j_1 + j_2 - j_3 = 2, \nonumber\\
B &= j_1 - m_1 = J+M, \nonumber\\
C &= j_2 + m_2 = 1, \nonumber\\
D &= j_3 - j_2 + m_1 = J-2-M, \nonumber\\
E &= j_3 - j_1 - m_2 = -1, \nonumber
\end{align}
the denominator of the Racah summand,
\begin{align}
k!\,(A-k)!\,(B-k)!\,(C-k)!\,(D+k)!\,(E+k)!,
\end{align}
evaluated at the only admissible value \(k=0\), becomes
\begin{align}
k!\,(A-k)!\,(B-k)!\,(C-k)!\,(D+k)!\,(E+k)!
&= 1!\,1!\,(J+M-1)!\,0!\,(J-M-1)!\,0! \nonumber\\
&= (J+M-1)!\,(J-M-1)!.
\end{align}
Hence,
\begin{align}
\begin{pmatrix}
J & 1 & J-1 \\
-M & 0 & M
\end{pmatrix}
&=-(-1)^{J-M} \times\sqrt{\frac{1}{J(2J-1)(2J+1)}} \nonumber \\
&\times\sqrt{ (J-M)!\,(J+M)!\,(J-1+M)!\,(J-1-M)! } \nonumber \\
&\times \frac{-1}{(J+M-1)!\,(J-M-1)!}.
\label{eq:RacahAppendix4}
\end{align}
The magnetic factorial ratio simplifies as
\begin{align}
\frac{ \sqrt{(J-M)!\,(J+M)!\,(J-1+M)!\,(J-1-M)!} }{ (J+M-1)!\,(J-M-1)! }
&= \sqrt{ \frac{(J-M)!\,(J+M)!}{(J+M-1)!\,(J-M-1)!} } \nonumber \\
&= \sqrt{(J+M)(J-M)} \nonumber \\
&= \sqrt{J^2 - M^2}.
\label{eq:exp2}
\end{align}
Substituting Equation~\eqref{eq:exp2} into Equation~\eqref{eq:RacahAppendix4}, we obtain the following final expression:
\begin{align}
\begin{pmatrix}
J & 1 & J-1 \\
-M & 0 & M
\end{pmatrix}
= (-1)^{J-M}
\sqrt{ \frac{J^2 - M^2} {J(2J-1)(2J+1)} }
\end{align}

\section{Illustration of the Hamiltonian Block Structure}
\label{app:block-structure}

The Hamiltonian naturally decomposes into independent blocks corresponding to conserved values of the magnetic quantum number $M$. Since the angular momentum quantum numbers satisfy the condition
\[
-J\le M\le J,
\]
the smallest allowed rotational quantum number for a given $M$ is
\[
J=|M|.
\]
Consequently, the Hamiltonian block associated with a fixed value of $M$ is constructed from the ordered basis
\[
\{|M|,M\rangle,\;|M|+1,M\rangle,\;\ldots,\;|J_{\max},M\rangle\},
\]
and has dimension
\[
N_M=J_{\max}-|M|+1.
\]

\medskip

\noindent
As an illustrative example, consider a truncated basis with
\[
J_{\max}=4.
\]
The allowed rotational quantum numbers for different values of $M$ are summarized in Table~\ref{tab:block-example}.
\begin{table}[htbp]
\centering
\caption{Allowed rotational quantum numbers for each conserved magnetic quantum number when $J_{\max}=4$.}
\label{tab:block-example}
\begin{tabular}{ccc}
\hline
$M$ & Allowed values of $J$ & Block dimension \\
\hline
$0$     & $0,1,2,3,4$ & $5$ \\
$\pm1$  & $1,2,3,4$   & $4$ \\
$\pm2$  & $2,3,4$     & $3$ \\
$\pm3$  & $3,4$       & $2$ \\
$\pm4$  & $4$         & $1$ \\
\hline
\end{tabular}
\end{table}

\medskip

\noindent
For example, the $M=2$ subspace consists of the basis states
\[
\{|2,2\rangle,\;|3,2\rangle,\;|4,2\rangle\},
\]
so that the corresponding Hamiltonian block is a $3\times3$ matrix,
\[
\mathbf{H}^{(2)}
=
\begin{pmatrix}
E_2 & V_{2,3} & 0\\
V_{3,2} & E_3 & V_{3,4}\\
0 & V_{4,3} & E_4
\end{pmatrix}.
\]

\medskip

\noindent
Similarly, the $M=0$ subspace is spanned by
\[
\{|0,0\rangle,\;|1,0\rangle,\;|2,0\rangle,\;|3,0\rangle,\;|4,0\rangle\},
\]
yielding a $5\times5$ Hamiltonian block.

\medskip

\noindent
This example illustrates that the size of each Hamiltonian block decreases with increasing $|M|$, while the tridiagonal structure is preserved in every block owing to the selection rule $\Delta J=\pm1$. The block-diagonal decomposition substantially reduces the computational cost of diagonalizing the Hamiltonian, as each $M$ block can be treated independently.

\section{Energy Shifting in Canonical Calculations: Numerical Stability Without Changing the Physics}
\label{sec:energy-shifting-in-canonical-calculations}

Consider a system with discrete energy eigenvalues $\{E_n\}$ of the Hamiltonian $\hat{H}$ at inverse temperature
\[
\beta=(k_{\mathrm B}T)^{-1}.
\]
The canonical partition function is
\begin{align}
Z=\sum_{n}e^{-\beta E_n}.
\label{eq:partition-function1}
\end{align}

\paragraph*{Numerical instability of the direct evaluation.}

Direct evaluation of Equation~\eqref{eq:partition-function1} can become numerically unstable because of the finite dynamic range of floating-point arithmetic. For sufficiently large positive energies or low temperatures (large $\beta$), the Boltzmann factors
\[
e^{-\beta E_n}
\]
may underflow to zero. Since these terms correspond to states with negligible statistical weight, such underflow usually has little influence on the computed thermodynamic properties.

\medskip

\noindent
A more serious problem arises when the energy spectrum contains negative eigenvalues. In that case,
\[
e^{-\beta E_n}=e^{\beta|E_n|},
\]
which can grow exponentially and exceed the floating-point range, leading to numerical overflow. Even before overflow occurs, the large disparity between Boltzmann weights may cause significant loss of numerical precision. These difficulties are purely numerical and originate from the finite precision of floating-point arithmetic rather than from the underlying statistical mechanics.

\paragraph*{Energy shifting inside the exponential.}

A standard and robust remedy is to shift the energy spectrum by an arbitrary constant $C$,
\begin{align}
Z
=\sum_n e^{-\beta E_n}
=e^{-\beta C}
\sum_n e^{-\beta(E_n-C)}.
\end{align}
Since the prefactor $e^{-\beta C}$ is independent of the summation index, such a shift does not alter any physical observable.

\medskip

\noindent
For numerical calculations, the most convenient choice is the ground-state energy,
\[
C=E_0=\min_n E_n,
\]
and we define the shifted energies
\[
\Delta_n=E_n-E_0\ge0.
\]
The partition function then becomes
\begin{align}
Z
=e^{-\beta E_0}
Z',
\qquad
Z'
=\sum_n e^{-\beta\Delta_n}.
\label{eq:shifted-partition}
\end{align}
Because every shifted energy satisfies $\Delta_n\ge0$, the Boltzmann factors obey
\[
0<e^{-\beta\Delta_n}\le1,
\]
with the largest contribution,
\[
e^{-\beta\Delta_0}=1,
\]
coming from the ground state. Consequently, overflow is completely eliminated while underflow is substantially reduced. This procedure is the statistical-mechanical analogue of the well-known log-sum-exp stabilization widely used in numerical analysis.

\paragraph*{Invariance of the Boltzmann probabilities.}

Although the partition function is rewritten, the canonical probabilities remain exactly unchanged:
\begin{align}
\begin{split}
p_n'
&=
\frac{e^{-\beta(E_n-E_0)}}
{\sum_m e^{-\beta(E_m-E_0)}}\\
&=
\frac{e^{\beta E_0}e^{-\beta E_n}}
{e^{\beta E_0}\sum_m e^{-\beta E_m}}\\
&=
\frac{e^{-\beta E_n}}{Z}
=p_n.
\end{split}
\end{align}
Therefore, every normalized canonical expectation value is invariant under the energy shift. In particular, the internal energy, entropy, heat capacity, dipole orientation, and all other equilibrium observables remain exactly unchanged.

\paragraph*{Verification through thermodynamic identities.}

Equation~\eqref{eq:shifted-partition} gives
\begin{align}
\ln Z
=
-\beta E_0+\ln Z',
\qquad
Z'=\sum_n e^{-\beta\Delta_n}.
\end{align}
The Helmholtz free energy becomes
\begin{align}
F
=
-k_{\mathrm B}T\ln Z
=
E_0-k_{\mathrm B}T\ln Z',
\end{align}
showing that the constant energy shift contributes only an additive constant to the free energy.

\medskip

\noindent
The internal energy follows from
\begin{align}
U
=
-\frac{\partial}{\partial\beta}\ln Z,
\end{align}
which yields
\begin{align}
U
=
-\frac{\partial}{\partial\beta}
\left(
-\beta E_0+\ln Z'
\right)
=
E_0
-
\frac{\partial\ln Z'}{\partial\beta}.
\label{eq:internal-shift}
\end{align}
Since
\begin{align}
\frac{\partial Z'}{\partial\beta}
=
-\sum_n
\Delta_n
e^{-\beta\Delta_n},
\end{align}
we obtain
\begin{align}
\frac{\partial\ln Z'}{\partial\beta}
=
-
\frac{
\sum_n
\Delta_n
e^{-\beta\Delta_n}
}
{
\sum_n
e^{-\beta\Delta_n}
}.
\end{align}
Substituting this result into Equation~\eqref{eq:internal-shift} gives
\begin{align}
U
=
E_0
+
\frac{
\sum_n
\Delta_n
e^{-\beta\Delta_n}
}
{
\sum_n
e^{-\beta\Delta_n}
}.
\end{align}
Using the shifted Boltzmann probabilities,
\begin{align}
p_n
=
\frac{e^{-\beta\Delta_n}}{Z'}
=
\frac{e^{-\beta E_n}}{Z},
\end{align}
the internal energy becomes
\begin{align}
U
=
E_0+\sum_n p_n\Delta_n
=
\sum_n p_n(E_0+\Delta_n)
=
\sum_n p_nE_n.
\end{align}
Hence, shifting the energy spectrum changes only the numerical representation of the partition function; all thermodynamic quantities remain exactly identical to those obtained from the original energy spectrum while the numerical evaluation becomes significantly more stable.

\paragraph*{Illustrative examples of underflow and overflow.}

The numerical advantages of shifting the energy spectrum can be illustrated with simple examples. Throughout this discussion, we take $\beta=1$.

\medskip

\noindent
\textbf{Underflow.}
Consider an energy level
\[
E=1000.
\]
The corresponding Boltzmann factor is
\[
e^{-\beta E}=e^{-1000}\approx5.08\times10^{-435}.
\]
This value is much smaller than the smallest positive number representable in IEEE 754 double-precision floating-point arithmetic (approximately $5\times10^{-324}$) and is therefore rounded to zero. This phenomenon is known as \emph{underflow}. Since such highly excited states contribute negligibly to the partition function, underflow generally has little influence on the calculated thermodynamic properties.

\medskip

\noindent
\textbf{Overflow.}
Now consider an energy level
\[
E=-1000.
\]
The corresponding Boltzmann factor becomes
\[
e^{-\beta E}=e^{1000}\approx1.97\times10^{434},
\]
which exceeds the largest finite number representable in IEEE 754 double precision (approximately $1.80\times10^{308}$). Consequently, the exponential cannot be represented numerically and the computation results in floating-point overflow. Unlike underflow, overflow may prevent the partition function and all derived thermodynamic quantities from being evaluated correctly.

\medskip

\noindent
\textbf{Energy shifting.}
Now consider the energy spectrum
\[
E=\{-1000,\,-999,\,-995\}.
\]
Direct evaluation of the partition function requires
\[
Z=e^{1000}+e^{999}+e^{995},
\]
where each exponential exceeds the floating-point range and therefore cannot be computed reliably.

\medskip

\noindent
Instead, shifting the spectrum by the ground-state energy,
\[
E_0=-1000,
\]
gives the shifted energies
\[
\Delta=\{0,\,1,\,5\},
\]
so that the partition function is evaluated as
\[
Z'
=e^{0}+e^{-1}+e^{-5}
=1+0.367879+0.006738
=1.374617.
\]
All Boltzmann factors now satisfy
\[
0<e^{-\beta\Delta_n}\le1,
\]
with the largest contribution equal to unity. Consequently, overflow is completely eliminated, while any remaining underflow is restricted to exponentially small contributions from highly excited states that are physically insignificant.

\medskip

\noindent
The corresponding Boltzmann probabilities are
\[
p_0=\frac{1}{1.374617}=0.7275,\qquad
p_1=\frac{e^{-1}}{1.374617}=0.2676,\qquad
p_2=\frac{e^{-5}}{1.374617}=0.0049.
\]
These probabilities are exactly identical to those obtained from the original energy spectrum, demonstrating that shifting the energy reference improves numerical stability without altering any physical observable.


\section{Zero-Temperature Limit of the Thermal Expectation Value}
\label{app:T0_limit}

We consider the thermal expectation value of the dipole orientation,
\begin{equation}
\langle \cos\theta \rangle_T
=
\frac{1}{Z}
\sum_n
e^{-\beta E_n}
\langle \psi_n^{\mathrm{field}}
|
\cos\theta
|
\psi_n^{\mathrm{field}}
\rangle,
\label{eq:app_thermal}
\end{equation}
where
\begin{equation}
Z=\sum_n e^{-\beta E_n}
\end{equation}
is the canonical partition function and
\begin{equation}
\beta=\frac{1}{k_{\mathrm B}T}.
\end{equation}
To determine the zero-temperature limit, we first factor out the Boltzmann weight of the ground state,
\begin{equation}
e^{-\beta E_n}
=
e^{-\beta E_0}
e^{-\beta(E_n-E_0)},
\label{eq:factorization}
\end{equation}
where \(E_0\) is the ground-state energy.

\medskip

\noindent
Assuming a non-degenerate ground state, the excitation energies satisfy
\begin{equation}
E_n-E_0>0,
\qquad n>0.
\end{equation}
Hence,
\begin{equation}
\lim_{\beta\rightarrow\infty}
e^{-\beta(E_n-E_0)}
=
\begin{cases}
1, & n=0,\\[2mm]
0, & n>0.
\end{cases}
\label{eq:limit_exp}
\end{equation}
Therefore, the partition function becomes
\begin{align}
Z
&=
e^{-\beta E_0}
\left[
1+
\sum_{n>0}
e^{-\beta(E_n-E_0)}
\right]
\nonumber\\
&\xrightarrow[T\rightarrow0]{}
e^{-\beta E_0},
\label{eq:Z_app}
\end{align}
since the contributions from all excited states vanish exponentially as \(T\rightarrow0\).

\medskip

\noindent
Similarly, the numerator of Equation~(\ref{eq:app_thermal}) can be written as
\begin{align}
&
\sum_n
e^{-\beta E_n}
\langle
\psi_n^{\mathrm{field}}
|
\cos\theta
|
\psi_n^{\mathrm{field}}
\rangle
\nonumber\\
&=
e^{-\beta E_0}
\Bigg[
\langle
\psi_0^{\mathrm{field}}
|
\cos\theta
|
\psi_0^{\mathrm{field}}
\rangle
+
\sum_{n>0}
e^{-\beta(E_n-E_0)}
\langle
\psi_n^{\mathrm{field}}
|
\cos\theta
|
\psi_n^{\mathrm{field}}
\rangle
\Bigg].
\end{align}
In the limit \(T\rightarrow0\), all excited-state contributions vanish, yielding
\begin{equation}
\sum_n
e^{-\beta E_n}
\langle
\psi_n^{\mathrm{field}}
|
\cos\theta
|
\psi_n^{\mathrm{field}}
\rangle
\xrightarrow[T\rightarrow0]{}
e^{-\beta E_0}
\langle
\psi_0^{\mathrm{field}}
|
\cos\theta
|
\psi_0^{\mathrm{field}}
\rangle.
\label{eq:num_app}
\end{equation}
Substituting Equations~(\ref{eq:Z_app}) and (\ref{eq:num_app}) into Equation~(\ref{eq:app_thermal}) gives
\begin{equation}
\lim_{T\rightarrow0}
\langle\cos\theta\rangle_T
=
\langle
\psi_0^{\mathrm{field}}
|
\cos\theta
|
\psi_0^{\mathrm{field}}
\rangle.
\label{eq:final_app}
\end{equation}
Thus, in the zero-temperature limit, the canonical ensemble collapses onto the field-dressed ground state, and the thermal expectation value reduces to the corresponding ground-state expectation value. In the weak-field regime, this ground-state expectation value can be evaluated analytically using non-degenerate perturbation theory, as presented in the following section.

\subsection{Field-Free Ground-State Expectation Value of $\cos\theta$}

Before considering the effect of an external electric field, it is instructive to evaluate the expectation value of the orientation operator for the field-free ground state. The normalized ground-state spherical harmonic is
\begin{equation}
Y_0^0(\theta,\phi)=\frac{1}{\sqrt{4\pi}}.
\end{equation}
The corresponding matrix element is
\begin{align}
\langle 0,0|\cos\theta|0,0\rangle
&=
\int
Y_0^{0*}(\theta,\phi)
\cos\theta\,
Y_0^0(\theta,\phi)\,
d\Omega
\nonumber\\
&=
\frac{1}{4\pi}
\int_0^{2\pi} d\phi
\int_0^\pi
\cos\theta\,
\sin\theta\,
d\theta .
\end{align}
Introducing the substitution
\(
u=\cos\theta
\)
with
\(
du=-\sin\theta\,d\theta,
\)
the angular integral becomes
\begin{equation}
\int_0^\pi
\cos\theta\sin\theta\,d\theta
=
\int_{-1}^{1}u\,du
=
0.
\end{equation}
Hence,
\begin{equation}
\langle 0,0|\cos\theta|0,0\rangle=0.
\end{equation}
The vanishing of this expectation value reflects the spherical symmetry of the field-free rotational ground state. Consequently, an isolated rigid rotor possesses no preferred orientation in the absence of an external electric field. A non-zero value of
\(
\langle\cos\theta\rangle
\)
arises only when the electric-field interaction mixes rotational states with
\(
\Delta J=\pm1
\),
thereby breaking the spherical symmetry. This field-induced mixing is analyzed in the following subsection using non-degenerate perturbation theory.

\section{Rayleigh--Schr\"{o}dinger Perturbation Theory}
\label{app:perturbation}


%
%
%
%
We consider a linear rigid rotor in a weak static electric field applied along the space-fixed \(z\)-axis. Since the field is weak, the dipole--field interaction is treated using non-degenerate Rayleigh--Schrödinger perturbation theory.

\medskip

\noindent
The Hamiltonian is partitioned as
\begin{equation}
\hat{H}=\hat{H}_0+\lambda\hat{V},
\end{equation}
where \(\hat{H}_0\) is the field-free rigid-rotor Hamiltonian and
\begin{equation}
\hat{V}=-\frac{\mu E}{hc}\cos\theta
\end{equation}
is the perturbation due to the interaction of the molecular dipole moment with the external electric field, as defined in Sec.~\ref{subsec:hamiltonian-operator}. The auxiliary parameter \(\lambda\) labels the order of the perturbation expansion and is set to unity at the end of the calculation.

\medskip

\noindent
In this appendix, we derive the weak-field analytical expression for \(\langle\cos\theta\rangle\) by obtaining the perturbative corrections to the ground-state wavefunction up to second order.

\medskip

\noindent
The exact Schrödinger equation is
\begin{equation}
(\hat{H}_0+\lambda \hat{V})|\psi_n\rangle
=
E_n|\psi_n\rangle.
\label{eq:app_sch}
\end{equation}
The energy eigenvalue and eigenfunction are expanded as
\begin{align}
E_n
&=
E_n^{(0)}
+\lambda E_n^{(1)}
+\lambda^2E_n^{(2)}
+\lambda^3E_n^{(3)}
+\cdots,
\label{eq:app_energy}
\\
|\psi_n\rangle
&=
|n^{(0)}\rangle
+\lambda|n^{(1)}\rangle
+\lambda^2|n^{(2)}\rangle
+\lambda^3|n^{(3)}\rangle
+\cdots.
\label{eq:app_wave}
\end{align}
Substituting Equations~(\ref{eq:app_energy}) and (\ref{eq:app_wave}) into Equation~(\ref{eq:app_sch}) gives
\begin{align}
&(\hat{H}_0+\lambda \hat{V})
\left(
|n^{(0)}\rangle
+\lambda|n^{(1)}\rangle
+\lambda^2|n^{(2)}\rangle+\cdots
\right)
\nonumber\\
&=
\left(
E_n^{(0)}
+\lambda E_n^{(1)}
+\lambda^2E_n^{(2)}
+\cdots
\right)
\left(
|n^{(0)}\rangle
+\lambda|n^{(1)}\rangle
+\lambda^2|n^{(2)}\rangle+\cdots
\right).
\end{align}
from which equating coefficients of equal powers of \(\lambda\) yields the perturbation equations at successive orders.

\paragraph*{Zeroth-Order Equation}

The terms independent of \(\lambda\) give
\begin{equation}
\hat{H}_0|n^{(0)}\rangle
=
E_n^{(0)}|n^{(0)}\rangle,
\label{eq:zero}
\end{equation}
which is simply the unperturbed Schrödinger equation. For the linear rigid rotor,
\begin{equation}
|n^{(0)}\rangle\equiv |J,M\rangle,
\qquad
E_n^{(0)}=BJ(J+1).
\end{equation}

\paragraph*{Intermediate normalization.}

To uniquely determine the perturbative corrections to the eigenstate, we adopt the intermediate normalization condition
\begin{equation}
\langle n^{(0)}|n\rangle=1,
\end{equation}
where \(|n\rangle\) is the exact eigenstate. Substituting the perturbation expansion,
\begin{equation}
|n\rangle
=
|n^{(0)}\rangle
+\lambda|n^{(1)}\rangle
+\lambda^2|n^{(2)}\rangle
+\cdots,
\end{equation}
into the above condition and equating coefficients of equal powers of \(\lambda\) gives
\begin{equation}
\langle n^{(0)}|n^{(k)}\rangle=0,
\qquad k\ge1.
\label{eq:intermediate_norm}
\end{equation}
Thus, each perturbative correction is orthogonal to the corresponding unperturbed eigenstate.

\paragraph*{First-Order Equation}

The coefficients of \(\lambda\) yield
\begin{equation}
\hat{H}_0|n^{(1)}\rangle
+\hat{V}|n^{(0)}\rangle
=
E_n^{(0)}|n^{(1)}\rangle
+
E_n^{(1)}|n^{(0)}\rangle.
\end{equation}
Rearranging,
\begin{equation}
(\hat{H}_0-E_n^{(0)})|n^{(1)}\rangle
=
(E_n^{(1)}-\hat{V})|n^{(0)}\rangle.
\label{eq:first_eq}
\end{equation}
Projecting Equation~(\ref{eq:first_eq}) onto \(\langle n^{(0)}|\) gives
\begin{equation}
E_n^{(1)}
=
\langle n^{(0)}|
\hat{V}
|n^{(0)}\rangle,
\label{eq:first_energy}
\end{equation}
since
\[
\langle n^{(0)}|
(\hat{H}_0-E_n^{(0)})
=0.
\]
Using the intermediate normalization condition, Equation~(\ref{eq:intermediate_norm}), the first-order correction has no component along the unperturbed state and may therefore be expanded as
\begin{equation}
|n^{(1)}\rangle
=
\sum_{m\ne n}
c_m^{(1)}
|m^{(0)}\rangle.
\end{equation}
Projecting Equation~(\ref{eq:first_eq}) onto \(\langle m^{(0)}|\) (\(m\neq n\)) gives
\begin{equation}
(E_m^{(0)}-E_n^{(0)})
c_m^{(1)}
=
-
\langle m^{(0)}|
\hat{V}
|n^{(0)}\rangle,
\end{equation}
or
\begin{equation}
c_m^{(1)}
=
\frac{
\langle m^{(0)}|
\hat{V}
|n^{(0)}\rangle
}{
E_n^{(0)}-E_m^{(0)}
}.
\end{equation}
Hence,
\begin{equation}
|n^{(1)}\rangle
=
\sum_{m\ne n}
\frac{
\langle m^{(0)}|
\hat{V}
|n^{(0)}\rangle
}{
E_n^{(0)}-E_m^{(0)}
}
|m^{(0)}\rangle.
\label{eq:first_order_correction_wavefunction}
\end{equation}

\paragraph*{Second-Order Equation}

The coefficients of \(\lambda^2\) give
\begin{equation}
\hat{H}_0|n^{(2)}\rangle
+\hat{V}|n^{(1)}\rangle
=
E_n^{(0)}|n^{(2)}\rangle
+
E_n^{(1)}|n^{(1)}\rangle
+
E_n^{(2)}|n^{(0)}\rangle.
\end{equation}
Rearranging,
\begin{equation}
(\hat{H}_0-E_n^{(0)})|n^{(2)}\rangle
=
-\hat{V}|n^{(1)}\rangle
+
E_n^{(1)}|n^{(1)}\rangle
+
E_n^{(2)}|n^{(0)}\rangle.
\label{eq:second_eq}
\end{equation}
Projecting onto \(\langle n^{(0)}|\) yields the second-order energy correction,
\begin{equation}
E_n^{(2)}
=
\langle n^{(0)}|
\hat{V}
|n^{(1)}\rangle.
\end{equation}
Substituting Equation~(\ref{eq:first_order_correction_wavefunction}) gives
\begin{equation}
E_n^{(2)}
=
\sum_{m\ne n}
\frac{
\left|
\langle m^{(0)}|
\hat{V}
|n^{(0)}\rangle
\right|^2
}{
E_n^{(0)}-E_m^{(0)}
}.
\label{eq:second_energy}
\end{equation}
Likewise, Equation~(\ref{eq:intermediate_norm}) implies that the second-order correction is also orthogonal to the unperturbed state. Hence,
\begin{equation}
|n^{(2)}\rangle
=
\sum_{k\neq n}
c_k^{(2)}
|k^{(0)}\rangle.
\end{equation}
Projecting Equation~(\ref{eq:second_eq}) onto \(\langle k^{(0)}|\) with \(k\neq n\) gives
\begin{equation}
(E_k^{(0)}-E_n^{(0)})c_k^{(2)}
=
-\langle k^{(0)}|\hat V|n^{(1)}\rangle
+
E_n^{(1)}
\langle k^{(0)}|n^{(1)}\rangle,
\end{equation}
where the orthogonality relation \(\langle k^{(0)}|n^{(0)}\rangle=0\) has been used.

\medskip

\noindent
Substituting the first-order wavefunction, Equation~(\ref{eq:first_order_correction_wavefunction}), into the first term gives
\begin{equation}
\langle k^{(0)}|\hat V|n^{(1)}\rangle
=
\sum_{m\neq n}
\frac{
\langle k^{(0)}|\hat V|m^{(0)}\rangle
\langle m^{(0)}|\hat V|n^{(0)}\rangle
}
{E_n^{(0)}-E_m^{(0)}}.
\end{equation}
Similarly, using Equation~(\ref{eq:first_eq}) together with the orthogonality relation
\(\langle k^{(0)}|n^{(0)}\rangle=0\), one obtains
\begin{equation}
\langle k^{(0)}|n^{(1)}\rangle
=
\frac{
\langle k^{(0)}|\hat V|n^{(0)}\rangle
}
{E_n^{(0)}-E_k^{(0)}}.
\end{equation}
Hence,
\begin{equation}
c_k^{(2)}
=
\sum_{m\neq n}
\frac{
\langle k^{(0)}|\hat V|m^{(0)}\rangle
\langle m^{(0)}|\hat V|n^{(0)}\rangle
}
{(E_n^{(0)}-E_m^{(0)})(E_n^{(0)}-E_k^{(0)})}
-
\frac{
E_n^{(1)}
\langle k^{(0)}|\hat V|n^{(0)}\rangle
}
{(E_n^{(0)}-E_k^{(0)})^2}.
\end{equation}
Using
\begin{equation}
E_n^{(1)}
=
\langle n^{(0)}|\hat V|n^{(0)}\rangle,
\end{equation}
the second-order wavefunction becomes
\begin{align}
|n^{(2)}\rangle
&=
\sum_{k\neq n}\sum_{m\neq n}
|k^{(0)}\rangle
\frac{
\langle k^{(0)}|\hat V|m^{(0)}\rangle
\langle m^{(0)}|\hat V|n^{(0)}\rangle
}
{(E_n^{(0)}-E_m^{(0)})(E_n^{(0)}-E_k^{(0)})}
\nonumber\\
&\quad
-
\sum_{k\neq n}
|k^{(0)}\rangle
\frac{
\langle k^{(0)}|\hat V|n^{(0)}\rangle
\langle n^{(0)}|\hat V|n^{(0)}\rangle
}
{(E_n^{(0)}-E_k^{(0)})^2}.
\label{eq:second_order_correction_wavefunction}
\end{align}

\section{Perturbative Evaluation of the Ground-State Dipole Orientation}
\label{app:dipole_orientation}

As demonstrated in Appendix~\ref{app:T0_limit}, the thermal expectation value reduces to the ground-state expectation value in the zero-temperature limit [Equation~(\ref{eq:final_app})]:
\begin{equation}
\langle\cos\theta\rangle_{T=0}
=
\langle
\psi_0^{\mathrm{field}}
|
\cos\theta
|
\psi_0^{\mathrm{field}}
\rangle.
\label{eq:cos-theta-t0-limit}
\end{equation}
Here, $|\psi_0^{\mathrm{field}}\rangle$ denotes the exact field-dressed ground-state wavefunction. In this appendix, we derive an analytical expression for $\langle\cos\theta\rangle_{T=0}$ in the weak-field limit using non-degenerate Rayleigh--Schr\"{o}dinger perturbation theory. To this end, the field-dressed ground-state wavefunction is expanded as
\begin{equation}
|\psi_0^{\mathrm{field}}\rangle
=
|0^{(0)}\rangle
+
|0^{(1)}\rangle
+
|0^{(2)}\rangle
+\cdots,
\label{eq:psi0field_perturbation_expansion}
\end{equation}
where $|0^{(0)}\rangle$ is the unperturbed ground state, while $|0^{(1)}\rangle$ and $|0^{(2)}\rangle$ are the first- and second-order corrections induced by the external electric field, respectively.

\medskip

\noindent
Substituting the perturbation expansion of the field-dressed ground-state wavefunction [Equation~(\ref{eq:psi0field_perturbation_expansion})] into Equation~(\ref{eq:cos-theta-t0-limit}) gives
\begin{align}
\langle\cos\theta\rangle_{T=0}
&=
\langle
\psi_0^{\mathrm{field}}
|
\cos\theta
|
\psi_0^{\mathrm{field}}
\rangle
\nonumber\\
&=
\left(
\langle0^{(0)}|
+\langle0^{(1)}|
+\langle0^{(2)}|
+\cdots
\right)
\cos\theta
\left(
|0^{(0)}\rangle
+
|0^{(1)}\rangle
+
|0^{(2)}\rangle
+\cdots
\right).
\end{align}
Expanding the product and retaining terms up to second order in the perturbation parameter yields
\begin{align}
\langle\cos\theta\rangle
={}&
\langle0^{(0)}|\cos\theta|0^{(0)}\rangle
\nonumber\\
&+
\left[
\langle0^{(1)}|\cos\theta|0^{(0)}\rangle
+
\langle0^{(0)}|\cos\theta|0^{(1)}\rangle
\right]
\nonumber\\
&+
\left[
\langle0^{(2)}|\cos\theta|0^{(0)}\rangle
+
\langle0^{(0)}|\cos\theta|0^{(2)}\rangle
+
\langle0^{(1)}|\cos\theta|0^{(1)}\rangle
\right]
+\mathcal{O}(\lambda^3),
\label{eq:costheta_expansion}
\end{align}
where $\lambda$ is the dimensionless perturbation parameter.

\bigskip

\noindent
Each term in Equation~(\ref{eq:costheta_expansion}) is evaluated separately.

\paragraph*{Zeroth-order contribution.}

The zeroth-order contribution is
\begin{equation}
\langle\cos\theta\rangle^{(0)}
=
\langle0^{(0)}|\cos\theta|0^{(0)}\rangle
=
\langle0,0|\cos\theta|0,0\rangle.
\label{eq:zeroth-order-cos}
\end{equation}
From the general expression for the matrix elements of the operator $\cos\theta$ [Equation~(\ref{eq:cos-matrix-element})], only transitions satisfying $\Delta J=\pm1$ and $\Delta M=0$ are allowed. Consequently, all diagonal matrix elements vanish, giving
\begin{equation}
\langle\cos\theta\rangle^{(0)}=0.
\label{eq:zeroth_order_cos_evaluated}
\end{equation}

\paragraph*{First-order contribution.}

The first-order contribution is
\begin{equation}
\langle\cos\theta\rangle^{(1)}
=
\langle0^{(1)}|\cos\theta|0^{(0)}\rangle
+
\langle0^{(0)}|\cos\theta|0^{(1)}\rangle.
\label{eq:first-order-cos}
\end{equation}
The first-order correction to the unperturbed ground state, given by Equation~(\ref{eq:first_order_correction_wavefunction}), becomes
\begin{equation}
|0^{(1)}\rangle
=
\sum_{J\neq0}
\frac{\langle J,0|\hat V|0,0\rangle}
{E_0^{(0)}-E_J^{(0)}}
|J,0\rangle,
\end{equation}
where the summation is restricted to states with $M=0$ by the selection rule $\Delta M=0$. Since the perturbation
\begin{equation}
\hat V=-\frac{\mu E}{hc}\cos\theta,
\end{equation}
has the same angular dependence as the operator $\cos\theta$, Equation~(\ref{eq:cos-matrix-element}) further requires $\Delta J=\pm1$. Consequently, the unperturbed ground state $|0,0\rangle$ couples only to the state $|1,0\rangle$. Evaluating Equation~(\ref{eq:cos-matrix-element}) for $J=1$, $J'=0$, and $M=M'=0$ gives
\begin{equation}
\langle1,0|\cos\theta|0,0\rangle
=
\langle0,0|\cos\theta|1,0\rangle
=
\frac{1}{\sqrt3},
\label{eq:cos_10_00}
\end{equation}
from which
\begin{equation}
|0^{(1)}\rangle
=
\frac{\mu E}{2hcB\sqrt3}|1,0\rangle.
\label{eq:first_order_wf_energy}
\end{equation}
Defining the dimensionless field parameter as \(\eta=\frac{\mu E}{hcB}\) and substituting Equations.~(\ref{eq:cos_10_00}) and (\ref{eq:first_order_wf_energy}) into the first-order expression yields
\begin{align}
\langle\cos\theta\rangle^{(1)}
&=
\langle0^{(1)}|\cos\theta|0^{(0)}\rangle
+
\langle0^{(0)}|\cos\theta|0^{(1)}\rangle
\nonumber\\
&=
\left(
\frac{\eta}{2\sqrt3}
\langle1,0|
\right)
\cos\theta
|0,0\rangle
+
\langle0,0|
\cos\theta
\left(
\frac{\eta}{2\sqrt3}
|1,0\rangle
\right)
\nonumber\\
&=
\frac{\eta}{2\sqrt3}
\langle1,0|\cos\theta|0,0\rangle
+
\frac{\eta}{2\sqrt3}
\langle0,0|\cos\theta|1,0\rangle
\nonumber\\
&=
\frac{\eta}{2\sqrt3}
\left(
\frac{1}{\sqrt3}
+
\frac{1}{\sqrt3}
\right)
\nonumber\\
&=
2
\left(
\frac{\eta}{2\sqrt3}
\right)
\frac{1}{\sqrt3}
\nonumber\\
&=
\frac{\eta}{3}.
\label{eq:first_order_cos_evaluated}
\end{align}

\paragraph*{Second-order contribution.}

The second-order contribution is
\begin{align}
\langle\cos\theta\rangle^{(2)}
={}&
\langle0^{(2)}|\cos\theta|0^{(0)}\rangle
+
\langle0^{(0)}|\cos\theta|0^{(2)}\rangle
+
\langle0^{(1)}|\cos\theta|0^{(1)}\rangle.
\label{eq:costheta_second}
\end{align}
The second-order correction to the unperturbed ground state, given by Equation~(\ref{eq:second_order_correction_wavefunction}), becomes
\begin{align}
|0^{(2)}\rangle
&=
\sum_{J\neq0}\sum_{J'\neq0}
|J,0\rangle
\frac{
\langle J,0|\hat V|J',0\rangle
\langle J',0|\hat V|0,0\rangle
}
{\left(E_0^{(0)}-E_{J'}^{(0)}\right)
 \left(E_0^{(0)}-E_J^{(0)}\right)}
\nonumber\\
&\quad
-
\sum_{J\neq0}
|J,0\rangle
\frac{
\langle J,0|\hat V|0,0\rangle
\langle0,0|\hat V|0,0\rangle
}
{\left(E_0^{(0)}-E_J^{(0)}\right)^2},
\label{eq:second_order_ground_general}
\end{align}
where the summations are restricted to states with $M=0$ by the selection rule $\Delta M=0$.

\medskip

\noindent
According to the selection rules derived in Section~\ref{subsec:matrix-representation}, each matrix element of the perturbation satisfies $\Delta J=\pm1$ and $\Delta M=0$. Consequently, Equation~(\ref{eq:second_order_ground_general}) is significantly simplified. Moreover,
\begin{equation}
\langle0,0|\hat V|0,0\rangle
=
-\frac{\mu E}{hc}
\langle0,0|\cos\theta|0,0\rangle
=0,
\end{equation}
so that the second term in Equation~(\ref{eq:second_order_ground_general}) vanishes.

\medskip

\noindent
The remaining double summation is constrained by the same selection rules. The first application of the perturbation couples the unperturbed ground state $|0,0\rangle$ only to the intermediate state $|1,0\rangle$. A second application of the perturbation then couples $|1,0\rangle$ to the states $|0,0\rangle$ and $|2,0\rangle$. Since the outer summation in Equation~(\ref{eq:second_order_ground_general}) excludes the ground state ($J\neq0$), the only surviving contribution corresponds to the transition sequence
\[
|0,0\rangle
\rightarrow
|1,0\rangle
\rightarrow
|2,0\rangle.
\]
Therefore, Equation~(\ref{eq:second_order_ground_general}) reduces to
\begin{equation}
|0^{(2)}\rangle
=
|2,0\rangle
\frac{
\langle2,0|\hat V|1,0\rangle
\langle1,0|\hat V|0,0\rangle
}
{\left(E_0^{(0)}-E_1^{(0)}\right)
 \left(E_0^{(0)}-E_2^{(0)}\right)}.
\label{eq:second_order_reduced}
\end{equation}
Using Equations.~(\ref{eq:cos_10_00}) and (\ref{eq:cos-matrix-element}), the required matrix elements are
\begin{equation}
\langle1,0|\cos\theta|0,0\rangle
=
\frac{1}{\sqrt3},
\qquad
\langle2,0|\cos\theta|1,0\rangle
=
\frac{2}{\sqrt{15}},
\end{equation}
while
\begin{equation}
E_0^{(0)}-E_1^{(0)}=-2B,
\qquad
E_0^{(0)}-E_2^{(0)}=-6B.
\end{equation}
Substituting these results into Equation~(\ref{eq:second_order_reduced}) yields
\begin{align}
|0^{(2)}\rangle
&=
|2,0\rangle
\frac{
\left(-\frac{\mu E}{hc}\frac{2}{\sqrt{15}}\right)
\left(-\frac{\mu E}{hc}\frac{1}{\sqrt3}\right)
}
{(-2B)(-6B)}
\nonumber\\
&=
\frac{\eta^2}{18\sqrt5}
|2,0\rangle.
\label{eq:second_order_wf_energy}
\end{align}
Substituting Equations~(\ref{eq:first_order_wf_energy}) and (\ref{eq:first_order_correction_wavefunction}) into Equation~(\ref{eq:costheta_second}) gives
\begin{align}
\langle\cos\theta\rangle^{(2)}
={}&
\langle0^{(2)}|\cos\theta|0^{(0)}\rangle
+
\langle0^{(0)}|\cos\theta|0^{(2)}\rangle
+
\langle0^{(1)}|\cos\theta|0^{(1)}\rangle
\nonumber\\
={}&
\left(
\frac{\eta^2}{18\sqrt5}\langle2,0|
\right)
\cos\theta
|0,0\rangle
+
\langle0,0|
\cos\theta
\left(
\frac{\eta^2}{18\sqrt5}|2,0\rangle
\right)
\nonumber\\
&
+
\left(
\frac{\eta}{2\sqrt3}\langle1,0|
\right)
\cos\theta
\left(
\frac{\eta}{2\sqrt3}|1,0\rangle
\right)
\nonumber\\
={}&
\frac{\eta^2}{18\sqrt5}
\langle2,0|\cos\theta|0,0\rangle
+
\frac{\eta^2}{18\sqrt5}
\langle0,0|\cos\theta|2,0\rangle
\nonumber\\
&
+
\frac{\eta^2}{12}
\langle1,0|\cos\theta|1,0\rangle.
\label{eq:second_order_substitution}
\end{align}
The required matrix elements are obtained from the general expression for $\cos\theta$ [Equation~(\ref{eq:cos-matrix-element})]. Since the operator $\cos\theta$ satisfies the selection rules $\Delta J=\pm1$ and $\Delta M=0$, the matrix elements
\begin{equation}
\langle2,0|\cos\theta|0,0\rangle,
\qquad
\langle0,0|\cos\theta|2,0\rangle,
\qquad
\langle1,0|\cos\theta|1,0\rangle
\end{equation}
all vanish. The first two matrix elements are zero because $|2,0\rangle$ and $|0,0\rangle$ differ by $\Delta J=2$, while the last matrix element is diagonal in $J$ and therefore has $\Delta J=0$. Neither case satisfies the selection rule $\Delta J=\pm1$.

\medskip

\noindent
Consequently, every term in Equation~(\ref{eq:second_order_substitution}) vanishes, yielding
\begin{equation}
\langle\cos\theta\rangle^{(2)}=0.
\label{eq:second_order_cos_evaluated}
\end{equation}
Since both the zeroth- and second-order contributions vanish,
\[
\langle\cos\theta\rangle^{(0)}
=
\langle\cos\theta\rangle^{(2)}
=
0,
\]
Equation~(\ref{eq:costheta_expansion}) therefore reduces to
\begin{align}
\langle\cos\theta\rangle
&=
\langle0^{(1)}|\cos\theta|0^{(0)}\rangle
+
\langle0^{(0)}|\cos\theta|0^{(1)}\rangle
+\mathcal{O}(\eta^{3})
\nonumber\\
&=
\langle\cos\theta\rangle^{(1)}
+\mathcal{O}(\eta^{3})
\nonumber\\
&=
\frac{\eta}{3}
+\mathcal{O}(\eta^{3}).
\label{eq:costheta_expansion_reduced}
\end{align}
Equation~(\ref{eq:costheta_expansion_reduced}) shows that, up to second order in the perturbation, the expectation value of the dipole orientation is determined entirely by the first-order correction to the wavefunction. The second-order contribution vanishes identically because the dipole operator $\cos\theta$ obeys the selection rule $\Delta J=\pm1$, which eliminates all second-order matrix elements.

\medskip


\paragraph*{Normalization of the Perturbed Ground State}

Employing Equations~\eqref{eq:first_order_wf_energy} and~\eqref{eq:second_order_wf_energy}, the field-dressed ground-state wavefunction obtained from Rayleigh--Schrödinger perturbation theory through second order is
\begin{equation}
|\psi_0^{\mathrm{field}}\rangle
=
|0,0\rangle
+
c_1|1,0\rangle
+
c_2|2,0\rangle,
\end{equation}
where the expansion coefficients satisfy
\begin{equation}
c_1=\mathcal{O}(E),
\qquad
c_2=\mathcal{O}(E^2).
\end{equation}
The perturbative wavefunction is constructed using the intermediate normalization condition,
\begin{equation}
\langle0,0|\psi_0^{\mathrm{field}}\rangle=1,
\end{equation}
which fixes the amplitude and phase of the unperturbed reference state. Consequently, the perturbative wavefunction is not, in general, normalized to unity. An explicit normalization is therefore required to evaluate expectation values consistently beyond leading order.

\medskip

\noindent
Using the orthonormality of the rotational basis,
\begin{equation}
\langle J',M'|J,M\rangle
=
\delta_{J'J}\delta_{M'M},
\end{equation}
the norm of the field-dressed wavefunction is
\begin{equation}
\langle\psi_0^{\mathrm{field}}
|
\psi_0^{\mathrm{field}}
\rangle
=
1+c_1^2+c_2^2.
\end{equation}
Since
\begin{equation}
c_1^2=\mathcal{O}(E^2),
\qquad
c_2^2=\mathcal{O}(E^4),
\end{equation}
retaining terms consistently through second order yields
\begin{equation}
\langle\psi_0^{\mathrm{field}}
|
\psi_0^{\mathrm{field}}
\rangle
=
1+c_1^2+\mathcal{O}(E^4).
\end{equation}
The normalized field-dressed ground state is therefore
\begin{equation}
|\tilde{\psi}_0^{\mathrm{field}}\rangle
=
\frac{|\psi_0^{\mathrm{field}}\rangle}
{\sqrt{1+c_1^2+\mathcal{O}(E^4)}}.
\end{equation}
Using the binomial expansion,
\begin{equation}
(1+x)^{-1/2}
=
1-\frac{x}{2}
+\mathcal{O}(x^2),
\end{equation}
with \(x=c_1^2\), the normalization factor becomes
\begin{equation}
\frac{1}
{\sqrt{1+c_1^2+\mathcal{O}(E^4)}}
=
1-\frac12c_1^2
+\mathcal{O}(E^4).
\end{equation}
Accordingly, the normalized field-dressed ground state can be written as
\begin{equation}
|\tilde{\psi}_0^{\mathrm{field}}\rangle
=
\left(
1-\frac12c_1^2
+\mathcal{O}(E^4)
\right)
|\psi_0^{\mathrm{field}}\rangle,
\end{equation}
where
\begin{equation}
|\psi_0^{\mathrm{field}}\rangle
=
|0,0\rangle
+
c_1|1,0\rangle
+
c_2|2,0\rangle
+
\mathcal{O}(E^3).
\end{equation}
Thus, the normalization factor is retained explicitly in the subsequent evaluation of expectation values.

\paragraph*{Expectation Value of the Dipole Orientation}

The dipole orientation is defined as
\begin{equation}
\langle\cos\theta\rangle
=
\langle\tilde{\psi}_0^{\mathrm{field}}
|
\cos\theta
|
\tilde{\psi}_0^{\mathrm{field}}
\rangle.
\end{equation}
Introducing the normalized wavefunction into the above expression and combining Equation~\eqref{eq:costheta_expansion} with Equations~\eqref{eq:zeroth-order-cos}, \eqref{eq:first-order-cos}, and \eqref{eq:costheta_second}, one obtains
\begin{equation}
\langle\cos\theta\rangle
=
\left(1-\frac12c_1^2\right)^2
\left[
\langle\cos\theta\rangle^{(0)}
+
\langle\cos\theta\rangle^{(1)}
+
\langle\cos\theta\rangle^{(2)}
+
\mathcal{O}(E^3)
\right].
\label{eq:normalized_costheta}
\end{equation}
Next, incorporating the explicit expressions for \(\langle\cos\theta\rangle^{(0)}\), \(\langle\cos\theta\rangle^{(1)}\), and \(\langle\cos\theta\rangle^{(2)}\) from Equations~\eqref{eq:zeroth_order_cos_evaluated}, \eqref{eq:first_order_cos_evaluated}, and \eqref{eq:second_order_cos_evaluated}, respectively, into Equation~\eqref{eq:normalized_costheta}, and noting that \(\langle\cos\theta\rangle^{(0)}= \langle\cos\theta\rangle^{(2)}=0\), the expression simplifies to
\begin{equation}
\langle\cos\theta\rangle
=
\left(1-\frac12c_1^2\right)^2
\left[
\langle\cos\theta\rangle^{(1)}
+
\mathcal{O}(E^3)
\right].
\label{eq:normalized_costheta_reduced}
\end{equation}
From Equation~\eqref{eq:first_order_wf_energy}, the square of the first-order expansion coefficient is
\begin{equation}
c_1^2
=
\left(\frac{\mu E}{2\sqrt{3}\,Bhc}\right)^2
=
\frac{1}{12}\left(\frac{\mu E}{Bhc}\right)^2.
\label{eq:c1_squared}
\end{equation}
Finally, inserting Equation~\eqref{eq:c1_squared} into Equation~\eqref{eq:normalized_costheta_reduced} and retaining terms through $\mathcal{O}(E^3)$ gives
\begin{align}
\langle\cos\theta\rangle
&=
\left[
1-
\frac{1}{12}
\left(\frac{\mu E}{Bhc}\right)^2
\right]
\left[
\frac{\mu E}{3Bhc}
+\mathcal{O}(E^3)
\right]
\nonumber\\
 &=
\frac{\mu E}{3Bhc}
-\frac{1}{36}
\left(\frac{\mu E}{Bhc}\right)^3
+\mathcal{O}(E^5).
\label{eq:norm_contribution}
\end{align}
Equation~\eqref{eq:norm_contribution} shows that normalization of the perturbed ground-state wavefunction introduces the leading nonlinear correction to the dipole orientation. Specifically, the normalization factor reduces the linear Stark response by a cubic term proportional to $(\mu E/Bhc)^3$, reflecting the increasing admixture of excited rotational states as the field strength increases. This result represents the contribution arising solely from wavefunction normalization within the present second-order perturbative treatment.

\comment{
\subsection{Low-Temperature and Strong-Field Limit}

In the low-temperature limit, where
\[
k_B T \ll E_1-E_0,
\]
the Boltzmann population is dominated by the ground state. Consequently,
\begin{equation}
\hat{\rho}
\longrightarrow
\ket{\psi_0^{\mathrm{field}}}
\bra{\psi_0^{\mathrm{field}}},
\end{equation}
and the angular probability density reduces to
\begin{equation}
P(\theta,\phi)
\approx
\left|
\psi_0^{\mathrm{field}}(\theta,\phi)
\right|^2.
\end{equation}

For an axially symmetric ground state with $M=0$, the wavefunction is
independent of $\phi$, and the azimuthally integrated angular density becomes
\begin{equation}
P(\theta)
\approx
2\pi
\left|
\psi_0^{\mathrm{field}}(\theta)
\right|^2.
\label{eq:low-temperature-angular-density}
\end{equation}

\subsubsection{Small-Angle Approximation}

For a polar linear rigid rotor in a static electric field directed along the laboratory-fixed $z$ axis, the Hamiltonian is
\begin{equation}
\hat{H}
=
B\hat{J}^2
-
\mu E\cos\theta.
\end{equation}

In the strong-field regime, the molecular axis becomes localized near the
field direction, $\theta=0$. For $\theta\ll 1$,
\begin{equation}
\cos\theta
\approx
1-\frac{\theta^2}{2},
\end{equation}
and therefore
\begin{equation}
-\mu E\cos\theta
\approx
-\mu E
+
\frac{\mu E}{2}\theta^2.
\end{equation}

Hence, the Hamiltonian becomes
\begin{equation}
\hat{H}
\approx
B\hat{J}^2
-\mu E
+
\frac{\mu E}{2}\theta^2.
\end{equation}

Since the constant term $-\mu E$ merely shifts all energy levels by the same amount, it may be removed by defining the shifted energy
\begin{equation}
\varepsilon = E+\mu E.
\end{equation}
The effective Hamiltonian is then
\begin{equation}
\hat{H}_{\mathrm{eff}}
=
B\hat{J}^2
+
\frac{\mu E}{2}\theta^2.
\end{equation}

\subsubsection{Small-Angle Form of the Angular Momentum Operator}

The dimensionless squared angular momentum operator is
\begin{equation}
\hat{J}^2
=
-
\left[
\frac{1}{\sin\theta}
\frac{\partial}{\partial\theta}
\left(
\sin\theta
\frac{\partial}{\partial\theta}
\right)
+
\frac{1}{\sin^2\theta}
\frac{\partial^2}{\partial\phi^2}
\right].
\end{equation}

For $\theta\ll 1$, using $\sin\theta\approx\theta$, this becomes
\begin{equation}
\hat{J}^2
\approx
-
\left[
\frac{1}{\theta}
\frac{\partial}{\partial\theta}
\left(
\theta
\frac{\partial}{\partial\theta}
\right)
+
\frac{1}{\theta^2}
\frac{\partial^2}{\partial\phi^2}
\right].
\end{equation}

For a state with definite azimuthal quantum number $M$,
\begin{equation}
\psi(\theta,\phi)
=
f_M(\theta)e^{iM\phi},
\end{equation}
so that
\begin{equation}
\hat{J}^2
\approx
-
\frac{1}{\theta}
\frac{d}{d\theta}
\left(
\theta\frac{d}{d\theta}
\right)
+
\frac{M^2}{\theta^2}.
\end{equation}

For the ground-state $M=0$ sector, this reduces to
\begin{equation}
\hat{J}^2
\approx
-
\frac{1}{\theta}
\frac{d}{d\theta}
\left(
\theta\frac{d}{d\theta}
\right).
\end{equation}

\subsubsection{Effective Schr\"{o}dinger Equation}

The resulting small-angle Schr\"{o}dinger equation for the $M=0$ ground-state
sector is
\begin{equation}
\boxed{
\left[
-B
\frac{1}{\theta}
\frac{d}{d\theta}
\left(
\theta\frac{d}{d\theta}
\right)
+
\frac{\mu E}{2}\theta^2
\right]
\psi(\theta)
=
\varepsilon\psi(\theta)
}
\label{eq:small-angle-effective-schrodinger}
\end{equation}

This equation has the form of the radial Schr\"{o}dinger equation for an isotropic two-dimensional harmonic oscillator. Thus, in the strong-field limit, the orientational motion of the rotor near $\theta=0$ is approximately harmonic.

\subsubsection{Solution of the Effective Schr\"{o}dinger Equation}

The effective Schr\"{o}dinger equation in the $M=0$ sector is
\begin{equation}
\left[
-B\frac{1}{\theta}\frac{d}{d\theta}
\left(
\theta\frac{d}{d\theta}
\right)
+
\frac{\mu E}{2}\theta^2
\right]
\psi(\theta)
=
\varepsilon\psi(\theta).
\label{eq:effective-schrodinger-M0}
\end{equation}

This equation is mathematically equivalent to the radial equation of a
two-dimensional isotropic harmonic oscillator. To obtain the ground-state
solution, we use the Gaussian ansatz
\begin{equation}
\psi_0(\theta)
=
A e^{-a\theta^2/2},
\label{eq:gaussian-ansatz}
\end{equation}
where $A$ is the normalization constant and $a>0$ determines the angular
localization.

The first derivative is
\begin{equation}
\frac{d\psi_0}{d\theta}
=
-a\theta\psi_0,
\end{equation}
and hence
\begin{align}
\frac{1}{\theta}
\frac{d}{d\theta}
\left(
\theta\frac{d\psi_0}{d\theta}
\right)
&=
\frac{1}{\theta}
\frac{d}{d\theta}
\left(
-a\theta^2\psi_0
\right)
\nonumber\\
&=
\left(
-2a+a^2\theta^2
\right)\psi_0.
\end{align}

Substituting into Equation~\eqref{eq:effective-schrodinger-M0}, we obtain
\begin{equation}
\left[
2Ba
+
\left(
-Ba^2+\frac{\mu E}{2}
\right)\theta^2
\right]\psi_0
=
\varepsilon_0\psi_0.
\end{equation}

For this equation to hold for all $\theta$, the coefficient of $\theta^2$
must vanish:
\begin{equation}
Ba^2
=
\frac{\mu E}{2}.
\end{equation}
Therefore,
\begin{equation}
\boxed{
a
=
\sqrt{\frac{\mu E}{2B}}
}
\label{eq:angular-localization-parameter}
\end{equation}

and the corresponding shifted ground-state energy is
\begin{equation}
\boxed{
\varepsilon_0
=
2Ba
=
\sqrt{2B\mu E}.
}
\end{equation}

Since the shifted energy was defined by
\begin{equation}
\varepsilon = E+\mu E,
\end{equation}
the ground-state energy of the original Hamiltonian is approximately
\begin{equation}
\boxed{
E_0
\approx
-\mu E
+
\sqrt{2B\mu E}.
}
\label{eq:strong-field-ground-state-energy}
\end{equation}

Thus, the ground-state angular wavefunction is
\begin{equation}
\psi_0(\theta)
= A
\exp\left[
-\frac{1}{2}
\sqrt{\frac{\mu E}{2B}}\,
\theta^2
\right].
\label{eq:strong-field-ground-state-wavefunction}
\end{equation}

Within the small-angle approximation, the normalization condition is
\begin{equation}
2\pi
\int_0^\infty
|\psi_0(\theta)|^2
\theta\,d\theta
=
1.
\end{equation}
Using
\begin{equation}
|\psi_0(\theta)|^2
=
A^2e^{-a\theta^2},
\end{equation}
we obtain
\begin{equation}
2\pi A^2
\int_0^\infty
\theta e^{-a\theta^2}\,d\theta
=
1.
\end{equation}
Since
\begin{equation}
\int_0^\infty
\theta e^{-a\theta^2}\,d\theta
=
\frac{1}{2a},
\end{equation}
the normalization constant is
\begin{equation}
\boxed{
A
=
\sqrt{\frac{a}{\pi}}.
}
\end{equation}

Therefore, the normalized ground-state wavefunction is
\begin{equation}
\boxed{
\psi_0(\theta)
=
\sqrt{\frac{a}{\pi}}
\exp\left(-\frac{a\theta^2}{2}\right),
\qquad
a=
\sqrt{\frac{\mu E}{2B}}.
}
\label{eq:normalized-strong-field-ground-state}
\end{equation}

The angular probability density per unit solid angle is
\begin{equation}
\boxed{
P(\theta,\phi)
\approx
\frac{a}{\pi}e^{-a\theta^2}.
}
\end{equation}

After integration over the azimuthal angle,
\begin{equation}
\boxed{
P(\theta)
=
2\pi|\psi_0(\theta)|^2
=
2a e^{-a\theta^2}.
}
\label{eq:strong-field-angular-density}
\end{equation}

The probability density with respect to the polar-angle interval $d\theta$
is therefore
\begin{equation}
\boxed{
\mathcal{P}(\theta)
=
P(\theta)\sin\theta
\approx
2a\theta e^{-a\theta^2},
}
\label{eq:strong-field-polar-distribution}
\end{equation}
where the small-angle approximation $\sin\theta\approx\theta$ has been used.

The distribution is normalized according to
\begin{equation}
\int_0^\infty
\mathcal{P}(\theta)\,d\theta
=
\int_0^\infty
2a\theta e^{-a\theta^2}\,d\theta
=
1.
\end{equation}

\subsection{Low-Temperature Limit}

At low temperature:
\begin{equation}
P(\theta) \approx |\psi_0(\theta)|^2.
\end{equation}

\subsubsection{Small-Angle Expansion}

For $\theta \ll 1$:
\begin{equation}
\cos\theta \approx 1 - \frac{\theta^2}{2}.
\end{equation}

The Hamiltonian becomes:
\begin{equation}
H \approx B \hat{J}^2 + \frac{\mu E}{2}\theta^2.
\end{equation}

\subsubsection{Angular Momentum Operator}

For small $\theta$:
\begin{equation}
\hat{J}^2 \approx -\left(\frac{1}{\theta}\frac{d}{d\theta}\left(\theta \frac{d}{d\theta}\right)\right).
\end{equation}

\subsubsection{Effective Schr\"{o}dinger Equation}

\begin{equation}
\left[
- B \left(\frac{1}{\theta}\frac{d}{d\theta}\left(\theta \frac{d}{d\theta}\right)\right)
+ \frac{\mu E}{2}\theta^2
\right]\psi = E \psi.
\end{equation}

This corresponds to a two-dimensional radial harmonic oscillator.

\subsubsection{Ground-State Wavefunction}

\begin{equation}
\psi_0(\theta) \propto e^{-\frac{\alpha}{2}\theta^2},
\end{equation}
where
\begin{equation}
\alpha = \sqrt{\frac{\mu E}{B}}.
\end{equation}

\subsubsection{Angular Distribution}

\begin{equation}
P(\theta) = |\psi_0(\theta)|^2 = e^{-\alpha \theta^2}.
\end{equation}

Including the proper measure:
\begin{equation}
P_{\text{phys}}(\theta) = 2\alpha\, \theta\, e^{-\alpha \theta^2}.
\end{equation}

\subsection{Limiting Cases}

\begin{itemize}
\item Strong field / low temperature: sharply peaked distribution
\item Weak field: broad distribution
\item High temperature:
\begin{equation}
P(\theta) \to \frac{1}{2}\sin\theta
\end{equation}
\end{itemize}

\subsection{Summary}

\begin{align}
P(\theta) &= \sum_n p_n |\psi_n(\theta)|^2, \\
P_{\text{phys}}(\theta) &= P(\theta)\sin\theta,
\end{align}

and in the low-temperature limit:
\begin{equation}
P_{\text{phys}}(\theta) = 2\alpha\, \theta\, e^{-\alpha \theta^2}.
\end{equation}
}

\bibliographystyle{tfo}
\bibliography{manuscript}

\end{document}